\documentclass[11pt,a4paper]{article}
\usepackage{jheppub}
\usepackage{amssymb,mathtools,bm,booktabs,xurl}
\allowdisplaybreaks[1]
\newcommand{\dd}{\mathrm d}
\newcommand{\ii}{\mathrm i}
\newcommand{\tr}{\operatorname{tr}}
\newcommand{\id}{I}
\newcommand{\CCLP}{Chong--Cveti\v c--L\"u--Pope}
\newcommand{\Obs}{\boldsymbol u}

\title{Separation of gravito-electromagnetic perturbations of rotating black holes in five-dimensional supergravity}
\author{Jorge E. Santos}
\affiliation{Department of Applied Mathematics and Theoretical Physics,
University of Cambridge, Wilberforce Road, Cambridge CB3 0WA, United Kingdom}
\emailAdd{jss55@cam.ac.uk}

\abstract{
We separate the coupled metric and Maxwell perturbations of the general
charged rotating black hole of five-dimensional minimal gauged supergravity
for generic parameters and separation constants.
Two first-order symmetry operators act on the perturbations modulo gauge.
Their joint eigenvalue equations give four sectors.
In each sector we obtain one second-order angular equation and one second-order
radial equation. We explain how to calculate both equations and reconstruct
the physical fields. We give the boundary conditions for the separated
quasinormal-mode problem in asymptotically AdS and asymptotically flat
spacetimes. For unequal spins in AdS we follow quasinormal modes
to small positive temperature. Their frequencies approach the
supersymmetric corotating threshold, with damping rates proportional
to the temperature on the branches studied. We also give a Whiting-style
proof of mode stability at exact supersymmetry. A preserved Killing
spinor excludes exponentially growing coupled modes with fixed AdS
boundary sources for independent angular momenta.
}

\begin{document}
\maketitle

\section{Introduction}

Consider a thermal state of a conformal field theory on a sphere. We
can perturb the state by briefly changing the metric on which the
theory lives, or by applying an external field coupled to a conserved
current. After the source is switched off, the stress tensor and the
current continue to evolve. How fast do they relax, and how does the
answer change if the state carries angular momentum and charge? In
AdS/CFT these are questions about perturbations of a black hole in
anti-de Sitter space~\cite{maldacena,horowitzhubeny}.

The relevant black hole perturbations are ingoing at the future horizon
and leave the sources at the AdS boundary fixed.
For the nonextremal black holes considered here we Fourier analyse the
linearised equations in time and in the two azimuthal angles. The
resulting homogeneous boundary-value
problem has nontrivial physical solutions at a discrete set of complex
frequencies, the quasinormal frequencies. The corresponding modes need
not form a basis. Warnick gave an example of an asymptotically AdS black
hole for which some solutions satisfying both boundary conditions
cannot be written as sums of quasinormal modes~\cite[Sec.~6.1]{warnickadsqnm}.
On the field theory side the quasinormal frequencies appear as poles of
retarded correlation functions~\cite{sonstarinets}.
The real part gives the oscillation frequency. The negative of the
imaginary part gives the decay rate of an individual damped mode.

The simplest example in five dimensions is Schwarzschild--AdS. Its
spherical symmetry allows us to expand the metric perturbations in
scalar, vector and tensor harmonics on $S^3$. For each radiative harmonic,
the Kodama--Ishibashi equations reduce to a single radial ordinary
differential equation after a Fourier expansion in
time~\cite{kodamaishibashi}.\footnote{For asymptotically flat Schwarzschild
in four dimensions, Regge and Wheeler and Zerilli derived the odd-
and even-parity equations, respectively~\cite{reggewheeler,zerilli}.
There the quasinormal-mode condition at infinity is outgoing radiation.}
The Schwarzschild--AdS spectrum follows by imposing ingoing behaviour
at the horizon and fixing the boundary metric. Friess et al.\ used
this reduction in five dimensions to compute the gravitational
frequencies and study the relaxation of the dual plasma~\cite{friessgubser}.

Perturbations that carry large angular momentum can remain trapped
for a long time between the angular momentum barrier and the reflecting
AdS boundary. The spectrum then contains modes whose damping rates tend
exponentially to zero as their angular momentum increases. For general
data of finite regularity in the presence of this trapping, one expects
decay as slow as $1/[\log(t/L)]^\alpha$, with $\alpha>0$.
Holzegel and Smulevici established a sharp uniform logarithmic
energy decay rate for Klein--Gordon fields on Kerr--AdS below the
Hawking--Reall bound~\cite{holzegelsmuleviciupper,holzegelsmulevicilower}.
Graf and Holzegel established the corresponding sharp uniform decay
for linearised gravity on four-dimensional
Schwarzschild--AdS~\cite{grafholzegeldecay,grafholzegelsharp}.

The sharp uniform rate still allows faster decay for more regular
initial data. For Schwarzschild--AdS in five dimensions, Crump and
Santos showed how summing the weakly damped modes excited by analytic
data can give a power-law tail~\cite{crumpsantosadsfive}. For a
Schwarzschild--AdS black brane in four dimensions, they found that
large-momentum modes can give stretched-exponential decay for
real-analytic initial data~\cite{crumpsantosadsfour}.

Rotation can turn damping into growth, as happens for superradiant
modes of Kerr--AdS~\cite{cardosodiasetal}. It also removes the spherical
symmetry that allowed us to treat each spherical harmonic independently.
In four dimensions, Carter showed that the Hamilton--Jacobi and scalar
wave equations still separate on Kerr~\cite{carter}. The additional
separation constant for geodesics comes from a Killing
tensor~\cite{walkerpenrose}. In 1972
Teukolsky showed that the radiative components of the linearised
curvature and Maxwell field on Kerr obey decoupled wave
equations~\cite{teukolsky72,teukolsky73}. There are two steps here.
Decoupling gives a closed equation for an individual curvature or
Maxwell variable. Separation then gives an angular equation and a
radial equation with a common separation constant, after Fourier
expansion in time and azimuth. Besides making the spectrum accessible
through ordinary differential equations, this gives the starting point
for Whiting's proof
that asymptotically flat subextremal Kerr has no exponentially growing
modes~\cite{whiting}. The gravitational Teukolsky equation separates
on Kerr--AdS as well~\cite{kerradsbc}.

Charge changes the perturbation problem. The metric perturbation
enters the Maxwell equation, and the Maxwell perturbation enters the
Einstein equation through the stress tensor. For Kerr--Newman,
Fourier expansion in time and azimuth still leaves equations in both
radius and polar angle. Dias, Godazgar and Santos reduced the coupled
problem to two gauge-invariant fields and solved their partial
differential equations numerically~\cite{dgs15}. They retained the coupling
at finite charge and rotation and found no growing modes in their
search. Subsequent calculations identified modes associated with the
photon region and modes associated with the near-horizon geometry.
The two families have different damping rates and can exchange which
one dominates the response. Following both in the full equations
showed how their frequencies repel when they come
close~\cite{dgs21,dgs22}. In a
complementary approach, Zilh\~ao et al.\ evolved perturbed Kerr--Newman
black holes with the nonlinear Einstein--Maxwell
equations~\cite{zilhao}.

Hintz found a separation of the coupled radiative equations on
Kerr--Newman by changing variables in a first-order system before
separating the angular and radial dependence~\cite{hintz}. The radial
equations give quasinormal frequencies that agree with those obtained
from the coupled partial differential equations~\cite{destounis}.
The separation was extended to nonzero cosmological constant and to
the aligned Einstein--Maxwell solutions
of Pleba\'nski and Demia\'nski~\cite{yoshida,zhaokn,grayov}.

In higher dimensions the direct generalisation of Teukolsky's curvature
variables does not give a closed equation on a rotating black hole, as
Durkee and Reall showed~\cite{durkeereall}. For singly spinning
Myers--Perry black holes, direct solutions of the linearised partial
differential equations gave quasinormal spectra and growth
rates~\cite{dhs14}. One can nevertheless separate sectors of the
Myers--Perry gravitational equations. The angular equations fix the
relative profiles of several coupled components and leave their
radial amplitudes to be determined~\cite{mp,zhaolyu}.

In four dimensions, Gray, Skoup\'y and
Witzany used symmetry operators built from the principal tensor to
separate the spin-two equations directly in the tensor variables on
Kerr--NUT--(A)dS. They also explained why their ansatz extends to
higher dimensions~\cite{gray}. This suggests looking for operators
that act on the metric and Maxwell perturbations together.

Here we do this for the \CCLP{} black hole of five-dimensional minimal
gauged supergravity~\cite{cclp}. Its two rotation parameters can be
varied independently at finite charge. The theory is a consistent
truncation of type IIB supergravity on $S^5$, so the black hole
describes a state of $\mathcal N=4$ super-Yang--Mills theory on
$S^3$, at large $N$ and strong coupling~\cite{maldacena,adsuplift,cabobizet}.
The two angular momenta describe rotation on the boundary sphere.
The bulk Maxwell field corresponds to the diagonal $U(1)$ in the
Cartan subgroup $U(1)^3$ of the $R$-symmetry, so the black holes carry three equal
$R$-charges. The response in this sector involves the stress tensor
and the current for that diagonal $U(1)$. For example, a perturbation
of the boundary metric can induce a current response through the
bulk metric--Maxwell coupling. A separation of the coupled equations
therefore gives a way to compute the poles of these correlators as
one varies the temperature, the charge and the two angular momenta.

The Hamilton--Jacobi and Klein--Gordon equations already separate on this
background~\cite{daviskundurilucietti}. The Killing tensor comes from a
principal two-form defined using a connection whose torsion is
proportional to the dual of the background Maxwell
field~\cite{kubiznakkunduriyasui}. The same two-form also gives a
separation of a test vector equation with torsion~\cite{cayuso}. We
vary the metric and the Maxwell potential together, keeping the
Maxwell stress tensor and the Chern--Simons term in the linearised
equations.

We construct two symmetry operators on the coupled fields. Once we
fix their joint eigenvalues, four numbers at an ordinary point determine
the local solution modulo gauge. Two independent solutions of the
second-order angular equation and two of the second-order radial
equation give four products whose linear combinations span this space.
We also give the map back to the metric and potential.

The separation is local and assumes nonzero charge, distinct squared
rotation parameters, simple roots of the background polynomials and
regular joint eigenvalues. As in Kerr--AdS~\cite{kerradsbc}, imposing
the boundary conditions requires translating a condition on the physical
fields into one on the separated variable.
Section~\ref{sec:scalar-equations} gives the scalar equations and
their coefficients. In section~\ref{sec:unequal-spin-qnms} we compute
quasinormal frequencies at unequal spins and derive their
small-temperature behaviour near supersymmetry.

The approach to zero temperature raises a separate question. Can a
coupled mode grow exponentially at exact supersymmetry? In
section~\ref{sec:susy-mode-stability} we show that none do on the
regular supersymmetric AdS branch~\eqref{eq:unequal-bps-parameters}, with arbitrary azimuthal
numbers and independent angular momenta. The role of the
transformation in Whiting's argument is played here by the preserved
Killing spinor. It maps a bosonic perturbation to a gravitino
perturbation. We show that the latter has a conserved pairing that
is positive on physical perturbations, and then use the linearised
Killing-spinor equation to recover the bosonic mode-stability
statement.

\section{Background and linearised equations}
\label{sec:background}

We use the mostly-plus convention and set $\lambda=L^{-2}$, so the
cosmological constant is $-6\lambda$. The bosonic fields of the theory
are the metric $g$ and the Maxwell potential $A$. In our conventions
their equations are
\begin{align}
 R_{ab}+4\lambda g_{ab}
   &=\tfrac12 F_{ac}F_b{}^c-\tfrac1{12}g_{ab}F_{cd}F^{cd},
 \notag\\
 \dd\star F&=F\wedge F/\sqrt3,\qquad F=\dd A .
 \label{eq:field}
\end{align}
The term quadratic in $F$ in the Maxwell equation comes from the
Chern--Simons interaction. Both this term and the electromagnetic
stress tensor contribute when the background is charged.
\subsection{Boyer--Lindquist coordinates}

We write the \CCLP{} solution~\cite{cclp} in coordinates
$(t_{\rm BL},r,\theta,\phi_{\rm BL},\psi_{\rm BL})$ that are
nonrotating at infinity. The two azimuthal angles have period
$2\pi$, and $0\leq\theta\leq\pi/2$. The $\phi_{\rm BL}$ circle
shrinks at $\theta=0$ and the $\psi_{\rm BL}$ circle at
$\theta=\pi/2$. The parameters $a,b$ describe rotation in these two
planes, and $m,q$ set the mass and charge. The subscript distinguishes
the time and angles from the coordinates used below. Define
\begin{align}
 \Xi_a&=1-\lambda a^2,\qquad \Xi_b=1-\lambda b^2,\qquad
 \rho^2=r^2+a^2\cos^2\theta+b^2\sin^2\theta,\notag\\
 \Delta_\theta&=1-\lambda(a^2\cos^2\theta+b^2\sin^2\theta),\notag\\
 \Delta_r&=\frac{(r^2+a^2)(r^2+b^2)(1+\lambda r^2)+2abq+q^2}{r^2}-2m,
 \qquad
 f_{\rm BL}=2(m+\lambda abq)\rho^2-q^2 .
 \label{eq:bl-functions}
\end{align}
The one-forms that enter the metric and potential are
\begin{align}
 \ell_{\rm BL}
 &=\frac{\Delta_\theta}{\Xi_a\Xi_b}\dd t_{\rm BL}
   -\frac{a\sin^2\theta}{\Xi_a}\dd\phi_{\rm BL}
   -\frac{b\cos^2\theta}{\Xi_b}\dd\psi_{\rm BL},\notag\\
 \nu_{\rm BL}&=b\sin^2\theta\,\dd\phi_{\rm BL}
              +a\cos^2\theta\,\dd\psi_{\rm BL}.
 \label{eq:bl-forms}
\end{align}
In terms of these,
\begin{align}
 \dd s^2={}&-\frac{\Delta_\theta(1+\lambda r^2)}{\Xi_a\Xi_b}\dd t_{\rm BL}^{\,2}
    +\frac{\rho^2}{\Delta_r}\dd r^2+\frac{\rho^2}{\Delta_\theta}\dd\theta^2+\frac{f_{\rm BL}}{\rho^4}\ell_{\rm BL}^{\,2}
    -\frac{2q}{\rho^2}\ell_{\rm BL}\nu_{\rm BL}
    \notag\\
 &+\frac{(r^2+a^2)\sin^2\theta}{\Xi_a}\dd\phi_{\rm BL}^{\,2}
    +\frac{(r^2+b^2)\cos^2\theta}{\Xi_b}\dd\psi_{\rm BL}^{\,2}
    \notag\\
 A={}&\frac{\sqrt3 q}{\rho^2}\ell_{\rm BL}.
 \label{eq:bl-metric}
\end{align}
Products of one-forms in the metric denote symmetric products. The
potential vanishes at infinity. The orientation in eq.~\eqref{eq:field}
is given by the volume form
\[
 \operatorname{vol}_g=
 -\frac{r\rho^2\sin\theta\cos\theta}{\Xi_a\Xi_b}
 \dd t_{\rm BL}\wedge\dd r\wedge\dd\theta
            \wedge\dd\phi_{\rm BL}\wedge\dd\psi_{\rm BL}.
\]

\subsection{Thermodynamics}

We take the parameters $m,q,a,b$ on the regular black hole branch,
with $\Xi_a,\Xi_b>0$, and let $r_+$ be the largest positive root of
$\Delta_r=0$. Write $y_+=r_+^2$ and
$\mathcal H_+=(y_++a^2)(y_++b^2)+abq$.
It is often convenient to specify $r_+$ and solve
$\Delta_r(r_+)=0$ for $m$. In particular, at fixed $a,b,q$ this gives
a way to vary the temperature, with extremality reached when the
outer root becomes double.
The horizon generator is
\[
 K=\partial_{t_{\rm BL}}+\Omega_a\partial_{\phi_{\rm BL}}
                        +\Omega_b\partial_{\psi_{\rm BL}} .
\]
At $r=r_+$, requiring $K$ to be orthogonal to the azimuthal
directions fixes the angular velocities measured relative to infinity.
The electric potential is $\Phi_{\rm e}=K\cdot A|_{r_+}$ in our gauge.
Substituting into eq.~\eqref{eq:bl-metric} gives
\begin{align}
 \Omega_a&=\frac{a(y_++b^2)(1+\lambda y_+)+bq}{\mathcal H_+},
 &\Omega_b&=\frac{b(y_++a^2)(1+\lambda y_+)+aq}{\mathcal H_+},
 &\Phi_{\rm e}&=\frac{\sqrt3 q y_+}{\mathcal H_+}.
 \label{eq:cclp-intensive}
\end{align}
The surface gravity and the area of a spatial section of the horizon
give $T=\kappa/(2\pi)$ and $S=\mathcal A_H/(4G_5)$, respectively,
where $G_5$ is Newton's constant in five dimensions. Explicitly,
\begin{align}
 T&=\frac{y_+^2[1+\lambda(2y_++a^2+b^2)]-(ab+q)^2}
           {2\pi r_+\mathcal H_+},
 &\mathcal A_H&=\frac{2\pi^2\mathcal H_+}{r_+\Xi_a\Xi_b}.
 \label{eq:cclp-temp-area}
\end{align}
In the frame above, the energy relative to pure AdS, the two angular
momenta and the electric charge are~\cite{cclp}
\begin{align}
 E&=\frac{\pi\big[m(2\Xi_a+2\Xi_b-\Xi_a\Xi_b)
                  +2\lambda abq(\Xi_a+\Xi_b)\big]}
            {4G_5\Xi_a^2\Xi_b^2},\notag\\
 J_a&=\frac{\pi[2am+bq(1+\lambda a^2)]}{4G_5\Xi_a^2\Xi_b},
 &J_b&=\frac{\pi[2bm+aq(1+\lambda b^2)]}{4G_5\Xi_b^2\Xi_a},\notag\\
 Q_{\rm e}&=\frac{\sqrt3\pi q}{4G_5\Xi_a\Xi_b}.
 \label{eq:cclp-charges}
\end{align}
Here $Q_{\rm e}$ is the flux of $\star F-A\wedge F/\sqrt3$
through the sphere at infinity, divided by $16\pi G_5$.
At fixed $L$ the first law and the grand potential are
\begin{align}
 \dd E&=T\dd S+\Omega_a\dd J_a+\Omega_b\dd J_b+\Phi_{\rm e}\dd Q_{\rm e},
 \notag\\
 \mathcal G&=E-TS-\Omega_aJ_a-\Omega_bJ_b-\Phi_{\rm e}Q_{\rm e}\notag\\
 &=\frac{\pi}{4G_5\Xi_a\Xi_b}
       \left[m-\lambda(y_++a^2)(y_++b^2)-\frac{q^2y_+}{\mathcal H_+}\right].
 \label{eq:cclp-first-law}
\end{align}
The grand potential is $\mathcal G=T I_{\rm ren}$, where $I_{\rm ren}$
is the holographically renormalised Euclidean on-shell action. For the
Euclidean calculation one shifts the potential by a constant multiple of
$\dd t_{\rm BL}$ so that $K\cdot A$ vanishes at the horizon. The potential
difference in Eq.~\eqref{eq:cclp-intensive} is unchanged. We choose
the finite counterterm that sets the energy of pure AdS to zero,
as in the expression for $E$ above~\cite{bobevdimitrovvekemans}.

\subsection{Coordinates for separation}
\label{sec:cclp-canonical}

The Boyer--Lindquist coordinates identify the angular velocities and
the circles that shrink at the two axes. For separation it is convenient
to use coordinates in which the angular and radial functions $X$ and
$Y$ are polynomials. For $d=a^2-b^2\ne0$, introduce
\begin{equation}
 x=-a^2\cos^2\theta-b^2\sin^2\theta,\qquad
 y=r^2,\qquad D=x-y=-\rho^2 .
\end{equation}
The two axes lie at $x=-a^2,-b^2$, and the exterior has $y>y_+$.
When the squared spins coincide, the angular interval collapses.
Using $\Delta_\theta$ and $\Delta_r$ from Eq.~\eqref{eq:bl-functions},
define
\begin{align}
 X(x)&\equiv-d^2\sin^2\theta\cos^2\theta\,\Delta_\theta(\theta)
      =(x+a^2)(x+b^2)(1+\lambda x),\notag\\
 Y(y)&\equiv y\Delta_r(\sqrt y)
      =(y+a^2)(y+b^2)(1+\lambda y)-2my+2abq+q^2 .
 \label{eq:polys}
\end{align}
The angular endpoints are roots of $X$, and the outer horizon is a
root of $Y$. At the horizon, eliminating $m$ by $Y(y_+)=0$ gives
$T=r_+Y'(y_+)/(2\pi\mathcal H_+)$ from Eq.~\eqref{eq:cclp-temp-area}.
Put $\mu=ab+q$. For the polynomial coefficients we use
$X_1=a^2+b^2+\lambda a^2b^2$, $Y_1=X_1-2m$,
$C_2=1+\lambda(a^2+b^2)$ and $\delta=X_1-Y_1=2m$, so that
\begin{equation}
 X=(\mu-q)^2+X_1x+C_2x^2+\lambda x^3,\qquad
 Y=\mu^2+Y_1y+C_2y^2+\lambda y^3.
 \label{eq:canonical-polynomial-coefficients}
\end{equation}

The constant change of Killing coordinates is
\begin{equation}
 \begin{pmatrix}\dd t\\\dd\phi\\\dd\psi\end{pmatrix}=
 \begin{pmatrix}
  1/(\Xi_a\Xi_b)&-a^3/(d\Xi_a)&b^3/(d\Xi_b)\\
  \lambda/(\Xi_a\Xi_b)&-a/(d\Xi_a)&b/(d\Xi_b)\\
  ab\lambda^2/(\Xi_a\Xi_b)&-b/(d\Xi_a)&a/(d\Xi_b)
 \end{pmatrix}
 \begin{pmatrix}\dd t_{\rm BL}\\\dd\phi_{\rm BL}\\\dd\psi_{\rm BL}\end{pmatrix}.
 \label{eq:cclp-orbit-change}
\end{equation}
The coframe is
\begin{align}
 \theta_x&=\dd t+y\dd\phi,\qquad
 \theta_y=\dd t+x\dd\phi,\notag\\
 \theta_5&=\mu[\dd t+(x+y)\dd\phi]+xy\dd\psi+\frac{qy}{D}\theta_x .
 \label{eq:cclp-coframe}
\end{align}
In particular, substituting eq.~\eqref{eq:cclp-orbit-change} gives
$\theta_y=\ell_{\rm BL}$. In this coframe the metric is diagonal,
\begin{align}
 \dd s^2&=\frac{D}{4X}\dd x^2-\frac{D}{4Y}\dd y^2
       -\frac{X}{xD}\theta_x^2+\frac{Y}{yD}\theta_y^2
       -\frac{1}{xy}\theta_5^2,\qquad
 A=-\frac{\sqrt3 q}{D}\theta_x .
 \label{eq:cclp-canonical}
\end{align}
Since $\theta_x=\ell_{\rm BL}-D\dd\phi$, this potential differs from
the one in Eq.~\eqref{eq:bl-metric} by the locally exact one-form
$\sqrt3 q\,\dd\phi$.
The volume form becomes $D\,\dd x\wedge\dd y\wedge\dd t\wedge
\dd\phi\wedge\dd\psi/4$. This change of coordinates is local.
We therefore specify the Fourier phase using the Boyer--Lindquist
angles and transform its covector to the canonical coordinates.

\subsection{Linearised equations}

For frequency $\omega$ and azimuthal numbers $m_\phi,m_\psi\in\mathbb Z$,
the canonical Fourier labels are defined by
\[
 e^{-\ii(\omega t_{\rm BL}-m_\phi\phi_{\rm BL}-m_\psi\psi_{\rm BL})}
 =e^{-\ii(k_t t+k_\phi\phi+k_\psi\psi)} .
\]
Inverting eq.~\eqref{eq:cclp-orbit-change} gives
\begin{align}
 k_t&=\omega-\lambda(a m_\phi+b m_\psi),\notag\\
 k_\phi&=-(a^2+b^2)\omega+a(1+\lambda b^2)m_\phi
                              +b(1+\lambda a^2)m_\psi,\notag\\
 k_\psi&=ab\omega-bm_\phi-am_\psi .
 \label{eq:cclp-fourier-labels}
\end{align}
Thus $\partial_t,\partial_\phi,\partial_\psi$ act by multiplication
by $-\ii k_t,-\ii k_\phi,-\ii k_\psi$, respectively. The remaining
amplitudes depend on $x$ and $y$.

Let $H=\delta g$ and $\mathfrak a=\delta A/\sqrt3$, and set
$f=\dd\mathfrak a$.
In varying the Einstein equation the two curvature terms are obtained from
\begin{equation}
 \delta\Gamma^k{}_{ij}
   =\tfrac12 g^{k\ell}(\nabla_iH_{j\ell}+\nabla_jH_{i\ell}-\nabla_\ell H_{ij}),
 \qquad
 \delta R_{ij}=\nabla_k\delta\Gamma^k{}_{ij}-\nabla_j\delta\Gamma^k{}_{ik}.
 \label{eq:variation}
\end{equation}
To vary the Maxwell equation one must vary both the inverse metric and
the volume form in $\star F$. In terms of $f_0=F/\sqrt3$ and
$\tau=g^{ab}H_{ab}$ this gives
\begin{equation}
 \dd\bigl[\star(f+\tfrac12\tau f_0-H\cdot f_0)\bigr]=2f_0\wedge f,
 \qquad
 (H\cdot f_0)_{ab}=H_a{}^c f_{0,cb}+H_b{}^c f_{0,ac} .
 \label{eq:linear-maxwell-form}
\end{equation}
Together with the fifteen Einstein equations these five Maxwell
equations give $\mathcal L(H,\mathfrak a)=0$. We use the variational
operator with the Einstein output trace-reversed. The gauge change is
\begin{equation}
 G(V,\chi)=(\mathcal L_Vg,\,\iota_V f_0+\dd\chi).
 \label{eq:gauge}
\end{equation}
Indeed, Cartan's formula gives $\mathcal L_V(A/\sqrt3)=\iota_V f_0+
\dd[\iota_V(A/\sqrt3)]$. We absorb the last term into the Maxwell gauge
parameter $\chi$. Since the background solves the field equations,
$\mathcal LG=0$. The coefficient formulas in section~\ref{sec:field-coefficients}
can be used directly in the calculation below.

\section{Hidden symmetries of the coupled equations}
\label{sec:symmetries}

\subsection{The principal two-form}

The Fourier labels in Eq.~\eqref{eq:cclp-fourier-labels} come from
the three Killing vectors. To find further labels, we begin with
the geometry that gives the Carter constant for geodesics on this
background~\cite{daviskundurilucietti,kubiznakkunduriyasui}.

Let $\nabla^{\mathcal T}$ be the metric connection with totally
antisymmetric torsion $\mathcal T$. On a vector it acts as
\[
 (\nabla^{\mathcal T}_a v)^b=\nabla_a v^b+\tfrac12
 \mathcal T^b{}_{ac}v^c,\qquad \mathcal T=-\star F/\sqrt3 ,
\]
where the sign uses the orientation of Sec.~\ref{sec:cclp-canonical}.
For a two-form $h$, the closed conformal Killing--Yano equation for
this connection is
\begin{equation}
 \nabla^{\mathcal T}_a h_{bc}=g_{ab}\xi_c-g_{ac}\xi_b,\qquad
 \xi_c=\tfrac14 g^{ab}\nabla^{\mathcal T}_a h_{bc}.
 \label{eq:principal-cky}
\end{equation}
The word closed refers to the totally antisymmetric part of
$\nabla^{\mathcal T}h$, which vanishes in this equation. A principal
two-form in five dimensions is such a form of rank four whose
two nonzero squared eigenvalues are functionally independent.

For the canonical metric in Eq.~\eqref{eq:cclp-canonical} the form and
its associated vector are
\begin{equation}
 h=-\tfrac12(\dd x\wedge\theta_x+\dd y\wedge\theta_y),
 \qquad \xi^\sharp=\partial_t .
 \label{eq:cclp-principal-form}
\end{equation}
In the presence of skew torsion, the associated vector need not be
Killing~\cite[Eq.~(23)]{kubiznakkunduriyasui}. For CCLP it is Killing
because the canonical metric is independent of $t$.

In fact $h=-\tfrac12\dd[(x+y)\dd t+xy\dd\phi]$, so it is also closed
under the ordinary exterior derivative. Raising one index of $h$ with
the diagonal metric gives two $2\times2$ blocks and a one-dimensional
kernel. The squares of the blocks are $x I_2$ and $y I_2$.
For example, the product of metric coefficients in the
$(\dd x,\theta_x)$ block is $-1/(4x)$, so its squared eigenvalue
is $-h_{13}^2/[-1/(4x)]=x$. Thus the coordinates used for separation
are the two squared eigenvalues. The coframe calculation of
Eq.~\eqref{eq:principal-cky} is given in Appendix~\ref{sec:hintz-small-theorem}.

The dual three-form $f_h=\star h$ has a totally antisymmetric
covariant derivative with respect to $\nabla^{\mathcal T}$.
Consequently $K_{ab}=\tfrac12(f_h)_{acd}(f_h)_b{}^{cd}$
satisfies $\nabla_{(a}K_{bc)}=0$. The torsion terms drop out of
the symmetrised derivative. This gives the quadratic constant
$K_{ab}u^au^b$ along a geodesic of tangent $u^a$. To obtain
symmetries of the coupled field equations, we will also need to
specify how the tensors act on the polarisations.

\subsection{Polarisation transport and the second two-form}

We begin in the eikonal limit, where the gravitational and Maxwell
polarisations mix as they propagate along a null ray. The rotations
that preserve this transport suggest the leading derivative terms
of the symmetry operators. In the next subsection we add the
lower-order terms and check the identities for the full field equations.

Consider a short-wavelength perturbation with phase
$e^{\ii\varphi/\epsilon}$ and $k=\dd\varphi$. For a physical amplitude
the leading field equations give $k^2=0$. Since $k$ is exact,
$N=k^\sharp$ is tangent to affinely parametrised null geodesics.
Choose an auxiliary null vector $n^a$ with $N\cdot n=-1$ and
parallel transport it along the ray. The screen is the
three-dimensional space $T_\perp$ orthogonal to both $N^a$ and $n^a$.
As in Ref.~\cite[Sec.~4.4]{reallblackholes}, its projector is
\[
 P^a{}_b=\delta^a{}_b+N^a n_b+n^a N_b .
\]
If $V\cdot N=0$, its projection is $V+(n\cdot V)N$. Thus $V$
and $V+cN$ have the same projection, which is the representative
in $T_\perp$ of Wald's equivalence class~\cite[Sec.~9.2]{waldgr}.
In de Donder and Lorenz gauge the physical amplitudes are a symmetric
trace-free tensor $H$ and a one-form $\zeta$ on the screen. They account
for five gravitational and three Maxwell polarisations. Here $\zeta$
is in the physical normalisation of $\delta A$.

We denote screen projection by a hat and use the screen metric
to identify vectors and covectors. Put $v=-\widehat{\iota_N F}$.
For a screen vector $v$, define $C_v\zeta=v\times\zeta$ and
\[
 T_v\zeta=v\otimes\zeta+\zeta\otimes v-\tfrac23(v\cdot\zeta)I,
 \qquad R_v H=Hv .
\]
At order $\epsilon^{-1}$, the wave term in the Einstein equation
is $-\tfrac12\square H$ with the phase understood. Its source is the
trace-free screen projection of the contraction of $F$ with
$\delta F=\ii k\wedge\zeta/\epsilon+O(1)$, which gives
$-\ii T_v\zeta/(2\epsilon)$. In the Maxwell equation, the de Donder
condition cancels the trace variation of the volume against one
inverse metric variation. The other inverse metric variation gives
$\ii R_vH/\epsilon$ in the divergence. The Chern--Simons term
contributes the rotation of $\zeta$ about $v$. Combining the terms
gives
\begin{equation}
 (2\nabla_N+\nabla_aN^a)\binom{H}{\zeta}
 =\mathsf M_v\binom{H}{\zeta},\qquad
 \mathsf M_v=\begin{pmatrix}0&T_v\\-R_v&-2C_v/\sqrt3\end{pmatrix}.
 \label{eq:screen-transport}
\end{equation}
The covariant derivative here acts on screen tensors, since
$\nabla_N P^a{}_b=0$. For a check
of the Chern--Simons sign, take an oriented orthonormal coframe
$\hat e^0,\ldots,\hat e^4$, with $k=\hat e^0+\hat e^4$,
$F=\hat e^0\wedge\hat e^1$ and $\zeta=\hat e^2$. The screen is
oriented by $\hat e^1,\hat e^2,\hat e^3$. Then $v=\hat e^1$ and
$F\wedge k\wedge\zeta$ is the contraction of the volume form with
the vector dual to $\hat e^3$, as required for $C_v\zeta$.

Let $\mathsf J_v(H,\zeta)=([C_v,H],C_v\zeta)$ be the usual
rotation of the two amplitudes. The two combinations
\begin{equation}
 \mathsf J_v^{(3/2)}=\tfrac14(3\mathsf J_v-\sqrt3\,\mathsf M_v),
 \qquad
 \mathsf J_v^{(1/2)}=\tfrac14(\mathsf J_v+\sqrt3\,\mathsf M_v)
 \label{eq:screen-rotations}
\end{equation}
generate commuting rotations. To check this, use
$[C_v,C_w]=C_{v\times w}$ and
$-T_vR_w+T_wR_v=[C_{v\times w},\,\cdot\,]$ on trace-free tensors.
The other blocks give
$[\mathsf M_v,\mathsf M_w]=\mathsf J_{v\times w}
 +2\mathsf M_{v\times w}/\sqrt3$ and
$[\mathsf J_v,\mathsf M_w]=\mathsf M_{v\times w}$.
The eight-dimensional representation is the product of the
four-dimensional spin-$3/2$ and two-dimensional spin-$1/2$
representations. Indeed, for a unit $v$ take a complex transverse
vector $e$ with $C_ve=\ii e$. The tensor $e\otimes e$ with
$\zeta=0$ is killed by $\mathsf M_v$ and has weight two under
$\mathsf J_v$. It therefore has weights $3/2$ and $1/2$ under
the two commuting rotations. An irreducible component with
these two weights already has dimension at least $4\cdot2$.

After removing the common scalar expansion in
Eq.~\eqref{eq:screen-transport}, the connection along the ray is
\[
 \nabla_N-\tfrac12\mathsf M_v
 =\nabla_N+\tfrac{1}{2\sqrt3}\mathsf J_v^{(3/2)}
          -\tfrac{\sqrt3}{2}\mathsf J_v^{(1/2)} .
\]
The restriction of $\mathcal T(N,\,\cdot\,,\,\cdot\,)$ to the screen
acts as $C_v/\sqrt3$ after raising its output index. The two factors
therefore use torsions $\mathcal T$ and $-3\mathcal T$, respectively.
By Eq.~\eqref{eq:principal-cky}, $\widehat{\iota_N h}$ is parallel for the
first connection, since $\nabla^{\mathcal T}_N(\iota_N h)=-\xi(N)k$.

For the second connection seek a two-form $p$ obeying
\begin{equation}
 \nabla^{-3\mathcal T}_a p_{bc}
 =g_{ab}\xi^{(p)}_c-g_{ac}\xi^{(p)}_b+\Upsilon_{abc},
 \qquad \xi^{(p)}_c=\tfrac14g^{ab}\nabla^{-3\mathcal T}_a p_{bc},
 \label{eq:second-cky}
\end{equation}
where $\Upsilon$ is totally antisymmetric. The antisymmetric term
drops out on contraction with two copies of $N$. Hence
$\widehat{\iota_N p}$ is parallel for the second connection. In $h$, the
coefficient of $\dd x$ is affine in $y$, and the coefficient of
$\dd y$ is affine in $x$. We keep this dependence and take
$2\delta^2 p=\dd(x\ell_0+y\ell_1+xy\ell_2)$, where
the $\ell_j$ are constant one-forms in the Killing coordinates. Inserting this form into Eq.~\eqref{eq:second-cky}
gives linear equations for their coefficients. Appendix
\ref{sec:hintz-small-theorem} gives the three rows and the resulting
$\Upsilon$. In terms of $\xi^\sharp=\partial_t$, writing
$z=\delta+2q^2/D$, the result is
\begin{equation}
 p=\frac{1}{2\delta^2}\left(2[z^2-4q^2g(\xi^\sharp,\xi^\sharp)]h
 -8qz\,\iota_{\xi^\sharp}(\star h)
 +16q^2\xi\wedge\iota_{\xi^\sharp}h
 -\frac{4\lambda qD^3}{\sqrt3}F\right).
 \label{eq:cclp-second-form}
\end{equation}
We normalise $p$ so that $p=h$ at $q=0$. The ansatz gives
$\dd p=0$. The torsion derivative has a nonzero antisymmetric part
$\Upsilon$ at generic charge.

\subsection{First-order symmetry operators}

The rotations about $u_h=\widehat{\iota_N h}$ and $u_p=\widehat{\iota_N p}$
are preserved by Eq.~\eqref{eq:screen-transport}. Their sum
$\mathsf J_{u_h}^{(3/2)}+\mathsf J_{u_p}^{(1/2)}$ and the second
term alone are both linear in $k$. We take them as the leading
symbols of $S_1$ and $S_2$, respectively, with derivatives replaced
by $k$. The choice of the sum has a simple neutral limit, where it
becomes the common rotation $\mathsf J_{u_h}$.

To write these operators on spacetime fields, use the triples of
two-forms
\begin{equation}
 (W,Z,B)_1=\bigl(p-h,(3h+p)/4,(5h-p)/4\bigr),\qquad
 (W,Z,B)_2=\bigl(p,p/4,-p/4\bigr).
 \label{eq:lift-triples}
\end{equation}
Here $\star Z$ and $\star B$ give the two diagonal rotations.
The mixed blocks use $W$ and act from the Maxwell perturbation to
the metric perturbation and from the metric to the potential.
Write $f_Z=\star Z$, $f_B=\star B$, and $\gamma=\sqrt3/4$.
For any two-form $J$ define
$(Q_J\zeta)_a=(\star J)_{a\rho\sigma}\nabla^\rho\zeta^\sigma$.
On $(H,\delta A)$ the four derivative blocks are
\begin{align}
 (S_{gg}^{(1)}H)_{ab}
 &=2(f_Z)_{(a|\rho\sigma|}\nabla^\rho H^\sigma{}_{b)},\notag\\
 (S_{gA}^{(1)}\delta A)_{ab}
 &=\gamma\left[2W_{\rho(a}(\dd\delta A)^\rho{}_{b)}
               -\tfrac13 g_{ab}W_{\rho\sigma}(\dd\delta A)^{\rho\sigma}\right],
 \notag\\
 (S_{Ag}^{(1)}H)_a&=-\gamma W^{\rho\sigma}\nabla_\rho H_{a\sigma},
 &S_{AA}^{(1)}\delta A&=Q_B\delta A .
 \label{eq:coupled-gauge-principal}
\end{align}
For example, contracting $\star Z$ with $N$ gives the screen rotation
about $\widehat{\iota_N Z}$. In the mixed block from the potential,
$\dd\delta A$ gives $k\wedge\zeta$. Its screen trace-free part
is $\gamma T_{\widehat{\iota_N W}}\zeta$. These are the blocks obtained by
expanding Eq.~\eqref{eq:screen-rotations}.

The derivative blocks extend the short-wavelength action to
spacetime fields. To find the algebraic terms, apply these blocks to a pure
gauge perturbation. Comparing second derivatives of the gauge
parameters fixes the derivative part of the induced operator
$R_i$ on those parameters. The coefficient of $\nabla_a V_b$
then splits into an antisymmetric part and a symmetric part.
The antisymmetric part must agree with the action of $G R_i$,
since the metric variation contains only $\nabla_{(a}V_{b)}$.
The symmetric part fixes the algebraic terms acting on $H$.
Finally the terms proportional to the undifferentiated gauge
parameters determine the scalar and vector corrections in
Eq.~\eqref{eq:coupled-gauge-scalars}. This calculation is detailed
in Appendix~\ref{sec:hintz-small-theorem}.

With the algebraic terms included and the Maxwell component expressed
in the normalisation of Sec.~\ref{sec:background}, the operators obey
the following identities on a regular canonical patch with $qm\ne0$,
\begin{align}
 S_iG&=GR_i, & \mathcal L S_i&=S_i^\dagger\mathcal L,\notag\\
 [S_1,S_2]&=G\mathcal U+\mathcal V\mathcal L .
 \label{eq:lifts}
\end{align}
Here the dagger is the formal adjoint in the action pairing.
The first two identities ensure that each operator acts on solutions
modulo gauge. On a solution, the last identity reduces the commutator
to a gauge transformation. The checks are obtained by comparing
derivative coefficients and are given in Appendix~\ref{sec:app-operators}.
All coefficients depend only on $x,y$, so the operators preserve the
Fourier labels as well.

\subsection{The joint eigenvalue problem}

Fix the three Fourier labels and let $[\Phi]$ denote the gauge
class of a solution $\Phi=(H,\mathfrak a)$. We seek joint eigenstates
\begin{equation}
 S_1[\Phi]=\sigma[\Phi],\qquad S_2[\Phi]=\eta[\Phi].
 \label{eq:joint-symmetry-labels}
\end{equation}
The first eigenvalue equation and the field equations leave sixteen
independent physical data at an ordinary point. The identities
\eqref{eq:lifts} make this space invariant under $S_2$. To obtain its
matrix $E_\sigma$, apply $S_2$ to a basis of the sixteen data. This
requires field derivatives through third order, as described in
Appendix~\ref{sec:app-quartic}. The characteristic polynomial is
\begin{equation}
 \det(\eta\id-E_\sigma)=\mathcal Q_\sigma(\eta)^4,
 \qquad \deg_\eta\mathcal Q_\sigma=4.
 \label{eq:quartic}
\end{equation}
Each simple root $\eta$ leaves four data. The count follows from
the spin weights at large $\sigma$, together with analytic
continuation around the spatial singularities. The argument is given in
appendices~\ref{sec:app-cauchy} and~\ref{sec:sm-monodromy}.
The quartic is polynomial in the two separation constants and the
three canonical Fourier labels, with total degree four. To give its
homogeneous part, write $\mathcal B(k)$ for the quadratic in the Killing
momenta on the right of Eq.~\eqref{eq:second-form-square}, so that
$|\widehat{\iota_{k^\sharp}p}|^2=\alpha\mathcal K+\mathcal B(k)$.
The degree-four part is
\begin{equation}
 \frac{\left[\alpha(\sigma-\eta)^2-\eta^2+\mathcal B(k)/4\right]
       \left[\alpha(\sigma-\eta)^2-9\eta^2+9\mathcal B(k)/4\right]}
      {(\alpha-1)(\alpha-9)} .
 \label{eq:quartic-full-leading}
\end{equation}
The full polynomial is given in Eq.~\eqref{eq:short-quartic}.
Appendix~\ref{sec:app-cauchy} obtains it from the traces of
$E_\sigma$ and derives its lower-degree terms at a radial root.

\section{The angular and radial equations}
\label{sec:separation}

Fix a simple root $\eta$ of the quartic at a chosen $\sigma$.
We first choose four variables for the joint sector, then find a
basis in which the angular and radial derivatives act on separate
pairs of components.

\subsection{Four variables at fixed separation constants}
\label{sec:four-observations}

On the chart $k_\psi\ne0$, the vectors
$K_1=\partial_t-(k_t/k_\psi)\partial_\psi$ and
$K_2=\partial_\phi-(k_\phi/k_\psi)\partial_\psi$ annihilate the mode.
The gauge change of $\mathfrak a_1=\mathfrak a(K_1)$ and
$\mathfrak a_2=\mathfrak a(K_2)$ comes from the displacement of the
background potentials $-q/D$ and $-qy/D$. Inverting these two equations
gives the displacement to subtract,
\begin{equation}
 v=-\frac{D}{q}\bigl[(\mathfrak a_2-x\mathfrak a_1)\partial_x
                  +(\mathfrak a_2-y\mathfrak a_1)\partial_y\bigr] .
 \label{eq:electric-displacement}
\end{equation}
The remaining orbit component of the potential is removed by the
Maxwell gauge parameter, since $\partial_\psi\chi=-\ii k_\psi\chi$.
An orbit diffeomorphism leaves these potential components fixed.
Its effect on the metric orbit slots is $-\ii(k_iV_j+k_jV_i)$.
For $k_t\ne0$ we set the $tt$ slot to zero first, then the two
mixed time and azimuthal slots. The resulting conditions are
\[
 H_{tt}=H_{t\phi}=H_{t\psi}=0,\qquad
 \mathfrak a_t=\mathfrak a_\phi=\mathfrak a_\psi=0 .
\]
The three metric components in the base are now fixed. For the
fourth variable take the variation of the magnetic flux through
the three Killing directions at fixed $x,y$, with a weight $D$,
so that $W=D\delta(\star f_0)(K_1,K_2,\partial_\psi)$.
The determinant of $(K_1,K_2,\partial_\psi)$ in the Killing
basis is one. Using the coordinate volume form and $f_0^{xy}=0$
gives $W=D^2\delta f_0^{xy}/4$. Raising both indices of
Eq.~\eqref{eq:canonical-exterior} gives
$f_0^{ya}\partial_a=-4q \mathsf L_y/D^3$ and $f_0^{xa}\partial_a=-4q \mathsf L_x/D^3$,
where $\mathsf L_x,\mathsf L_y$ are the orbit vectors in Eq.~\eqref{eq:canonical-dual}.
Varying the lower form and the two inverse metrics now gives
\begin{equation}
 W=-4XY f_{xy}
     -\frac{4q}{D^2}\left[X H(\partial_x,\mathsf L_y)
                              +Y H(\partial_y,\mathsf L_x)\right].
 \label{eq:sm-magnetic}
\end{equation}
The first term comes from $f=\dd\mathfrak a$ and the two remaining
terms from the metric dependence of the Hodge star. The four
observations we use are
\begin{equation}
 \Obs=\left(X^2H_{xx}/D,\ XYH_{xy}/D,\ Y^2H_{yy}/D,\ W\right)^{\mathsf T}.
 \label{eq:obs}
\end{equation}
The weights compensate the inverse powers that appear when a smooth
tensor is written in the canonical coordinates at a simple root.
The normal-plane expansion is given in
appendix~\ref{sec:sm-lattices}.

A first-order equation for $W$ follows from Maxwell's equation
\eqref{eq:linear-maxwell-form}. In this gauge $\iota_{K_A}f=0$,
since $\mathfrak a(K_A)=0$. Also
$\iota_{K_2}\iota_{K_1}f_0=0$ because the background potential has only
Killing components and is independent of the Killing coordinates.
The double contraction of $2f_0\wedge f$ therefore vanishes.
Both $K_A$ annihilate the mode, so
$\iota_{K_2}\iota_{K_1}\delta(\star f_0)$ is closed and has
$\psi$ component $W/D$. Thus
\[
 \partial_i(W/D)=-\ii k_\psi
   \bigl(\iota_{K_2}\iota_{K_1}\delta(\star f_0)\bigr)_i,\qquad i=x,y .
\]
The right-hand side involves only first derivatives of the fields.
This lets us read off the derivatives of all four observations
using field derivatives through second order.

To calculate their equations, work at a point off the geometric
singularities where the four entries in Eq.~\eqref{eq:obs} determine
the solution. For each amplitude $f$, use its value and derivatives
$f,\partial_x f,\partial_y f,\partial_x^2 f,\partial_x\partial_y f,\partial_y^2 f$
at that point as column entries.
Write the eigenvalue equations of section~\ref{sec:symmetries} in
this gauge as $(S_i-\sigma_i)(H,\mathfrak a)=G\xi_i$, with
$(\sigma_1,\sigma_2)=(\sigma,\eta)$. The $\xi_i$ are gauge parameters
that account for the fact that the operators act on gauge classes.
There are $156$ entries, from fourteen field
components and two six-component $\xi_i$. The linear constraints are
the twenty field equations, the forty eigenvalue equations and the
eighty first derivatives of the eigenvalue equations. For example, a
term $c(x,y)\partial_y H_{xy}$ in a row contributes
$(\partial_x c)\partial_y H_{xy}+c\partial_x\partial_y H_{xy}$ to its
$x$ derivative.

Append the four rows giving $\Obs$ and prescribe their values.
Solving the linear equations gives the field values and both first
derivatives of $\Obs$. In particular,
\begin{equation}
 \partial_x\Obs=A_x\Obs,\qquad \partial_y\Obs=A_y\Obs .
 \label{eq:conn}
\end{equation}
The reconstruction matrix $\mathcal R$ reads the metric and
potential from the same elimination. To reproduce these matrices,
solve four times with the successive unit vectors as the
prescribed values of $\Obs$. The extracted quantities are the
four columns of $A_x,A_y$ and $\mathcal R$, respectively.
Equation~\eqref{eq:sm-cramer} gives the minor formula when derivatives
through second order suffice. More generally one can use any four
independent combinations of the field values and derivatives,
obtained by reducing the field and eigenvalue equations as described in
appendix~\ref{sec:app-cauchy}. The same argument then gives
Eq.~\eqref{eq:conn} with these data in place of $\Obs$.
Commuting the two derivatives gives the compatibility relation
$\partial_x A_y-\partial_y A_x=[A_x,A_y]$.

\subsection{A finite formula for the separated matrices}
\label{sec:finite-frames}

In the variables~\eqref{eq:obs}, both $A_x$ and $A_y$ can depend
on both coordinates. To separate them we also use the behaviour of
solutions under analytic continuation.
Appendix~\ref{sec:sm-monodromy} shows that continuing a solution
around the angular roots acts on one two-dimensional factor, while
continuation around the radial roots acts on the other. We use
this property to choose a basis on a line of constant $y$ and on
a line of constant $x$. In the resulting basis we will need one
two-component equation on each line.

Write $L_x=X$, $L_y=Y$ and assume $\lambda\ne0$. Appendix~\ref{sec:bounded-hom}
gives the construction for other choices of variables.

On an angular line let $d^x=(3,2,1,2)$, and on a radial line
let $d^y=(1,2,3,2)$. Set $s=1/z$ at infinity. At the three
roots of $L_z$ choose the two Fourier powers in
Eq.~\eqref{eq:indicial}, each occurring twice. At every other
finite point require the physical solution to be ordinary.
In particular the mixed diagonal is included among the ordinary
points of this extension. At infinity one can choose powers
$0,0$ or $+1,-1$ in each rank-two factor. Use $+1,-1$ only
when the infinity monodromy is nontrivial, and assign the
larger power to its eigenline.

We seek a frame $V_z$ of the extended connection, normalized by
$V_z(z_*)=I_4$. The bounds from the smooth normal plane and the
AdS expansion show that its columns are polynomial with row
degrees at most $d_i^z$ for the $+1,-1$ choice, or $d_i^z+1$
for the $0,0$ choice. At least one of the two extensions
admits a global frame. These statements are proved in
appendix~\ref{sec:app-scalar}. Thus there are at most twelve
coefficients per column in the first case and sixteen in
the second. Both matrices are obtained by linear equations
on these coefficients.

First determine the monic polynomial $C_z$ from the trace of the
connection on the coordinate line,
\begin{equation}
 C_z'=(\tr A_z)C_z,\qquad
 \deg C_z=\lim_{z\to\infty}z\tr A_z(z).
 \label{eq:trace-polynomial}
\end{equation}
The determinant connection in the chosen logarithmic extension
has trace zero, so $C_z$ is its determinant in the electric
observations. Its zeros are the finite places where those
observations lose rank in that extension. The degree is at most
twelve, or at most eight when the infinity monodromy is
nontrivial. The coefficients of $C_z$ come from a linear solve
in Eq.~\eqref{eq:trace-polynomial}. The remaining conditions on
a polynomial column $v$ are local and linear. For instance, if
the zero at an ordinary point $r$ has order $n_r$, impose
\begin{equation}
 \operatorname{pp}_{r}\bigl[(\partial_z-A_z)^{n_r}v\bigr]=0 ,
 \label{eq:ordinary-column-test}
\end{equation}
where $\operatorname{pp}_r$ denotes the negative Laurent powers.
At a simple ordinary zero this just puts $v(r)$ in the kernel
of the residue of $A_z$. The conditions at a pure root and at
infinity are given in appendix~\ref{sec:app-scalar}. Add the
four values of $v(z_*)$. More explicitly, let $\mathsf E_z(z)$
have columns $z^j e_i$ for the admissible powers in each row,
and let $\mathsf K_z$ be the matrix formed by applying all
the homogeneous local conditions to these columns. Then
\begin{equation}
 V_z(z)=\mathsf E_z(z)\,
 \left[\begin{pmatrix}\mathsf K_z\\ \mathsf E_z(z_*)\end{pmatrix}_I\right]^{-1}
 \begin{pmatrix}0\\ I_4\end{pmatrix}_I .
 \label{eq:frame-minor-direct}
\end{equation}
Here $I$ selects a nonzero full column minor. The four columns
use the same coefficient matrix. If the $+1,-1$ extension
fails the evaluation test, the $0,0$ extension supplies the frame.
The input $A_z$ is given by the physical readout
in Eq.~\eqref{eq:sm-cramer}, evaluated on the chosen line.
In the simple degree-eight chart its scaled numerator has
degree at most twelve. Thus thirteen generic ordinary evaluations suffice, provided the
linear system for the trace polynomial has full rank.

With the same infinity choice along neighbouring reference lines,
define
\begin{align}
 N_z(z)&=\frac{L_z(z)}{\lambda}\,
               V_z^{-1}(A_zV_z-\partial_z V_z),\qquad \deg N_z\le2 ,
 \label{eq:matrix-fuchsian-numerator}\\
 T(x,y)&=V_x(x;y)V_x(x_*;y)^{-1}V_y(y;x_*).
 \label{eq:frame}
\end{align}
In the first line $A_z$ is evaluated on the appropriate reference
line. Each numerator on its one-variable equation is trace-free.
In the second line the angular frame on the line at $y$
is evaluated also at $x=x_*$. The two transformed matrices
are $N_x/(X/\lambda)$ on $y=y_*$ and $N_y/(Y/\lambda)$ on
$x=x_*$. They depend only on their respective coordinates
and commute. Indeed the local extensions are preserved by
transverse transport. The transverse matrix in the angular frame
is therefore holomorphic on the entire angular sphere and
independent of $x$. After the radial change, compatibility
makes the angular matrix a horizontal endomorphism of the
radial system. This endomorphism preserves the radial extensions
and is consequently independent of $y$.

Each numerator acts on one factor of a constant tensor product
of two two-dimensional spaces. This follows from the angular
and radial monodromies: they commute, act irreducibly together,
and each acts nonscalarly. A simple module for one action and
its translates under the other give a tensor decomposition,
with both dimensions at least two. On the four data both are
therefore two. A constant identification $J$ is obtained by
choosing matrix units in the two commuting coefficient algebras,
as described in appendix~\ref{sec:app-scalar}.
The matrices on the two factors are $B_z$, with $u_z'=B_z u_z$.
They are found by the calculation on coordinate lines above.
Eliminating one component of $u_z$ now gives a scalar equation
on each line.

\subsection{The scalar equations and their coefficients}
\label{sec:scalar-equations}

For $\lambda\ne0$ we use the shifted normalisation, with powers
$+1,-1$ at infinity for the two-component system. The formulas below
also admit a flat limit. For generic parameters the angular and radial
equations are
\begin{equation}
 v_z''=\left(\frac{1}{z-t_z}-\frac{L_z'}{L_z}\right)v_z'
       +\left[\frac{J_z}{L_z^2}
          +\frac{1}{L_z}\left(\mathcal H_z-\frac{\pi_z}{z-t_z}\right)\right]v_z,
 \qquad (z,L_z)=(x,X),(y,Y).
 \label{eq:scalar}
\end{equation}
Here primes denote differentiation with respect to $z$. We give
the coefficients first and then derive Eq.~\eqref{eq:scalar}
from the two-component system. Section~\ref{sec:separated-boundaries}
gives the boundary conditions, and section~\ref{sec:unequal-spin-qnms}
shows how they enter the AdS calculation.

\paragraph{Input and separation constants.}
For a trial frequency $\omega$ and fixed azimuthal numbers
$(m_\phi,m_\psi)$, use the canonical Fourier labels
\eqref{eq:cclp-fourier-labels}. Take the polynomials $X,Y$ and
their coefficients from Eq.~\eqref{eq:canonical-polynomial-coefficients}.
Put $\gamma_x=ab$ and $\gamma_y=\mu=ab+q$.
The Fourier polynomial and the geometric part of the potential are
\begin{align}
 \ell_z(z)&=k_tz^2-k_\phi z+\gamma_z k_\psi,\notag\\
 J_z(z)&=\frac{k_\psi^2L_z(z)-\ell_z(z)^2}{4z}.
 \label{eq:indicial}
\end{align}
The numerator of $J_z$ vanishes at $z=0$, so $J_z$ is a polynomial.
For a trial $\sigma$, the possible values of $\eta$ are the roots of
\begin{align}
 0={}&(U^2-w)(U^2-9w)
      +\left(\tfrac14s_q^2-3C_2\right)U^2
      +8s_q Uw-\tfrac32s_q^2(U-s_q)V\notag\\
 &+(9C_2-\tfrac{19}{4}s_q^2)w-\tfrac14s_q^2(\tfrac12s_q^2-3C_2)
   +3(4U-s_q)n+9[k_t\bar k_\phi+\lambda(M_0/q-k_\psi^2)] .
 \label{eq:short-quartic}
\end{align}
The quantities entering the quartic and the scalar coefficients are
\begin{equation}
\begin{aligned}
 s_q&=\delta/q,\qquad C_*=C_2-\tfrac14s_q^2,\qquad M_0=\delta\mu+Y_1q,\\
 \bar k_\phi&=k_\phi-\tfrac12s_q k_\psi,\qquad n=k_t k_\psi,\qquad
 \beta=\tfrac14 C_*^2-\lambda M_0/q,\\
 U&=\sigma-\eta+\tfrac54s_q,\qquad
 V=\eta-\tfrac34s_q-\frac{C_2}{s_q}-\frac{4\lambda\mu}{s_q^2},\\
 w&=\frac{s_q^4 V^2-16[\lambda\bar k_\phi^2+C_* k_t\bar k_\phi
                                +(M_0/q)k_t^2]}{64\beta}.
\end{aligned}
\label{eq:quartic-variables}
\end{equation}

\paragraph{Angular and radial coefficients.}
\label{sec:explicit-accessories}
Put $u=(U-s_q)/3$ and $\chi=C_*-s_q^2/2$. Use $\gamma=\gamma_z$
in the equation for $z$, with the same $U,V,w$ on both lines.
\begin{align}
 D_z={}&u(u^2+s_q u-w-\chi/2)+\tfrac12n
           -s_q^2V/8-s_q C_*/4-\lambda\gamma ,
 \label{eq:accessory-regular-denominator}\\
 D_z(\mathcal H_z-w)={}&\frac{s_q^2 V}{16}(w-\chi/2-u^2)
    -\frac{\beta}{4}(s_q+2u)+\frac{s_q C_*}{4}w
    +\gamma(\lambda w-k_t^2/4)\notag\\
 &+\frac{C_* n+\bar k_\phi(s_q k_t+2\lambda k_\psi)}8 .
 \label{eq:accessory-regular-explicit}
\end{align}
After computing $\mathcal H=\mathcal H_z$, put
$r_*=\mathcal H-w$ and $\mathcal C=k_t^2-4\lambda\mathcal H$.
The remaining two coefficients are
\begin{align}
 \mathcal C t_z={}&4r_*(u^2-\mathcal H)+2C_*\mathcal H
       -\tfrac12 s_q^2uV+k_t\bar k_\phi-\beta ,
 \label{eq:accessory-position-explicit}\\
 \mathcal C\pi_z={}&\frac{s_q^2 V}{4}
   \left[s_q(\mathcal H-2u^2)-\tfrac12 n
               +u\left(3(w-u^2)+\tfrac12\chi+\tfrac{10}{3}r_*\right)\right]
       -\frac{\beta}{2}(3u^2+2s_q u+w-\chi/2)\notag\\
 &+r_*\left[2r_*\bigl(2r_*+3(w-u^2)\bigr)
            +\tfrac43 w(w-u^2)
            +\chi\left(u^2+\tfrac43 s_q u-r_*-\tfrac53w-\tfrac16\chi\right)
        \right.\notag\\
 &\hspace{3.4em}\left.
            -\tfrac43 s_q u(3u^2+2s_q u-2w)
            -\frac{\beta+2[(u+s_q)n+k_t\bar k_\phi-\lambda k_\psi^2]}3\right].
 \label{eq:accessory-derivative-explicit}
\end{align}
These expressions admit $\lambda=0$ wherever their denominators are
nonzero. Appendix~\ref{sec:accessory-derivation} derives them.

\paragraph{Reduction to scalar form.}
On either line take a row $e$ and set $v_z=e u_z$. Write
$e_1=e'+e B_z$ and $e_2=e_1'+e_1 B_z$, so that $v_z'=e_1u_z$
and $v_z''=e_2u_z$. Where $[e,e_1]\ne0$, with brackets denoting a
two-row determinant, this gives the scalar equation
\begin{equation}
 v_z''=\frac{[e,e_2]}{[e,e_1]}v_z'
                  +\frac{[e_2,e_1]}{[e,e_1]}v_z,\qquad z=x,y.
 \label{eq:scalar-general}
\end{equation}
For example, any row $e(z)$ whose value and derivative at $z_*$ make
the first two rows independent gives a valid choice. This formula
also applies to the flat specialization.

For $\lambda\ne0$ the finite-root powers fix the geometric part
of the scalar equation. At a root $r$ their squares are
$J_z(r)/L_z'(r)^2$.

Use a left eigenrow of the leading coefficient of the numerator
in Eq.~\eqref{eq:matrix-fuchsian-numerator}, with eigenvalue $-1$
for the shifted extension or $0$ for the unshifted extension.
For a nonzero leading coefficient its left eigenspace is one
active covector tensored with the inactive dual space, so every
nonzero row in it selects one copy of the active factor. If the
coefficient vanishes, choose a row from one copy using $J$.
In the two-dimensional basis starting with that row the matrix is
$B_z=\bigl(\begin{smallmatrix}a_z&\beta_z\\ c_z&-a_z\end{smallmatrix}\bigr)$.
The first row gives the other component as
$(v_z'-a_z v_z)/\beta_z$. Eliminating it gives
\begin{equation}
 v_z''=\frac{\beta_z'}{\beta_z}v_z'
     +\left(a_z'-a_z\frac{\beta_z'}{\beta_z}-\det B_z\right)v_z .
 \label{eq:scalar-tracefree}
\end{equation}
If the affine numerator of $\beta_z$ has a zero $t_z$ away from
the geometric roots, put $\pi_z=L_z(t_z)a_z(t_z)$. The physical
solutions are analytic there and the first row gives
$L_z(t_z)v_z'(t_z)=\pi_z v_z(t_z)$.

Subtract $J_z/L_z^2$ from the coefficient of $v_z$ in
Eq.~\eqref{eq:scalar-tracefree} and multiply the difference by $L_z$.
The resulting rational function has only the simple pole
$-\pi_z/(z-t_z)$ and is bounded at infinity. Its remaining term is a
constant $\mathcal H_z$, giving Eq.~\eqref{eq:scalar}.
Insert $v_z=v_0[1+\pi_z(z-t_z)/L_z(t_z)]+v_2(z-t_z)^2+\cdots$
and compare constant terms. The terms in $v_2$ and $L_z'(t_z)$
cancel, giving $\mathcal H_z=(\pi_z^2-J_z(t_z))/L_z(t_z)$.
This relation also provides a check on the explicit coefficients above.

There is also a short formula for the matrix in the shifted
normalisation. Use the row with leading eigenvalue $-\lambda$ as the
first component, and scale the second so that the upper off-diagonal
entry is $z-t_z$. Adding a constant multiple of the first component
to the second changes the diagonal entry by a multiple of $z-t_z$.
Use this freedom to make its linear coefficient zero. Suppressing the
subscript $z$, the matrix becomes
\begin{align}
 L B&=\begin{pmatrix}A(z)&z-t\\
    \big[J(z)+(\lambda(z-t)+\mathcal H)L(z)-A(z)^2\big]/(z-t)&-A(z)
    \end{pmatrix},\notag\\
 A(z)&=\pi-\lambda(z^2-t^2).
 \label{eq:scalar-compact-matrix}
\end{align}
Indeed $-\det(L B)$ agrees with $J$ at the three geometric roots.
The two polynomials differ by a linear multiple of $L$. Its leading
coefficient is $\lambda$, from the two eigenvalues of the leading
matrix, and its value at $t$ is $\mathcal H$. The lower entry is
polynomial since its numerator vanishes at $t$. Use
Eq.~\eqref{eq:scalar-compact-matrix} to integrate through $t$ if
it lies on the integration contour. Away from $t$ the second
component is $(Lv'-Av)/(z-t)$.
This form has no inverse powers of $\lambda$. If $t,\pi$ have finite limits and $t$
stays away from the finite geometric roots, the same expression gives
the flat limit. For $L=O(z^2)$ with leading coefficient one, the
scalar potential starts with $-k_t^2/(4z)$.

Both $t_z$ and $\pi_z$ can be read directly from the $4\times4$
numerator of Eq.~\eqref{eq:matrix-fuchsian-numerator}, before the
constant tensor identification. Write $N_z=N_0+zN_1+z^2N_2$, with the
coordinate understood, and let $eN_2=\rho e$, where $\rho=-1$ or $0$.
Choose an index $i$ with $e_i\ne0$ and a column $b$ such that $eb=0$
and $eN_1 b\ne0$. Then
\begin{equation}
 t_z=-\frac{eN_0b}{eN_1b},\qquad
 \pi_z=\lambda\left(\rho t_z^2+
            \frac{(eN_1)_i}{e_i}t_z+\frac{(eN_0)_i}{e_i}\right).
 \label{eq:accessory}
\end{equation}
For example, taking $b$ supported on slots $i,j$ with components
$-e_j,e_i$ gives the two coefficients of the cyclic minor. Its
quadratic term vanishes because $eN_2=\rho e$. At $t_z$, $eN_z(t_z)$
is proportional to $e$, which gives the second equality. Since
$N_z$ is quadratic, its three coefficients
can be read by evaluating Eq.~\eqref{eq:matrix-fuchsian-numerator}
at any three distinct ordinary points.

There is a trace formula for these quantities in the shifted
normalisation. For $P_\pm=(\id\pm N_2)/2$ and with a nonzero
denominator, it gives
\begin{align}
 t&=-\frac{\tr(P_-N_0P_+N_1)}{\tr(P_-N_1P_+N_1)},\notag\\
 \pi&=\frac{\lambda}{2}\tr(P_-N(t)),\qquad
 \mathcal H=\lambda t-C_2+\frac{k_t^2}{4\lambda}
                     -\lambda\tr(P_-N_1).
 \label{eq:accessory-traces}
\end{align}
For the first equality, $P_-N_0P_+$ and $P_-N_1P_+$ are proportional
on the active factor in the basis of eigenrows of $N_2$.
The trace pairs both with the same opposite off-diagonal block.
The second equality uses the two equal copies of the active factor.
In that diagonal basis the linear coefficient of the first diagonal
entry of $L B$ is $\lambda\tr(P_-N_1)/2$. Both off-diagonal
entries are affine, so comparing cubic coefficients in
$-\det(L B)=J+[\lambda(z-t)+\mathcal H]L$ gives the last equality.

The angular and radial coefficients are related by exchanging
the two polynomials in Eq.~\eqref{eq:canonical-polynomial-coefficients}.
With $\Gamma=-\lambda q^3/(X_1-Y_1)^2$, the substitution
\begin{equation}
 (x,y;\mu,q,X_1,Y_1;\sigma,\eta)
 \ \longmapsto\
 (y,x;\mu-q,-q,Y_1,X_1;\sigma+4\Gamma,\eta+4\Gamma)
 \label{eq:accessory-exchange}
\end{equation}
leaves $\lambda,C_2$ and the canonical Fourier labels fixed.
It exchanges $X$ and $Y$ and preserves the metric, volume form and
$F$. The potential changes by $-\sqrt3 q\,\dd\phi$.
Both principal forms are preserved, as follows directly from
Eq.~\eqref{eq:cclp-second-form} and the expression for $h$.
The bracket defining $u$ in Eq.~\eqref{eq:coupled-gauge-scalars}
changes by $5\lambda D^3$. In $c$, the change in the potential
contributes $-12\Gamma$ and the change in $\mu$ contributes
$16\Gamma$. Thus both scalar corrections increase by $4\Gamma$,
and the corrections for $S_1-S_2$ are invariant.
Equivalently, $\sigma-\eta$ and $\eta+2\Gamma$ are unchanged.

In Eq.~\eqref{eq:obs} the substitution interchanges the first and
third entries and multiplies all four entries by $-1$. It therefore
exchanges the two one-variable equations with their finite-root and
infinity normalisations. In a common choice of infinity extension the
radial $(t_y,\pi_y)$ is the angular $(t_x,\pi_x)$ evaluated on
the transformed parameters. This is a substitution in the canonical
coefficients, which may be continued algebraically outside their
Boyer--Lindquist ranges.

If the cyclic numerator is constant or its
zero meets a geometric root, Eq.~\eqref{eq:scalar-general}
still gives the scalar equation. In particular, when $\beta_z$
has a nonzero constant numerator the scalar equation is
\begin{equation}
 v_z''=-\frac{L_z'}{L_z}v_z'
              +\left(\frac{J_z}{L_z^2}+\frac{g_1 z+g_0}{L_z}\right)v_z .
 \label{eq:scalar-constant-cyclic}
\end{equation}
Here $g_1=-\lambda$ for the shifted extension and $g_1=0$ for
the unshifted one. The finite constant $g_0$ follows by evaluating
Eq.~\eqref{eq:scalar-tracefree} at any ordinary $z$.
To impose conditions on the physical fields, reconstruct them from
\begin{equation}
 (H,\delta A)=\mathcal R\,T J(u_x\otimes u_y).
 \label{eq:reconstruction}
\end{equation}
Here the two components of each $u_z$ are recovered from
$(v_z,v_z')$ by inverting the two scalar observation rows in the same
normalisation. If the frame of section~\ref{sec:finite-frames} uses the
unshifted powers, one can instead map the explicit scalar equations
directly to the four observations as in appendix~\ref{sec:bounded-hom}.
The four products of independent scalar solutions span the
local data in the joint sector.

\subsection{Boundary conditions}
\label{sec:separated-boundaries}

At an axis, introduce Cartesian coordinates in the plane of the
shrinking azimuthal circle. For example, a scalar component with
dependence $e^{\ii m_\phi\phi_{\rm BL}}$ at $\theta=0$ must have
a factor $(\sin\theta)^{|m_\phi|}$ multiplying a smooth function of
$\sin^2\theta$. For tensor or one-form components the corresponding
power is read in a smooth coframe, since its legs can carry
azimuthal weight. Applying this test to the reconstructed field
at both axes gives the angular condition on $\sigma,\eta$.

At a nonextremal outer horizon the ingoing condition is smoothness
in a regular advanced chart. In the stationary chart the corresponding
Fourier phase has factor
$(y-y_+)^{-\ii(\omega-m_\phi\Omega_a-m_\psi\Omega_b)/(4\pi T)}$.
It follows from the logarithmic term in the advanced time and
from corotation with $K$. The tensor components are tested after
transforming to the regular chart.

For asymptotically flat black holes, the condition at infinity is
outgoing radiation. In Eq.~\eqref{eq:scalar} with $\lambda=0$ and
finite $t_y$, changing to $r=\sqrt y$ gives a coefficient
$1/r+O(r^{-3})$ for $\partial_r v_y$ and $\omega^2+O(r^{-2})$ for
$v_y$ when all terms are on the left. Thus for $\omega\ne0$ the
outgoing solution is proportional to
$y^{-1/4}e^{+\ii\omega\sqrt y}[1+O(y^{-1/2})]$, defined by
continuation from $\operatorname{Im}\omega>0$.

For asymptotically AdS black holes we fix the boundary metric and
Maxwell source. Take a defining coordinate $\varrho\sim y^{-1/2}$ and use
Fefferman--Graham gauge. The two sources are
\[
 h_{(0)ij}=\lim_{\varrho\to0}\varrho^2H_{ij},\qquad
 \mathfrak a_{(0)i}=\lim_{\varrho\to0}\mathfrak a_i ,
\]
where $i,j$ are tangential. We set both to zero in the fixed
boundary frame and gauge. The order-$\varrho^2$ term of
$\varrho^2H_{ij}$ is determined by the metric source, so that
source-free tangential fields start at $H_{ij},\mathfrak a_i=O(y^{-1})$.
Appendix~\ref{sec:electric-chart-infinity} gives the expansion and
the resulting monodromy at infinity.

For the generic scalar equation~\eqref{eq:scalar} with finite $t_y$,
there is a direct radial condition. Set $s=1/y$ and
$h_y=\mathcal H_y-k_t^2/(4\lambda)$. The powers at $s=0$ are
$0$ and $1$. In the equation in $s$, the coefficient of
$\partial_s v_y$ is regular and that of $v_y$ on the right-hand
side starts with $h_y/(\lambda s)$. The two local solutions
can therefore be written as
\begin{equation}
 v_{\rm dec}=s+O(s^2),\qquad
 v_{\rm c}=1+\frac{h_y}{\lambda}v_{\rm dec}\log s+O(s).
 \label{eq:ads-radial-branches}
\end{equation}
If $h_y\ne0$, continuation around $s=0$ adds a nonzero multiple
of $v_{\rm dec}$ to $v_{\rm c}$. The metric and Maxwell sources
are single-valued, so the reconstructed field from $v_{\rm dec}$
has zero sources. Conversely, with both sources set to zero
the Fefferman--Graham expansion has no logarithms, and neither
does its scalar observation. Thus the source-free condition is
$v_y=O(y^{-1})$ in this normalisation when $h_y\ne0$. If the
logarithm in Eq.~\eqref{eq:ads-radial-branches} vanishes, or if
another scalar normalisation is needed, reconstruct the fields from
the two independent radial solutions using Eq.~\eqref{eq:reconstruction}
and take the common kernel of the two source conditions above.

\section{Quasinormal modes near supersymmetry}
\label{sec:unequal-spin-qnms}

We now solve the separated equations~\eqref{eq:scalar} with the AdS
boundary conditions of section~\ref{sec:separated-boundaries}. We
follow the quasinormal frequencies of black holes with unequal spins
as they are cooled towards supersymmetry. We set $L=1$ throughout this
section and first take $m_\phi=m_\psi=2$.
On the regular supersymmetric branch the parameters satisfy
\cite{cclp,gutowskireall}
\begin{equation}
 q=(a+b)(1+a)(1+b),\qquad m_{\rm BPS}=q(1+a+b),\qquad
 y_0=a+b+ab .
 \label{eq:unequal-bps-parameters}
\end{equation}
Here $y_0$ is the double root of $Y$. We fix $a$, $b$ and $q$ as in
Eq.~\eqref{eq:unequal-bps-parameters} and vary $m$ above $m_{\rm BPS}$.
At a given spin pair the two horizon angular velocities tend to one as
$m\to m_{\rm BPS}$, so the corotating threshold tends to $\omega=4$.

\subsection{Solving the angular and radial equations}

Take $b>a>0$ and put $s_x=(x+b^2)/(b^2-a^2)$ and $s_y=y_+/y$.
For the angular branch used here the larger Frobenius power at each
axis gives a smooth perturbation under the reconstruction in
Eq.~\eqref{eq:reconstruction}. The angular function then has a factor
$s_x(1-s_x)$. The radial function has an ingoing factor $(1-s_y)^p$,
with $p=-\ii(\omega-2\Omega_a-2\Omega_b)/(4\pi T)$.
Throughout the calculation $h_y\ne0$, so the fixed-source solution at
the AdS boundary has a factor $s_y$ by Eq.~\eqref{eq:ads-radial-branches}.
Thus we write
\begin{equation}
 \begin{aligned}
  v_x&=s_x(1-s_x)f_x(s_x), & v_y&=s_y(1-s_y)^p f_y(\xi),\\
  s_y&=1-\epsilon\left[(1+\epsilon^{-1})^{1-\xi}-1\right],
  & \epsilon&=\frac{y_+/y_--1}{2} .
 \end{aligned}
 \label{eq:unequal-collocation-ansatz}
\end{equation}
Here $y_-$ is the inner horizon root. The change of coordinate keeps
$\xi$ in $[0,1]$ and places more radial points close to the horizon as
the two roots approach one another.

We expand $f_x$ and $f_y$ in Chebyshev polynomials on $[0,1]$ and
impose their equations at the interior Chebyshev--Gauss points
\cite[App.~A]{dias_santos_way_numerics}. For trial $(\omega,\sigma,\eta)$,
we set the constant Chebyshev coefficient of each function to one and
solve all but one collocation equation for its remaining coefficients.
We then vary $(\omega,\sigma,\eta)$ until the two remaining collocation
equations and the quartic~\eqref{eq:short-quartic} vanish. This gives
two one-dimensional boundary value problems coupled by their common
frequency and separation constants.

At $(a,b)=(0.47,0.49)$ and $y_+=1.25$ we obtain the two frequencies in
table~\ref{tab:unequal-ode-frequencies}. The temperature is $T=0.03969588$.
We use $(N_x,N_y)=(18,44),(24,60),(30,76)$ collocation points.
The two frequencies change by less than $1.3\times10^{-10}$
across these resolutions.

\begin{table}[!htbp]
 \centering
 \begin{tabular}{ccc}
 \toprule
 $\omega L$ & $\sigma$ & $\eta$ \\
 \midrule
 $4.02021951-0.04737035\ii$ & $-1.52016374+0.04610548\ii$ & $3.91508477+0.02589127\ii$ \\
 $4.03314764-0.25729479\ii$ & $-1.53123907+0.25060402\ii$ & $3.90801908+0.14062998\ii$ \\
 \bottomrule
 \end{tabular}
 \caption{Two quasinormal frequencies and their separation constants for
 $(a/L,b/L)=(0.47,0.49)$, $q/L^2=2.102688$, $y_+/L^2=1.25$ and
 $(m_\phi,m_\psi)=(2,2)$. The perturbations are ingoing at the future
 horizon and fix the boundary metric and Maxwell source.}
 \label{tab:unequal-ode-frequencies}
\end{table}

\subsection{Approach to the supersymmetric threshold}

We follow the less damped frequency in table~\ref{tab:unequal-ode-frequencies}
as we decrease the mass at fixed spins and charge. For example, at
$TL=0.00246520$ it has reached
\begin{equation}
 \omega L=4.00045532-0.00441764\ii .
 \label{eq:unequal-cold-frequency}
\end{equation}
The frequency approaches the corotating threshold and the damping
decreases. Over this continuation the quantity
$(\omega-2\Omega_a-2\Omega_b)/(2\pi T)$ stays finite. This is consistent
with damping that vanishes linearly with temperature.

\begin{figure}[!htbp]
 \centering
 \includegraphics[width=\textwidth]{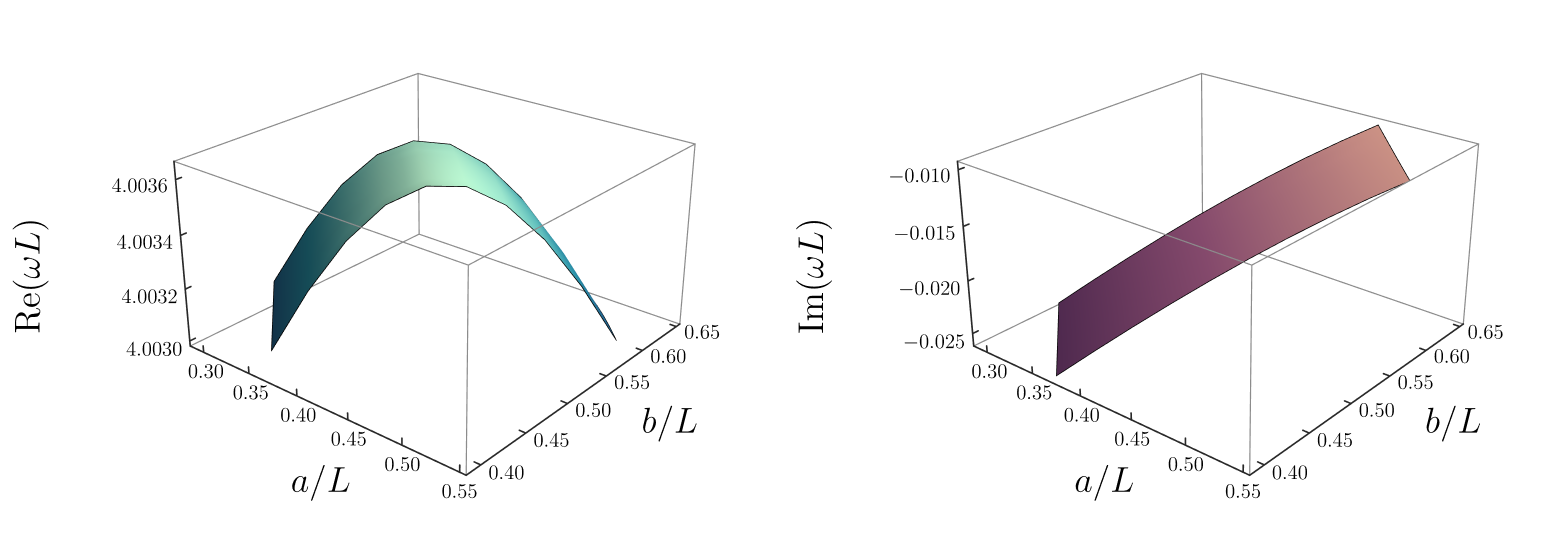}
 \caption{Real and imaginary parts of the same $(m_\phi,m_\psi)=(2,2)$
 quasinormal-mode branch for $90$ charged rotating AdS black holes at
 $TL=0.01$. For each spin pair the charge is set to its supersymmetric
 value $q/L^2=(a/L+b/L)(1+a/L)(1+b/L)$ and the mass is chosen to give the
 stated temperature. The spin coordinates therefore also label the
 supersymmetric endpoints obtained by cooling at fixed charge and spins.
 The patch has $0.38\leq(a+b)/(2L)\leq0.56$ and
 $0.01\leq(b-a)/(2L)\leq0.09$.
 The surfaces interpolate frequencies computed by collocating the two
 separated ODEs.}
 \label{fig:unequal-ode-spin-plane}
\end{figure}

To see how the less damped mode depends on the spins, we repeat the
calculation on a two-dimensional slice at $TL=0.01$. The real part
varies by less than $7\times10^{-4}/L$ across the region in
figure~\ref{fig:unequal-ode-spin-plane}, while the magnitude of the
imaginary part changes by a factor of about $2.7$.

We also cool black holes at the reference spins with unequal Fourier
labels. Write
\begin{equation}
 \zeta=\frac{\omega-m_\phi\Omega_a-m_\psi\Omega_b}{2\pi T}.
 \label{eq:bps-scaled-frequency}
\end{equation}
In the angular equation we use the powers $|m_\psi|/2$ at $x=-b^2$
and $|m_\phi|/2$ at $x=-a^2$. To check this choice on the reconstructed
horizon screen, put $Z=\rho e^{\ii\alpha}$ at either axis, with
$\rho^2=s_x$ or $1-s_x$ and $m_\alpha$ the corresponding Fourier
number. A component multiplying $n_+$ factors of $\dd Z/Z$ and
$n_-$ factors of $\dd\bar Z/\bar Z$ must contain the power
$\rho^{n_++n_-+|m_\alpha-n_++n_-|}$ times a smooth function of
$\rho^2$. This follows by writing the component in the smooth coframe
$\dd Z,\dd\bar Z$. We checked these powers numerically at both axes for the modes in
tables~\ref{tab:unequal-ode-frequencies} and~\ref{tab:bps-fourier-cooling}.
For this check one can use the horizon data of
appendix~\ref{sec:accessory-derivation}. To obtain the ingoing data
from the retarded chart of appendix~\ref{sec:app-quartic}, evaluate
the horizon equations at $(-\omega,-m_\phi,-m_\psi)$ and then reverse
the three Killing coordinates and the sign of the potential.

The radial boundary conditions are the
same as above, with ingoing power $-\ii\zeta/2$. At the lowest
temperatures we impose the ingoing and decaying Frobenius solutions
at radii within their respective convergence discs and collocate
between those radii. For the $(4,-2)$ mode we collocate the two-component
angular equation~\eqref{eq:scalar-compact-matrix} on two Chebyshev--Gauss--Lobatto
grids, one from each axis to the midpoint. There the two regular
solutions must be proportional. In the radial problem we match
the two logarithmic derivatives at
$1-s_y=\min(0.4,\sqrt{\epsilon})$.
Table~\ref{tab:bps-fourier-cooling} shows how the
scaled frequencies change with temperature. The $(3,2)$ and $(2,3)$
modes both approach $\omega L=5$, but their limiting values of $\zeta$
differ at fixed unequal spins. The mixed-sign pair gives a second test in
which the angular
separation parameter at the threshold has to be computed.

\begin{table}[!htbp]
 \centering
 \begin{tabular}{ccccc}
 \toprule
 $(m_\phi,m_\psi)$ & $n$ & $TL$ & $\zeta$ from collocation
    & $\zeta$ as $T\to0$ \\
 \midrule
 $(2,2)$ & 0 & $6.97615\times10^{-4}$ & $0.4182924-0.2965874\ii$
    & $0.4037883-0.3058487\ii$ \\
 $(3,2)$ & 1 & $1.39406\times10^{-3}$ & $0.5426639-1.3704244\ii$
    & $0.5076046-1.3832648\ii$ \\
         &   & $6.97615\times10^{-4}$ & $0.5286201-1.3756192\ii$ & \\
 $(2,3)$ & 1 & $1.39406\times10^{-3}$ & $0.5375461-1.3681278\ii$
    & $0.5018662-1.3813569\ii$ \\
         &   & $6.97615\times10^{-4}$ & $0.5232953-1.3734660\ii$ & \\
 $(4,-2)$ & 0 & $2.09454\times10^{-5}$ & $0.2191118-0.4547198\ii$
    & $0.2191094-0.4547128\ii$ \\
          &   & $6.98193\times10^{-6}$ & $0.219110-0.454715\ii$ & \\
 \bottomrule
 \end{tabular}
 \caption{Scaled quasinormal frequencies
 $\zeta=(\omega-m_\phi\Omega_a-m_\psi\Omega_b)/(2\pi T)$ for
 $(a/L,b/L)=(0.47,0.49)$ and $q/L^2=2.102688$. The perturbations are
 ingoing at the future horizon and fix the AdS metric and Maxwell
 sources. For each pole labelled by $n$, the last column gives the
 limiting value from Eq.~\eqref{eq:bps-pole-spectrum}.}
 \label{tab:bps-fourier-cooling}
\end{table}

\subsection{Matching the throat to the AdS exterior}
\label{sec:bps-matching}

To obtain the limiting frequencies in the last column of
table~\ref{tab:bps-fourier-cooling}, we first solve the angular
equation at the corotating threshold. Its separation constant fixes
the radial powers in the throat. We then match the ingoing throat
solution to the exterior solution that fixes both AdS sources.
Keeping $m_\phi$ and $m_\psi$ independent, put
\begin{equation}
 d=y_+-y_-,\qquad c_0=y_0+(1+a+b)^2,\qquad
 \omega_0=m_\phi+m_\psi,\qquad K_0=\frac{k_t^2}{4}.
\end{equation}
Here and below the canonical Fourier numbers in the limiting
coefficients are evaluated at $\omega_0$. We use the two combinations
\begin{equation}
 e=\frac{2y_0k_t-k_\phi}{2\sqrt{y_0}\,c_0},\qquad
 \nu_0=\frac{m_\phi(1-a^2)+m_\psi(1-b^2)}{2c_0}.
 \label{eq:bps-fourier-combinations}
\end{equation}

First determine the angular separation parameter at the threshold.
On the BPS background, $s_q=2(1+a+b)$, $C_*=-2y_0$,
$\mu=s_qy_0/2$ and $\bar k_\phi=y_0k_t$. Splitting the double root
gives $y_+-y_0=d/2+O(d^2)$ and
$m-m_{\rm BPS}=c_0d^2/(8y_0)+O(d^3)$. Hence $\beta=O(d^2)$,
and at fixed $\zeta$ we have $\omega-\omega_0=O(d)$ and
$A_{\rm F}=\bar k_\phi+C_*k_t/2=O(d)$.
The definition of $w$ in Eq.~\eqref{eq:quartic-variables} can be
written as
\begin{equation}
 \left(\frac{s_q^2V}{4}\right)^2
   = A_{\rm F}^2+4\beta(w-k_t^2/4).
\end{equation}
Thus $V=O(d)$ when $w$ has a finite limit. To find that limit $w_0$,
set $V=\beta=0$ and $\bar k_\phi=y_0k_t$ in the quartic and in the
angular coefficients, keeping $w$ as an independent variable. Solve
Eq.~\eqref{eq:scalar} with the regular powers at both axes. A vanishing
accessory denominator calls for taking the limit along the angular
solution. The sign of $V$ in the finite-temperature problem is
followed by continuing the chosen angular branch.

For the same-sign modes in table~\ref{tab:bps-fourier-cooling} the
branch has $w_0=K_0$. Its angular solution at the threshold is
proportional to
\begin{equation}
 (x+b^2)^{m_\psi/2}(-x-a^2)^{m_\phi/2}
 (1+x)^{-(m_\phi+m_\psi)/2}.
\end{equation}
To check it, multiply its logarithmic derivative by $X$ and call the
result $B(x)$. This is linear in $x$. Evaluating $B^2$ at the three
roots of $X$ gives $B^2=J_x+K_0X$, since both sides are quadratic.
Substitution in the angular equation then gives the required
solution for $\mathcal H_x=K_0$ and $\pi_x=B(t_x)$. For the
$(4,-2)$ mode, angular regularity instead gives $w_0=1.21626598$
at the reference spins, with $K_0=0.3025$.

Next consider the radial equation at $\omega=\omega_0$. With
$u=y-y_0$, the two polynomials needed in Eq.~\eqref{eq:indicial} are
$Y=u^2(u+c_0)$ and $\ell_y=u[k_t(y+y_0)-k_\phi]$. Substituting
them gives
\begin{equation}
 \frac{J_y}{Y}+K_0=\frac{c_0^2\nu_0^2}{u+c_0}.
 \label{eq:bps-threshold-radial-identity}
\end{equation}
For example, after multiplying by $u+c_0$, the pole at $y=0$
cancels by $\mu=(1+a+b)y_0$. The remaining constant follows by
evaluating at $u=-c_0$. The BPS identities above reduce the right-hand
side of Eq.~\eqref{eq:accessory-regular-explicit} to zero on the
radial line, so $\mathcal H_y\to w_0$ when $D_y$ has a nonzero
limit. On such a branch with $w_0\ne K_0$,
Eqs.~\eqref{eq:accessory-position-explicit} and
\eqref{eq:accessory-derivative-explicit} then give
$t_y=y_0+O(d)$ and $\pi_y=O(d)$.

For the same-sign modes with $w_0=K_0$, the denominator
$\mathcal C=k_t^2-4\mathcal H_y$ in the formula for $t_y$ also
vanishes at the threshold. On the angular branch used here,
$U=U_0+O(d)$ and $w=k_t^2/4+O(d)$, with
$s_q^2 V/4=A_{\rm F}+O(d^2)$. At the threshold the quartic has the factor
\[
 F(U)=(U+k_t)^2-K_0-3k_\psi-s_q^2/4-s_q k_t/2+3y_0 .
\]
These modes select its larger root $U_0$. Write
$u_0=(U_0-s_q)/3$ and denote the nonzero limiting value of $D_y$ by
$D_y^{(0)}$. To expand Eq.~\eqref{eq:accessory-position-explicit},
subtract $y_0\mathcal C$ from both sides and eliminate
$\mathcal H_y-w$ using Eq.~\eqref{eq:accessory-regular-explicit}.
The result to first order is
\[
 \mathcal C(t_y-y_0)=
 -A_{\rm F}\,\frac{(k_t-2u_0)^2 F(U_0)}{12D_y^{(0)}}+O(d^2).
\]
Hence $t_y=y_0+O(d)$ wherever $\mathcal C/d$ has a finite nonzero
limit on this branch. At that point $Y(t_y)=O(d^2)$ and
$\ell_y(t_y)=O(d)$, so $\pi_y^2=J_y(t_y)+\mathcal H_yY(t_y)$ gives
$\pi_y=O(d)$. This calculation uses only the angular branch and
applies before the radial boundary condition is imposed. Define
\begin{equation}
 \nu^2=\nu_0^2+\frac{w_0-K_0}{c_0}.
 \label{eq:bps-matching-exponent}
\end{equation}

In the throat we keep $R=(y-y_+)/d$ and $\zeta$ fixed as $d\to0$.
Write $P=R(R+1)$. The radial polynomial is $Y=c_0d^2P+O(d^3)$,
and the temperature formula gives
\begin{equation}
 \frac{\ell_y(y)}{2\sqrt{y_0}\,c_0d}
   =\frac{\zeta}{2}+eR+O(d).
\end{equation}
It is convenient to take this limit in the two-component equation
\eqref{eq:scalar-compact-matrix}. With
$\tau=\lim(t_y-y_+)/d$, $\kappa=\lim\pi_y/(c_0d)$, and
$g=2y_0/c_0$, it becomes
\begin{align}
 P\partial_R{\bf v}&=
 \begin{pmatrix}
 D & (R-\tau)/c_0\\
 c_0(\mathcal P-D^2)/(R-\tau) & -D
 \end{pmatrix}{\bf v},\qquad D=\kappa-g(R-\tau),
 \label{eq:bps-throat-matrix}\\
 \mathcal P&=-\left(\frac{\zeta}{2}+eR\right)^2
             +(e^2+\nu^2)P . \notag
\end{align}
Here \eqref{eq:bps-threshold-radial-identity} fixes the coefficient
of $P$. The apparent-point identity
$J_y(t_y)+\mathcal H_yY(t_y)=\pi_y^2$ gives
$\mathcal P(\tau)=\kappa^2$. The matrix in
Eq.~\eqref{eq:bps-throat-matrix} is therefore linear in $R$.

The coefficient of $R$ has eigenvalues $\pm\nu$ and eigenvectors
$(1,c_0(g\pm\nu))^{\rm T}$. Let $f$ be the component along the
eigenvector of eigenvalue $-\nu$. In this basis the first row has
diagonal entry $a_0-\nu R$ and constant upper off-diagonal entry
$b_*$. Comparing the term linear in $R$ in the determinant gives
$a_0=-(e^2+\nu^2-e\zeta)/(2\nu)$, and the basis change gives
$b_*=a_0+\kappa-\nu\tau$. Applying $P\partial_R$ to the first row
and using the second row to eliminate the other component gives
\begin{equation}
 (Pf')'+\left[
 \frac{(\zeta/2+eR)^2}{P}-e^2+\nu(1-\nu)\right]f=0.
 \label{eq:bps-throat-scalar}
\end{equation}
The ingoing solution, in $s=R/(1+R)$, is
\begin{equation}
 f=s^{-\ii\zeta/2}(1-s)^\nu
 {}_2F_1(\nu-\ii e,\nu-\ii\zeta+\ii e;1-\ii\zeta;s).
\end{equation}
At large $R$, let $F_-$ and $F_+$ be the coefficients of
$R^{-\nu}$ and $R^{\nu-1}$ in $f$. The corresponding coefficients
$C_\pm$ of $R^{\pm\nu}$ in the original master field are
$C_-=F_-$ and $C_+=(2\nu-1)F_+/b_*$. The latter relation follows
by recovering the second component from the first row. Thus the
hypergeometric connection formula gives
\begin{equation}
 \frac{C_+}{C_-}=
 \frac{\Gamma(2\nu)}{b_*\Gamma(1-2\nu)}
 \frac{\Gamma(1-\nu-\ii\zeta+\ii e)\Gamma(1-\nu-\ii e)}
      {\Gamma(\nu-\ii\zeta+\ii e)\Gamma(\nu-\ii e)} .
 \label{eq:bps-throat-ratio}
\end{equation}
If $b_*$ vanishes, the ingoing solution of
Eq.~\eqref{eq:bps-throat-matrix} should be used to decide whether
the ratio has a genuine zero. In particular, a zero of $b_*$ can
cancel the zero from the inverse gamma function at $n=0$.
For example, at $\zeta=e-\ii\nu$ the apparent-point identity becomes
$\kappa^2=[\nu(\tau+1/2)+\ii e/2]^2$. Only the sign giving
$\kappa=\nu(\tau+1/2)+\ii e/2$ makes $b_*$ vanish when this bracket
is nonzero. For each $n=0$ branch in
table~\ref{tab:bps-fourier-cooling} we kept $\zeta=e-\ii\nu$ fixed
and solved the angular problem as $d$ decreased. Extrapolating
$a_0+\pi_y/(c_0d)-\nu(t_y-y_+)/d$ gives
$b_*\simeq 2.06\ii$ for $(2,2)$ and $b_*\simeq 0.00895\ii$ for $(4,-2)$.

In the exterior we put $z=u/(u+c_0)$. At the threshold, multiplying
Eq.~\eqref{eq:scalar} by $Y/u$ and using
Eq.~\eqref{eq:bps-threshold-radial-identity} gives
\begin{equation}
 \frac{\dd}{\dd z}\left(z\frac{\dd v_y}{\dd z}\right)=
 \left[\frac{\nu^2}{z}+\frac{w_0-K_0}{c_0(1-z)}\right]v_y .
 \label{eq:unequal-threshold-equation}
\end{equation}
Writing $v_y=z^p F$ for $p=\pm\nu$ gives the exterior solutions and
their constant terms at infinity,
\begin{equation}
 \begin{aligned}
 v_p&=z^p\,{}_2F_1(p+\nu_0,p-\nu_0;1+2p;z),\\
 S_p=v_p(1)&=\frac{\Gamma(1+2p)}
                  {\Gamma(1+p+\nu_0)\Gamma(1+p-\nu_0)} .
 \end{aligned}
\end{equation}
For $w_0=K_0$ this reduces to $v_\pm=z^{\pm\nu}$ with
$S_\pm=1$, where $S_\pm=S_{\pm\nu}$. At positive temperature the
source-free condition selects the power-one solution in
Eq.~\eqref{eq:ads-radial-branches}. Its Taylor series at infinity
has a regular limit even if $h_y$ tends to zero. In fact, after
normalising the leading coefficient, the denominators in the
recurrence for the higher coefficients are $j(j+1)$, $j\geq1$.
Hence the limiting exterior solution has zero constant term.

Finally, match the two powers where $d\ll u\ll c_0$, as in
AdS$_2$ matching~\cite{faulkner}. Since $R\sim u/d$ and
$z\sim u/c_0$, the coefficients of $v_{\pm\nu}$ in the exterior
solution are $C_\pm(c_0/d)^{\pm\nu}$ to leading order. The vanishing
of the constant term then requires
\begin{equation}
 S_+C_+ + (d/c_0)^{2\nu}S_-C_-=0
 \label{eq:bps-throat-matching}
\end{equation}
at the order of the matching. For real positive $\nu$, $2\nu$
noninteger, $S_+\ne0$ and a simple zero of \eqref{eq:bps-throat-ratio},
the leading frequencies are
\begin{equation}
 \omega_n=m_\phi\Omega_a+m_\psi\Omega_b+
    2\pi T\bigl[e-\ii(n+\nu)+o(1)\bigr],
 \qquad n=0,1,2,\ldots .
 \label{eq:bps-pole-spectrum}
\end{equation}
For $0<2\nu<1$, expanding \eqref{eq:bps-throat-matching} about
$\zeta_n^{(0)}=e-\ii(n+\nu)$ gives the first correction to $\zeta$,
\begin{equation}
 -\frac{S_-}{S_+}\,
 \frac{(d/c_0)^{2\nu}}
      {\left.\partial_\zeta(C_+/C_-)\right|_{\zeta_n^{(0)}}}.
\end{equation}
The correction from the exterior in this range is larger than the
regular order-$d$ corrections in $\zeta$. In particular, the
$(4,-2)$ solution has $\nu=0.45471283$ and the limiting frequency
in table~\ref{tab:bps-fourier-cooling}.
For imaginary $\nu$ both terms in \eqref{eq:bps-throat-matching}
must be kept. Repeated or resonant powers require a logarithmic
basis. The calculation describes the approach to supersymmetry
from positive temperature. The response at exact supersymmetry
requires imposing the boundary conditions at the double root.
\section{Mode stability at exact supersymmetry}
\label{sec:susy-mode-stability}

The modes followed in section~\ref{sec:unequal-spin-qnms} approach
the real axis from below as the temperature goes to zero. Could a
different mode grow on the supersymmetric black hole itself? We show
that on a regular supersymmetric \CCLP{} black hole with independent
spins, every mode with $\operatorname{Im}\omega>0$ that is smooth at
the future horizon and fixes both AdS sources is pure gauge. We use
the Killing spinor of the background and the full linearised metric
and Maxwell equations. The perturbation need not preserve
supersymmetry, and the proof is independent of separation.

\subsection{The two ends of a stationary slice}

The vector constructed from the preserved Killing spinor is the horizon
generator~\cite{cclp}. Its normalisation and the frequency measured along
it are
\begin{equation}
 K=\partial_{t_{\rm BL}}+L^{-1}
       (\partial_{\phi_{\rm BL}}+\partial_{\psi_{\rm BL}}),
 \qquad
 \widehat\omega=\omega-\frac{m_\phi+m_\psi}{L}.
 \label{eq:susy-mode-frequency}
\end{equation}
To examine the horizon set $L=1$, write $u=y-y_0$ and
$c_0=y_0+(1+a+b)^2$, and use the supersymmetric parameters in
eq.~\eqref{eq:unequal-bps-parameters}. The functions in
eq.~\eqref{eq:bl-metric} then give
\begin{equation}
 Y=u^2(u+c_0),\qquad g(K,K)=-\frac{u^2}{\rho^4}.
 \label{eq:susy-mode-geometry}
\end{equation}
For the second identity, the terms in $g(K,K)$ independent of $m,q$
sum to $-1$. Use $q\,\ell_{\rm BL}(K)=\rho^2-u$ and
$(m/q+ab)\ell_{\rm BL}(K)=1+\nu_{\rm BL}(K)$ to complete the square.

A slice $\Sigma$ of constant $t_{\rm BL}$ is spacelike on the regular
exterior. It is complete, with a cylindrical end at the horizon, since
$g_{yy}=\rho^2/(4Y)$, and an asymptotically hyperbolic end at infinity.
The slice has zero mean curvature. Its metric is stationary, and the
shift has only azimuthal components, independent of the two azimuthal
angles. The mean curvature is therefore proportional to the divergence
of the shift, which is zero.

The leading radial term in the advanced time is found from
$\sqrt{g_{yy}}/N$, where $N$ is the lapse of the stationary slices.
The squared lapse is minus the determinant of the $(t_{\rm BL},\phi_{\rm BL},
\psi_{\rm BL})$ block divided by that of the $(\phi_{\rm BL},\psi_{\rm BL})$
block. The first determinant is
$-Y\Delta_\theta\sin^2\theta\cos^2\theta/(\Xi_a^2\Xi_b^2)$ by
eq.~\eqref{eq:bl-metric}. The second, evaluated at the horizon, is
$\mathcal H_0^2\Delta_\theta\sin^2\theta\cos^2\theta/
(y_0\rho_0^2\Xi_a^2\Xi_b^2)$, where
$\rho_0^2=\rho^2|_{y_0}$ and
$\mathcal H_0=(y_0+a^2)(y_0+b^2)+abq=qy_0$.
Integration gives the leading term
\begin{equation}
 r_*=-\frac{\mathcal H_0}{2c_0\sqrt{y_0}\,u}+O(\log u).
\end{equation}
The ingoing angles have leading radial shifts $\Omega_a r_*$ and
$\Omega_b r_*$, since the stationary shift approaches minus the horizon
angular velocity. On a stationary slice the ingoing mode thus has the
factor $e^{-\ii\widehat\omega r_*}$, up to powers of $u$. For
$\operatorname{Im}\omega>0$ it decays faster than any power at the
cylindrical end, including after changing from a regular ingoing frame
to the slice frame or taking derivatives. The background Killing spinor
extends in an ingoing frame by radial transport with its smooth
connection, using a gauge for $A$ regular at the horizon.

At infinity take $R\sim\sqrt y$ to be an asymptotic AdS radius. In
Fefferman--Graham gauge the fixed sources give the orthonormal-frame
orders $H=O(R^{-4})$ and $\mathfrak a=O(R^{-3})$, with the same
bounds for their first covariant derivatives. The gauge can be chosen
near infinity and extended with a radial cutoff. The Killing spinor is
$O(R^{1/2})$, by its radial equation in asymptotically AdS space. The
volume measure on $\Sigma$ is comparable to $R^2\dd R\,\dd\Omega_3$.

\subsection{A conserved pairing for the gravitino}

Let $\epsilon$ be the background Killing spinor. In mostly-plus signature
the derivative in its equation has the form~\cite[Sec.~2]{papadimitrioucurrent}
\begin{equation}
 \mathcal D_\mu=\nabla_\mu-\ii q_s A_\mu+\mu_s\gamma_\mu+
    \ii p_s(\gamma_\mu{}^{\nu\rho}-4\delta_\mu^\nu\gamma^\rho)F_{\nu\rho}.
 \label{eq:susy-mode-spinor-derivative}
\end{equation}
Here the three-index gamma matrix is totally antisymmetrised,
$q_s,p_s,\mu_s$ are real and $|\mu_s|=1/(2L)$. The argument below
uses the same form in the conjugate charge sector.

The gravitino equation on a bosonic solution and its gauge change are
\begin{equation}
 \gamma^{\mu\nu\rho}\mathcal D_\nu\Psi_\rho=0,\qquad
 \Psi_\mu\longmapsto\Psi_\mu+\mathcal D_\mu\eta .
 \label{eq:susy-mode-gravitino}
\end{equation}
To obtain the first equation, the kinetic term of the gravitino action
fixes the operator up to a zeroth-order term $M^{\mu\rho}\Psi_\rho$.
Acting on $\mathcal D_\rho\eta$, the operator displayed in
eq.~\eqref{eq:susy-mode-gravitino} gives a curvature term with no
derivatives of $\eta$, by antisymmetry in $\nu,\rho$. The full operator
annihilates $\mathcal D_\rho\eta$ by local supersymmetry.
Comparing the first derivatives of $\eta$ gives $M^{\mu\rho}=0$.

The quadratic gravitino action is real, so its Green current is
conserved for two solutions. Its normal component, obtained by
expanding $\gamma^{i0j}$ in an orthonormal frame adapted to $\Sigma$,
gives the pairing, with a choice of overall sign,
\begin{equation}
 B_\Sigma(\Psi,\Upsilon)=\int_\Sigma
    \left[\Psi_i^\dagger\Upsilon^i
    -(\gamma^i\Psi_i)^\dagger(\gamma^j\Upsilon_j)\right]\dd\Sigma .
 \label{eq:susy-mode-pairing}
\end{equation}
For a compactly supported spinor $\eta$ on $\Sigma$,
$\mathcal D_i\eta$ pairs to zero against any solution. Extend $\eta$
with compact support in spacetime. The corresponding gauge solution
vanishes on an earlier slice and its mixed current has zero flux at
both ends. In particular, with $W=\gamma^i\mathcal D_i$,
\begin{equation}
 \|\mathcal D_\Sigma\eta\|_2^2=\|W\eta\|_2^2,\qquad \eta\in C_c^\infty(\Sigma).
 \label{eq:susy-mode-gauge-identity}
\end{equation}

The variation $\Psi_\mu=(\delta\mathcal D_\mu)\epsilon$ produced by
the bosonic mode satisfies eq.~\eqref{eq:susy-mode-gravitino}.
Indeed the supersymmetry with parameter $\epsilon$ fixes the
background and therefore takes solutions of the linearised equations
to solutions. At the horizon $\Psi$ decays faster than any power of
$u$. At infinity $\Psi$ is $O(R^{-5/2})$ in the orthonormal frame,
from the orders of the physical fields and of $\epsilon$. It is
square-integrable on the slice and its flux through a fixed-radius
cylinder tends to zero, since the cylinder measure is $O(R^4)$ per
unit time. Thus $B_\Sigma(\Psi,\Psi)$ is conserved. The Killing spinor
transforms by a phase under $K$: the preserved spinors form one complex
line in each charge sector, and $K$ preserves its vector bilinear.
After compensating the phase by a constant Abelian gauge rotation,
$\Psi$ has frequency $\widehat\omega$ under $K$. The pairing scales as
$e^{2\operatorname{Im}\omega\,t_{\rm BL}}$ and therefore vanishes.

\subsection{The vanishing pairing implies a gauge solution}

The integrand in Eq.~\eqref{eq:susy-mode-pairing} is positive once
the spatial gamma trace is removed. This is the gauge used for the
Rarita--Schwinger field in Ref.~\cite[Sec.~6]{hackschenkel}.
Here we must justify this step on a slice with an extremal horizon
end and an AdS end.
Let $n$ be the unit timelike normal and set
$\Gamma=\ii\gamma(n)$. It is Hermitian, squares to one and is parallel
for the intrinsic spin connection. The extrinsic-curvature contribution
to $W$ is proportional to the mean curvature, which vanishes. The
contraction of the $F$ term in eq.~\eqref{eq:susy-mode-spinor-derivative}
is $2\ii p_s(F_{0j}\gamma^{0j}-F_{ij}\gamma^{ij})$. For each independent
electric pair the triple gamma and delta terms give coefficients $6$
and $-4$. For each magnetic pair they give $4$ and $-8$, and the summed
indices in $F_{ij}\gamma^{ij}$ count each magnetic pair twice.
The intrinsic Dirac derivative, the gauge term and the electric term
are skew-adjoint and anticommute with $\Gamma$. The mass and magnetic
terms are Hermitian and commute with $\Gamma$. Hence the formal adjoint is
\begin{equation}
 W^\dagger=\Gamma W\Gamma .
 \label{eq:susy-mode-adjoint}
\end{equation}

Suppose an $L^2$ spinor is orthogonal to the range of $W$ on smooth
compactly supported spinors. It solves the adjoint equation weakly.
By eq.~\eqref{eq:susy-mode-adjoint} and elliptic regularity, its image
under $\Gamma$ is a smooth $L^2$ solution of $W\zeta=0$. On the complete
slice take compact cutoffs tending to one, with gradients tending
uniformly to zero. Equation~\eqref{eq:susy-mode-gauge-identity} applied
to the cutoffs times $\zeta$ implies $\mathcal D_\Sigma\zeta=0$.

In fact, a nonzero spatially parallel spinor cannot even have
$R^{-1}\zeta\in L^2$ on the AdS end. To see this, let $e_R$ be the
outward radial unit vector there. In an intrinsically parallel radial
frame the difference between $\mathcal D_{e_R}$ and
$\nabla^\Sigma_{e_R}$ has norm at most $1/(2L)+O(R^{-\delta})$ for
some $\delta>0$. The Maxwell and extrinsic-curvature terms decay, and
only the mass term contributes to the leading bound. Integrating the
radial parallel transport equation in proper distance
$L\log R+O(1)$ gives $|\zeta|\geq cR^{-1/2}$ with $c>0$ on an open
set of angles if $\zeta$ is nonzero. The extra weight $R^{-1}$ still
leaves a logarithmically divergent squared norm. Thus the adjoint
kernel in $L^2$ is zero and the range in question is dense.

Now choose compactly supported $\eta_j$ with
$W\eta_j\to\gamma^i\Psi_i$ in $L^2$.
Equation~\eqref{eq:susy-mode-gauge-identity} makes
$\mathcal D_i\eta_j$ Cauchy in $L^2$. Subtracting its limit from $\Psi_i$
gives a spatial field with zero gamma trace and with the original
pairing, by gauge orthogonality and continuity of
eq.~\eqref{eq:susy-mode-pairing}. This pairing is its ordinary squared
norm, so $\Psi_i=\lim_j\mathcal D_i\eta_j$.

We also need a spinor whose derivative equals this limit. Integrate
$\operatorname{Re}(\eta^\dagger\nabla^\Sigma_{e_R}\eta)$ by parts on
$R>R_*$ and use $\operatorname{div}_\Sigma e_R=3/L+o(1)$. The inner
boundary term has the same sign as the volume term. Subtracting the
radial connection bound above, for large enough $R_*$ one obtains
\begin{equation}
 -\operatorname{Re}\int_{R>R_*}\eta^\dagger\mathcal D_{e_R}\eta\,\dd\Sigma
 \ \geq\ \frac{1}{2L}\|\eta\|^2_{L^2(R>R_*)}
\end{equation}
for compactly supported $\eta$. Applying this estimate to differences
of $\eta_j$ shows convergence in $L^2$ near infinity. On each compact
radial band the radial derivative equation controls the $L^2$ norm
in terms of that on a fixed outer annulus and the norm of
$\mathcal D_\Sigma\eta_j$. Using the tangential equations then gives
local $H^1$ convergence. The limit is smooth by the derivative equations.
It is $L^2$ at infinity and obeys $\mathcal D_i\eta=\Psi_i$.

Extend $\eta$ off the slice with the same compensated $K$ frequency as
$\Psi$. The residual one-form spinor has zero spatial components, so
it is of the form $v\,\dd t_{\rm BL}$. Its gravitino equation gives
$\gamma^{i0j}\mathcal D_jv=0$, up to a nonzero lapse factor.
If $\gamma^{ij}w_j=0$, contracting with $\gamma_i$ first gives
$\gamma^j w_j=0$ and then $w_i=0$. Thus $\mathcal D_iv=0$.
Moreover $v/R=(\Psi(K)-\mathcal D_K\eta)/R$ is in $L^2$ near infinity.
Indeed, the frame components of $K$ and $\nabla K$ are $O(R)$, so
$\mathcal D_K$ differs from the compensated spinor Lie derivative
by an algebraic term of order at most $R$. The bound on parallel
spinors therefore gives $v=0$. We have proved
\begin{equation}
 \mathcal D_\mu\eta=(\delta\mathcal D_\mu)\epsilon.
 \label{eq:susy-mode-linear-kse}
\end{equation}

\subsection{Return to the metric and Maxwell field}

Equation~\eqref{eq:susy-mode-linear-kse} means $\epsilon-\eta$ is a
Killing spinor to first order. For a complex bosonic mode we apply
this equation in both conjugate spinor charge sectors, using the
same $(H,\mathfrak a)$ to vary each connection. The variation of the
neutral vector bilinear then has the frequency of the bosonic mode.
Differentiating the bilinear identities shows that $K+\delta K$
preserves the perturbed metric and field strength to first
order~\cite[Eqs.~(2.15)--(2.17)]{gauntlettgutowski}.
The compensating phase cancels in the bilinear, so
\begin{equation}
 -\ii\widehat\omega H+\mathcal L_{\delta K}g=0,\qquad
 -\ii\widehat\omega\,\delta F+\mathcal L_{\delta K}F=0.
\end{equation}
Since $\operatorname{Im}\widehat\omega>0$, both fields are generated
by the same infinitesimal diffeomorphism, with vector
$\xi=\delta K/(\ii\widehat\omega)$. The residual difference between
the Maxwell potentials is exact since the exterior has trivial
first de Rham cohomology.

The gauge parameters preserve the boundary conditions. At infinity
the orthonormal components of $\xi/R$ are in $L^2$, since the spinor
part of the bilinear variation is $O(R^{1/2}|\eta|)$ and the frame
variation decays. In Fefferman--Graham gauge the radial components
of $\mathcal L_\xi g=H$ give
$\xi^\varrho=\varrho f_{\rm b}$ and
$\xi^\alpha=\xi_{(0)}^\alpha+O(\varrho^2)$. The $L^2$ estimate forces
$\xi_{(0)}^\alpha=0$, and the fixed metric source then forces
$f_{\rm b}=0$. The Maxwell gauge function has constant boundary value,
which can be set to zero. At the future horizon the inhomogeneous
Killing transport equations for $(\xi,\nabla_{[\mu}\xi_{\nu]})$
have a smooth source built from $H$ and $\nabla H$. Integrating them
transversely in an ingoing chart extends $\xi$ smoothly to the
horizon. The Maxwell gauge function also extends there by
integrating its smooth differential.

\subsection{Other supersymmetric black holes}

We have checked that the argument also applies to the asymptotically
flat BMPV family and to the supersymmetric three-charge AdS black
holes of Kunduri, Lucietti and Reall~\cite{bmpv,klrthreecharge}.

For regular BMPV black holes of nonzero horizon area, $K=\partial_t$,
and the preserved spinor is independent of $t$ in a stationary
frame~\cite[Eq.~(3.13)]{gauntlettungauged}. The stationary slice is
maximal and has a cylindrical horizon end. In terms of the squared
isotropic radius $x$, the lapse
vanishes linearly in $x$ and $g_{xx}$ is of order $x^{-2}$. The
advanced time is therefore $t-c/x+O(\log x)$ with $c>0$. The
ingoing condition again gives exponential suppression at that end
for $\operatorname{Im}\omega>0$. At infinity the outgoing condition
gives exponential falloff. The gravitino mass and the Abelian
connection term vanish in the ungauged theory~\cite{gauntlettungauged}.
The radial connection differs from the intrinsic spin connection
by $O(R^{-3})$, so a spatially parallel spinor approaches a nonzero
limit along radial curves if it is nonzero. In particular it cannot
be square-integrable with weight $R^{-1}$. To recover the gauge
parameter at infinity, integrate by parts with $e_R/R$ in place of
$e_R$. Since $\operatorname{div}_\Sigma(e_R/R)=2/R^2+o(R^{-2})$,
this gives $\|\eta/R\|_2\leq C\|\mathcal D_\Sigma\eta\|_2$ on the
outer region for compactly supported $\eta$. The rest of the
argument then gives a pure gauge mode. The gauge parameter decays
at infinity by its radial equation with exponentially decaying
source.

For the three-charge AdS black holes in $U(1)^3$ gauged supergravity,
we fix the boundary metric, all three gauge sources and the logarithmic
source coefficients of both scalars. The ingoing estimate and the
maximal slice work as above. The
spinor maps a bosonic perturbation to a gravitino and two
gaugini. The gaugini add their positive squared norms to
eq.~\eqref{eq:susy-mode-pairing}. If $\mathcal P\eta$ is their gauge
variation, eq.~\eqref{eq:susy-mode-gauge-identity} gains
$\|\mathcal P\eta\|_2^2$ on the left, and the adjoint identity
\eqref{eq:susy-mode-adjoint} still holds for the dressed gravitino
connection~\cite{ceresoledallagata,genolinifivedim}. There is one
additional boundary check. With the logarithmic source fixed to
zero, a scalar perturbation is of order $R^{-2}$. The radial
derivative and scalar shift in the gaugino variation together
give a leading term proportional to
$\delta\phi^i(1+\gamma_R)\epsilon_+$, where $\gamma_R$ is the outward
radial gamma matrix and $\epsilon_+$ is the leading AdS Killing
spinor. The relative coefficient follows from
$\partial_i\partial_j\mathcal W=2g_{ij}$ at the AdS vacuum, where
$\mathcal W$ is the superpotential in the Killing-spinor equation
and $g_{ij}$ is the scalar target-space metric~\cite{genolinifivedim}.
The leading term vanishes since $\gamma_R\epsilon_+=-\epsilon_+$.
The gaugino perturbations therefore fall off as $R^{-5/2}$ and
their flux vanishes. The resulting linearised gravitino and
gaugino Killing-spinor equations imply that the metric, all
three field strengths and both scalars vary by the same
infinitesimal diffeomorphism for a growing mode.

\section{Discussion}
\label{sec:discussion}

We have separated the coupled metric and Maxwell perturbations of the
charged rotating black hole in five-dimensional minimal gauged
supergravity. The two symmetry operators act on perturbations modulo
gauge. For a fixed value of one separation constant, a quartic
determines the possible values of the other. On each generic branch
the angular and radial evolutions act on separate two-dimensional
factors, giving one second-order equation in each coordinate.
The reconstruction gives the metric and Maxwell perturbations from
these solutions and allows us to impose boundary conditions on the
physical fields. The construction also has a regular asymptotically
flat limit.

How do the four sectors account for the five gravitational and three
Maxwell polarisations? At fixed Fourier labels and first
separation constant, each polarisation contributes on both spatial
null lines in the large-label count of appendix~\ref{sec:app-quartic}.
The resulting sixteen local solution data split into four sectors
under the second symmetry. In each sector the two independent angular
solutions can be paired with the two independent radial solutions,
giving four independent products.

In AdS we used the separated equations to compute quasinormal modes
with unequal black-hole spins. We followed modes with different
azimuthal numbers as the black holes were cooled at fixed charge and
rotation parameters. Matching the ingoing solution in the throat to the exterior
explains why the damping rates and the spacing between successive
overtones go to zero linearly with temperature on the branches we
studied. The angular eigenvalue fixes the offset of the damping
rates. When the two throat powers differ by less than one, matching
to the exterior gives the leading correction.

At exact supersymmetry the argument using the Killing spinor excludes
exponentially growing modes of the full coupled system with fixed AdS
sources. The modes found at small temperature approach the real
corotating frequency $\omega=(m_\phi+m_\psi)/L$. The proof uses
$\operatorname{Im}\omega>0$ to control the extremal horizon end, so the
response at that threshold is an open question. Solving the separated
equations with the ingoing condition at the double root would allow
us to determine whether the accumulation of poles gives a branch
point in the stress tensor and current correlators. It would also
be interesting to determine whether transverse derivatives of the
physical perturbations can grow on the extremal horizon.

The same AdS equations also give access to perturbations that carry
large angular momentum. How do charge and rotation affect the
weakly damped modes trapped near the AdS boundary? Their damping
rates and the amplitudes with which they are excited enter the
late-time response discussed in the introduction.

The flat limit opens a separate question. How does the spectrum of a
five-dimensional asymptotically flat black hole change as charge and
the two spins are varied? For a massless test scalar on rotating
five-dimensional black holes with three charges, Cveti\v c et al.\
proved mode stability using a transformation of Whiting
type~\cite{cveticwhitingscalar}. It would be interesting to see
whether such a transformation can exclude exponentially growing
coupled metric and Maxwell modes for a range of charges and spins.
The angular eigenvalue must then be followed at complex frequency.

More generally, one can ask which stationary, axisymmetric solutions
of gauged or ungauged supergravity admit an analogous separation.
A principal Killing--Yano symmetry gives a starting point. The
additional step is to determine how it acts on the coupled
perturbations, and to check that the resulting operators preserve
the linearised equations and act on fields modulo gauge. For
rotating AdS black holes with three independent charges in
five-dimensional $U(1)^3$ gauged supergravity~\cite{wuthreecharge},
this requires treating the metric, three gauge fields and two
scalars together.

The rotating topological stars constructed in
Ref.~\cite{heidmannpanisantosstars} give a candidate in ungauged
supergravity with Kaluza--Klein asymptotics. Their Killing tensor
gives separation for geodesics and a test scalar. Whether a symmetry
also separates the coupled metric and Maxwell perturbations of these
stars remains open.

The equal-charge JMaRT solitons~\cite{jmart,chowhiddenstu} give
a more direct application. Their five-dimensional reduction
has locally the $\lambda=0$ metric and Maxwell field of
section~\ref{sec:cclp-canonical}, in a different parameter range
from the black holes. The separated equations therefore apply
to perturbations in the minimal truncation with zero Kaluza--Klein
momentum. The inner boundary condition is smoothness of the
reconstructed six-dimensional fields at the cap, where a
combination of the circle and the azimuthal directions shrinks.

\acknowledgments
J.\ E.\ S.\ acknowledges partial support from STFC consolidated grant
UKRI4224 and from Hughes Hall, Cambridge. The author thanks OpenAI for
providing access to ChatGPT through the ChatGPT for Academic Researchers
programme. ChatGPT was used to audit the manuscript, help check calculations
and arguments, and revise the draft. The author takes responsibility for
the results and arguments presented in this paper.

This project was made possible through the support of Grant 63845 from
the John Templeton Foundation. The opinions expressed in this publication
are those of the authors and do not necessarily reflect the views of the
John Templeton Foundation.

\appendix
\section{Field operator and symmetries}
\label{sec:app-operators}

We first give the linearised equations in the canonical coframe.
The same connection coefficients give the two-form identities
and the derivative coefficients in the symmetry calculation
of section~\ref{sec:symmetries}.

\subsection{Coefficients of the linearised field equations}
\label{sec:field-coefficients}

Use the canonical metric and orientation of
section~\ref{sec:cclp-canonical} and the field variables of
section~\ref{sec:background}. Set $H^\sharp=g^{-1}H g^{-1}$,
$P=f_0g^{-1}f_0^{\mathsf T}$ and $F_2=f_{0\,ij}f_0^{ij}$.
Their variations enter through
\[
 \begin{split}
 \dot P&=f g^{-1} f_0^{\mathsf T}+f_0 g^{-1}f^{\mathsf T}
               -f_0 H^\sharp f_0^{\mathsf T},\\
 \dot F_2&=2(f_0^{ij}f_{ij}-P_{ij}(H^\sharp)^{ij}).
 \end{split}
\]
With $\delta R$ from Eq.~\eqref{eq:variation}, the metric output is
the negative trace reversal of
$\delta R+4\lambda H-\tfrac32[\dot P-(F_2 H+\dot F_2g)/6]$.
For the Maxwell equation put $J=g^{-1} f_0 g^{-1}$ and
$\dot J_{\mathrm{den}}=g^{-1}f g^{-1}+\tau J/2-g^{-1}HJ+(g^{-1}HJ)^{\mathsf T}$. The Maxwell output is
\[
 \mathcal L_{\mathrm{Max}}(H,\mathfrak a)_i=
  \frac{g_{i\ell}}{\mathrm{vol}}
       \partial_j(\mathrm{vol}\,\dot J_{\mathrm{den}}^{j\ell})
       -2\bigl(*[f_0\wedge f]\bigr)_i,\qquad
   \mathrm{vol}=D/4 .
\]
Here the orientation and index position of the star are those in the
canonical metric formula. Together these outputs give $\mathcal L$.

\paragraph{Differentiation in the canonical coframe.}
Write $e^a=(\dd x,\dd y,\theta_x,\theta_y,\theta_5)$, with dual frame
$E_a$, and put $g_a=g(E_a,E_a)$. The orbit vectors that enter the
calculations below are
\begin{equation}
 E_3=\frac{\mathsf L_x}{xD},\qquad E_4=-\frac{\mathsf L_y}{yD},\qquad
 E_5=\frac{\partial_\psi}{xy},\qquad
 \begin{aligned}
 \mathsf L_x&=x^2\partial_t-x\partial_\phi+(\mu-q)\partial_\psi,\\
 \mathsf L_y&=y^2\partial_t-y\partial_\phi+\mu\partial_\psi .
 \end{aligned}
 \label{eq:canonical-dual}
\end{equation}
To obtain the exterior derivatives, eliminate $\dd\phi$ and $\dd\psi$
using $D\dd\phi=e^4-e^3$ and
$xy\dd\psi=e^5-(\mu+qy/D)e^3-\mu x\dd\phi$. This gives
\begin{align}
 \dd e^3&=\frac{e^2\wedge(e^4-e^3)}{D},
 &\dd e^4&=\frac{e^1\wedge(e^4-e^3)}{D},\notag\\
 \dd e^5&=\left(\frac{e^1}{x}+\frac{e^2}{y}\right)\wedge e^5
 -\left(\frac{\mu}{x}+\frac{qy(D+x)}{xD^2}\right)e^1\wedge e^3
 \notag\\
 &\quad-\left(\frac{\mu}{y}-\frac{qy}{D^2}\right)e^2\wedge e^4,\notag\\
 f_0&=\frac{q}{D^2}(e^1\wedge e^3-e^2\wedge e^4).
 \label{eq:canonical-exterior}
\end{align}
In particular, $\dd e^1=\dd e^2=0$, and all the frame brackets follow
from $C^a{}_{bc}=-\dd e^a(E_b,E_c)$. With
$\nabla_{E_a}E_b=\Gamma^c{}_{ab}E_c$, the Koszul formula gives
\begin{align}
 2g_c\Gamma^c{}_{ab}={}&
 \delta_{bc}E_a g_b+\delta_{ca}E_b g_c-\delta_{ab}E_c g_a
 -g_a C^a{}_{bc}+g_b C^b{}_{ca}+g_c C^c{}_{ab},\notag\\
 R^d{}_{cab}={}&E_a\Gamma^d{}_{bc}-E_b\Gamma^d{}_{ac}
 +\Gamma^d{}_{ae}\Gamma^e{}_{bc}-\Gamma^d{}_{be}\Gamma^e{}_{ac}
 -C^e{}_{ab}\Gamma^d{}_{ec} .
 \label{eq:canonical-koszul}
\end{align}
There is no sum over $a,b,c$ in the first line. The volume coefficient
in the ordered coframe is $1/(4xy)$, obtained by dividing the coordinate
volume coefficient by $Dxy$. Thus a two-form $J$ obeys
$(\star J)_{abc}=\epsilon_{abcde}J_{de}/(8xy\,g_dg_e)$ with
$\epsilon_{12345}=1$. For the background coefficients the orbit
derivatives vanish. On the perturbations they act by the Fourier
rule in Eq.~\eqref{eq:cclp-fourier-labels} and the frame change
\eqref{eq:canonical-dual}.

\subsection{Two-form and operator identities}
\label{sec:hintz-small-theorem}

\paragraph{The two-form equations.}
In the ordered coframe $(\dd x,\dd y,\theta_x,\theta_y,\theta_5)$,
the independent torsion components are
$\mathcal T_{135}=q/(xD^2)$ and $\mathcal T_{245}=-q/(yD^2)$.
The connection with torsion $s\mathcal T$ is obtained by adding
$s\mathcal T_{abc}/(2g_c)$ to $\Gamma^c{}_{ab}$ in
Eq.~\eqref{eq:canonical-koszul}, with no sum over $c$.
For a two-form $J$ one then takes
\[
 \nabla^{s\mathcal T}_aJ_{bc}=E_aJ_{bc}
 -\Gamma^d{}_{ab}(s)J_{dc}-\Gamma^d{}_{ac}(s)J_{bd}.
\]
For $h$ the only independent nonzero entries are
$h_{13}=h_{24}=-1/2$. For example,
$\nabla^{\mathcal T}_1 h_{13}=(\Gamma^1{}_{11}+\Gamma^3{}_{13})/2
=\partial_x(g_1g_3)/(4g_1g_3)=-1/(4x)$, which equals $g_1\xi_3$.
The remaining entries give Eq.~\eqref{eq:principal-cky} with
$\xi=g_3 e^3+g_4 e^4+g_5(\mu+qy/D)e^5$.

For $2\delta^2 p=\dd(x\ell_0+y\ell_1+xy\ell_2)$, subtract the
trace and the total antisymmetrisation of
$\nabla^{-3\mathcal T}p$. The remaining linear equations,
after clearing denominators and using the polynomial coefficients in
Eq.~\eqref{eq:canonical-polynomial-coefficients}, have the solution
\begin{align}
 \ell_0&=(-\Delta_q,\,-4q(\delta\mu+2Y_1q),\,8\mu q^2),\notag\\
 \ell_1&=(-\Delta_q,\,-4q[\delta\mu+(X_1+Y_1)q],\,8(\mu-q)q^2),\notag\\
 \ell_2&=(8\lambda q^2,\,-\delta^2-4C_2q^2,\,-4\delta q),
 \label{eq:carter-rows}
\end{align}
in the basis $(\dd t,\dd\phi,\dd\psi)$, where
$\Delta_q=\delta^2-4C_2q^2$. For this solution the independent
entries of the totally antisymmetric part in Eq.~\eqref{eq:second-cky}
are
\begin{align}
 \Upsilon_{123}&=\frac{2q^2[\delta x-2q(\mu-q)]}{\delta^2 xD^2},
 &\Upsilon_{124}&=\frac{2q^2(\delta y-2\mu q)}{\delta^2 yD^2},\notag\\
 \Upsilon_{125}&=\frac{4q^3(x+y)}{\delta^2xyD^2},
 &\Upsilon_{345}&=\frac{32q^3XY}{\delta^2xyD^4}.
 \label{eq:second-form-axial}
\end{align}
The chosen normalisation gives $p=h$ at $q=0$.

\paragraph{Algebraic terms.}
Write $L$ for the variational Hessian in the physical normalisation
$(H,\delta A)$, in which the gauge generator has Maxwell component
$\iota_V F+\dd\chi$ and $A$ is the background potential in
Eq.~\eqref{eq:cclp-canonical}. The following formulas determine
the algebraic terms of each operator from its triple
$(W,Z,B)$ in Eq.~\eqref{eq:lift-triples}. Define
\begin{align}
 D^g_{ab\rho\sigma}={}&-2\nabla_{(a}(f_Z)_{b)\rho\sigma}
  +\gamma\bigl[2W_{\rho(a}F_{|\sigma|b)}
   -2g_{(a|\rho|}W_{\tau b)}F_\sigma{}^\tau
   -\tfrac23 g_{ab}W_{\rho\tau}F_\sigma{}^\tau\bigr],\notag\\
 D^A_{a\rho\sigma}={}&\gamma\nabla_a W_{\rho\sigma}
        +(f_B)_{a\rho\tau}F_\sigma{}^\tau-F^\tau{}_a(f_Z)_{\tau\rho\sigma} .
 \label{eq:coupled-gauge-first-derivatives}
\end{align}
Define
\begin{equation}
 P_{b\sigma}=\tfrac25 g^{a\rho}D^g_{ab[\rho\sigma]},\qquad
 r_\sigma=\tfrac12 g^{a\rho}D^A_{a[\rho\sigma]} .
\end{equation}
On the charged CCLP background the antisymmetric parts satisfy the exact
identities
\begin{equation}
 D^g_{ab[\rho\sigma]}=g_{a[\rho}P_{b\sigma]}+g_{b[\rho}P_{a\sigma]},\qquad
 D^A_{a[\rho\sigma]}=g_{a[\rho}r_{\sigma]} .
\end{equation}
These identities match the coefficients of $\nabla_{[\rho}X_{\sigma]}$,
which does not enter the metric input $2\nabla_{(a}X_{b)}$.
After adding $P\cdot X$ and $r\cdot X$ to the parameter map, cancel
the coefficients of $\nabla_{(\rho}X_{\sigma)}$ by adding
the algebraic field corrections
\begin{align}
 (A_{gg}H)_{ab}&=-\tfrac12\left(D^g_{ab\rho\sigma}
                 -g_{a\rho}P_{b\sigma}-g_{b\rho}P_{a\sigma}\right)H^{\rho\sigma},\notag\\
 (A_{Ag}H)_a&=-\tfrac12\left(D^A_{a\rho\sigma}-g_{a\rho} r_\sigma\right)H^{\rho\sigma} .
\end{align}

Add $uH$ to the metric-to-metric block, $2w_{(a}(\delta A)_{b)}$ to the
potential-to-metric block, and $c\,\delta A$ to the potential-to-potential
block. In a common normalization the total lift uses
\begin{align}
 w&=-\frac{6}{\sqrt3}\left(\frac{C_2 q^2}{\delta^2}\partial_t
          +\frac{2\lambda q^2}{\delta^2}\partial_\phi
          -\frac{\lambda q}{\delta}\partial_\psi\right),\notag\\
 u&=-\frac{4q^3}{5\delta^2D^3}
   \bigl[2\mu(\mu-q)+Y_1x+X_1y+3C_2(x^2+y^2)-4C_2xy\notag\\
 &\hspace{6em}+\lambda(6x^2y-9xy^2+5y^3)\bigr],\notag\\
 c&=\iota_wA+\frac{4C_2q}{\delta}+\frac{16\lambda\mu q^2}{\delta^2},
 \label{eq:coupled-gauge-scalars}
\end{align}

For the difference $S_1-S_2$ the corrections are
\[
 w_{\rm l}=-\tfrac{\sqrt3}{2}\partial_t,\qquad
 u_{\rm l}=-\frac{\delta}{q}-\frac{3q}{5D},\qquad
 c_{\rm l}=\iota_{w_{\rm l}}A=\frac{3q}{2D}.
\]
Thus take $(w,u,c)_2=(w,u,c)_1-(w_{\rm l},u_{\rm l},c_{\rm l})$.
This fixes the normalisation of $\sigma$ and $\eta$ used in the
separated equations and in the quasinormal-mode calculation. Adding
a constant multiple of the identity to either operator would shift
its eigenvalue by the same constant. The pole in $u_{\rm l}$ makes
the neutral limit of $S_2$ singular in the normalisation used here.

\paragraph{Verification of the differential identities.}
For either lift the parameter map is
$(R_X)^\flat=Q_ZX^\flat+P\cdot X+uX^\flat+w^\flat\chi$ and
$R_\chi=-\gamma W^{ab}\nabla_aX_b+r\cdot X+c\chi$.
The second derivatives of $X$ agree by the antisymmetry of
$W,f_Z,f_B$. The first derivatives give
\eqref{eq:coupled-gauge-first-derivatives}. The trace of $P$ drops out of the
antisymmetric equation, so we take $P$ trace-free. Tracing those
equations over $a,\rho$ gives $5P_{b\sigma}/2$ and $2r_\sigma$,
which fixes the two parameter terms. The symmetric parts are
removed by the two algebraic blocks on $H$.

For the coefficients of an undifferentiated $X^\ell$, put
$\mathcal C_{\ell b\rho\sigma}=-R_{\ell b\rho\sigma}/2
-R_{\ell\sigma\rho b}$. This is the curvature contribution from
commuting the two covariant derivatives in the metric gauge input.
Before adding $u,w,c$, the remaining coefficients are
\begin{align}
 T^g_{ab\ell}={}&
 2(f_Z)_{(a}{}^{\rho\sigma}\mathcal C_{|\ell|b)\rho\sigma}
 +\gamma\left[2W^{\rho}{}_{(a}\nabla_\ell F_{\rho b)}
               -\tfrac13 g_{ab}W^{\rho\sigma}
                         \nabla_\ell F_{\rho\sigma}\right]
 -2\nabla_{(a}P_{b)\ell},\notag\\
 T^A_{a\ell}={}&-\gamma W^{\rho\sigma}\mathcal C_{\ell a\rho\sigma}
 +\tfrac12(f_B)_a{}^{\rho\sigma}\nabla_\ell F_{\rho\sigma}
 -\nabla_a r_\ell-F^j{}_a P_{j\ell}.
 \label{eq:gauge-undifferentiated}
\end{align}
The terms to add are $2w_{(a}F_{|\ell|b)}-2g_{\ell(a}\partial_{b)}u$
and $(c-u)F_{\ell a}$. These equations give a short extraction of the
three corrections. In the diagonal frame, use
$\partial_a u=T^g_{aaa}/(2g_a)$ with no sum, and
$w_a=-T^g_{aa\ell}/(2F_{\ell a})$ for any nonzero $F_{\ell a}$.
For the fifth slot take $w_5=-T^g_{53\,1}/F_{13}$.
The potential row gives $c-u=-T^A_{31}/F_{13}$. Inserting
\eqref{eq:canonical-exterior} and \eqref{eq:canonical-koszul}
gives the derivatives and scalar differences of
\eqref{eq:coupled-gauge-scalars} and of its large-spin counterpart.
The remaining rows of \eqref{eq:gauge-undifferentiated} obey the
same cancellation. For a pure Maxwell gauge input, the curl blocks
vanish, and the correction terms agree by $\mathcal L_w g=0$ and
$\dd c+\iota_w F=0$. The latter follows from
$c=\iota_wA+\mathrm{const.}$ and $\mathcal L_wA=0$.
This verifies the gauge identity by comparing the coefficients at
each derivative order.

For $S_i=s^j\nabla_j+s_0$, let $l(k),r(k)$ be the quadratic and linear
symbols of $L$, and $s(k)=s^jk_j$. Use the transpose for the covariant
metric and Maxwell fibre pairing, and replace a derivative by $k$
without a factor of $\ii$. With $\Pi H=H-\tfrac12g\tr H$, the
diagonal second-order blocks are
\begin{align}
 l_{gg}(k)H&=-\tfrac12\Pi\bigl[
  2k_{(a}H_{b)c}k^c-k^2H_{ab}-k_ak_b\tr H\bigr],\notag\\
 l_{AA}(k)\zeta&=k^2\zeta-k(k\cdot\zeta).
 \label{eq:wave-principal-blocks}
\end{align}
For $f=k\wedge\zeta$, the first-order block from the potential to
the metric is $F_{(a|c|}f_{b)}{}^c-\tfrac14g_{ab}F^{cd}f_{cd}$.
The reverse block is its negative transpose. The first-order
Maxwell diagonal is $-2(\star F)_{a\rho\sigma}k^\rho\zeta^\sigma/\sqrt3$,
and the first-order metric diagonal is zero.

The diagonal parts of $s(k)$ are skew rotations that annihilate $k$.
Consequently they commute with the corresponding blocks of $l(k)$.
For the mixed part let $U_a=k^\rho W_{\rho a}$. Up to a
metric gauge term, the upper block sends $\zeta$ to $\gamma T$ with
$T_{ab}=2U_{(a}\zeta_{b)}-\tfrac23g_{ab}(U\cdot\zeta)$.
Its trace is $-4(U\cdot\zeta)/3$ and its contraction with $k$ is
$U_b(k\cdot\zeta)-2k_b(U\cdot\zeta)/3$. The first line of
\eqref{eq:wave-principal-blocks} gives
$l_{gg}(k)T=U_{(a}(l_{AA}(k)\zeta)_{b)}$.
The other mixed block is $-\gamma H_{ab}U^b$, so its transpose
cancels this term. This establishes $ls+s^{\mathsf T}l=0$.

At second order the product rule gives the residual
\[
 l s_0-s_0^{\mathsf T}l+
 \sum_j(\partial_{k_j}l)(\nabla_j s)(k)
 +(\nabla_j s^j)^{\mathsf T}l+r s+s^{\mathsf T}r .
\]
For the coefficient of $k_i k_j$, use the bilinear polarisation of
\eqref{eq:wave-principal-blocks}. In particular,
$\partial_{k_i}l(k)=l(k+e^i)-l(k)-l(e^i)$. This evaluates the
derivative term using the same two blocks as $l$. The covariant
derivative of $s$ is obtained by replacing $W,f_Z,f_B$ by their
covariant derivatives in \eqref{eq:coupled-gauge-principal}, since the
metric and the Hodge star are parallel. Equations
\eqref{eq:canonical-exterior} and \eqref{eq:canonical-koszul} give those
derivatives in the canonical frame. For both triples $(W,Z,B)$, the
five diagonal and ten mixed coefficients of the residual vanish as
rational functions of $x,y,X_1,Y_1,C_2,\mu,q,\lambda$. This step uses the
algebraic terms, including $u,w,c$ in \eqref{eq:coupled-gauge-scalars}.

The remaining first-order residual is skew-adjoint and annihilates $G$
because $LG=0$. Its derivative coefficient on metric inputs must be
symmetric in the two metric slots and antisymmetric between the
derivative and either metric slot; hence it vanishes. Adjointness
removes the metric output as well. On the Maxwell block skew
adjunction makes the first-order coefficient symmetric in the two
field slots, and the Maxwell gauge gradient makes it antisymmetric in
derivative and input slots, again forcing zero. An algebraic residual
annihilating $G$ vanishes as well. With the gauge parameters zero
at the point, their first derivatives can give any symmetric metric
input and any Maxwell input there. This gives the first two identities
in Eq.~\eqref{eq:lifts}.

\paragraph{The Carter symbol of the squared symmetry.}
On a physical null polarisation the principal symbol of $S_2$ is the
spin-$1/2$ generator in the direction of $\widehat{\iota_{k^\sharp}p}$.
In the Hermitian symbol convention its square is
$|\widehat{\iota_{k^\sharp}p}|^2I/4$. More explicitly, with
$\mathcal K=|\iota_{k^\sharp}h|^2$, $M_0=\delta\mu+Y_1q$ and
$J_q=\delta k_\psi-2qk_\phi$ in canonical Killing
momenta, and $\alpha=(\Delta_q^2-64\lambda q^3M_0)/\delta^4$,
\begin{equation}
 |\widehat{\iota_{k^\sharp}p}|^2=\alpha\mathcal K+
 \frac{16\lambda q^2J_q^2+8q\Delta_q k_tJ_q+64q^3M_0 k_t^2}{\delta^4}.
 \label{eq:second-form-square}
\end{equation}
For the contraction, let $\widehat p=2\delta^2 p$. Its two mixed rows
in the Killing coordinate basis $(\dd t,\dd\phi,\dd\psi)$ are
$\ell_0+y\ell_2$ and $\ell_1+x\ell_2$ from Eq.~\eqref{eq:carter-rows}.
There are no base-base or orbit-orbit entries. To obtain these rows,
insert the coframe components of $\xi$ above,
$\iota_{\xi^\sharp}h=(\dd x+\dd y)/2$, and
$g(\xi^\sharp,\xi^\sharp)=-C_2-\lambda(x+y)-\delta/D-q^2/D^2$
into Eq.~\eqref{eq:cclp-second-form}.
The only independent Hodge entries needed are
$(\star h)_{245}=-1/(2y)$ and $(\star h)_{135}=-1/(2x)$,
using $g_1g_3=-1/(4x)$ and $g_2g_4=-1/(4y)$.

Write $M$ for the orbit coframe matrix, so
$(e^3,e^4,e^5)^{\mathsf T}=M(\dd t,\dd\phi,\dd\psi)^{\mathsf T}$.
Set $R_x=(\ell_0+y\ell_2)M^{-1}$ and $R_y=(\ell_1+x\ell_2)M^{-1}$.
For instance, the first row contracted with $\mathsf L_y$ gives
\[
 (\ell_0+y\ell_2)(\mathsf L_y)=8q^2(\mu^2+Y_1y+C_2y^2+\lambda y^3)=8q^2Y.
\]
It follows that $(R_x)_2=-8q^2Y/(yD)$, and similarly
$(R_y)_1=8q^2X/(xD)$. The last entries are
$-4q(\delta y-2\mu q)/(xy)$ and $-4q[\delta x-2(\mu-q)q]/(xy)$.
For the two squared forms put $G_o=\operatorname{diag}(g_3,g_4,g_5)$,
$m_{\rm C}=4\delta^4\alpha$, and let $R_x^h=(-1/2,0,0)$,
$R_y^h=(0,-1/2,0)$ be the rows of $h$. The two base diagonal entries
have the same metric multiple,
\[
 \frac{R_xG_o^{-1}R_x^{\mathsf T}-m_{\rm C}/(4g_3)}{g_1}
 =
 \frac{R_yG_o^{-1}R_y^{\mathsf T}-m_{\rm C}/(4g_4)}{g_2}
 =:\nu .
\]
The difference of the two expressions reduces using
$g_1g_3=-1/(4x)$, $g_2g_4=-1/(4y)$ and
$X-Y=q(q-2\mu)+X_1x-Y_1y+D[C_2(x+y)+\lambda(x^2+xy+y^2)]$.
For the orbit block put $v=G_oM(1,0,0)^{\mathsf T}$ and
$j=G_oM(0,-2q,\delta)^{\mathsf T}$. Inserting the same two rows gives
\begin{align}
 &\sum_{i=x,y}
 \frac{R_i^{\mathsf T}R_i-m_{\rm C}(R_i^h)^{\mathsf T}R_i^h}{g_i^{\rm b}}
 -\nu G_o \notag\\
 &\qquad =
 64\lambda q^2 j j^{\mathsf T}
 +16q\Delta_q(v j^{\mathsf T}+j v^{\mathsf T})
 +256 q^3 M_0 v v^{\mathsf T},
 \label{eq:carter-orbit-block}
\end{align}
where $g_x^{\rm b}=g_1$ and $g_y^{\rm b}=g_2$. Evaluated on
$k^\sharp$, $v$ and $j$ contract to $k_t$ and $J_q$.
The term $\nu g$ vanishes for null $k$, and division by $4\delta^4$
gives Eq.~\eqref{eq:second-form-square}. Hence $S_2^2$ is an exact
wave symmetry with a scalar principal symbol on the physical polarisations.
\subsection{Commutation on the physical solution space}
\label{sec:charged-spin-commutator}
Here we verify the last identity in Eq.~\eqref{eq:lifts}.
Write $L=\mathcal L$ and use the normalised fields and gauge
parameters of Eq.~\eqref{eq:gauge}.
The operator $\mathcal V$ is algebraic and skew-adjoint, and
$\mathcal U$ has at most one derivative.
Compare the second-order terms first. They determine $\mathcal V$
and the derivative part of $\mathcal U$.
Put $S_1=P^j\nabla_j+B$ and $S_2=P_{\rm s}^j\nabla_j+B_{\rm s}$, and
write $l(k),r(k)$ for the Hessian's quadratic and linear covariant
symbols. The principal gauge symbol is
$g_1(k)(X,\chi)=(k\otimes X^\flat+X^\flat\otimes k,k\chi)$
in field variables with the Maxwell perturbation scaled by
$1/\sqrt{3}$. The algebraic gauge term is
$g_0(X,\chi)=(0,\iota_X f_0)$.
For the five frame axes $k=e^i$, use the fourteen field slots
$I_i$ comprising metric components with neither index equal to $i$
and vector components transverse to $i$. The corresponding rows of
$g_1(e^i)$ are zero. Let $g_\perp$ be the metric on the four
directions transverse to $k=e^i$. On the transverse slots,
Eq.~\eqref{eq:wave-principal-blocks} sends a metric amplitude $H$ to
$\tfrac12 k^2(H-g_\perp\tr_\perp H)$ and a potential to $k^2$ times
itself. Taking the transverse trace of the metric output $T$ gives
$\tr_\perp T=-\tfrac32 k^2\tr_\perp H$. The metric inverse is therefore
$T\mapsto(2/k^2)(T-\tfrac13 g_\perp\tr_\perp T)$, and the potential
inverse is multiplication by $1/k^2$. Thus the quadratic coefficients determine
\begin{equation}
 \mathcal V_{I_i I_i}
 =[P(e^i),P_{\rm s}(e^i)]_{I_i I_i}\,(l(e^i)_{I_i I_i})^{-1}.
\end{equation}
Every pair of field slots omits at least one frame axis. These
restrictions determine each entry of $\mathcal V$. The gauge symbols
$g_1(e^i)$ are injective. Reading the rows
$H_{ii}/2,H_{ij}\;(j\ne i),\mathfrak a_i$ in the residual determines
$u_1(e^i)$, and hence $u_1(k)$. The diagonal coefficients are then
fixed. For example, the mixed $ij$ coefficient on the left below
is $[P^i,P_{\rm s}^j]+[P^j,P_{\rm s}^i]$. On the right it is
$\mathcal V[l(e^i+e^j)-l(e^i)-l(e^j)]+g_1(e^i)u_1(e^j)+g_1(e^j)u_1(e^i)$.
Using the blocks in \eqref{eq:coupled-gauge-principal} for $P$ and
$P_{\rm s}$ gives equality of these ten coefficients and of the five
diagonal coefficients,
\begin{equation}
 [P(k),P_{\rm s}(k)] = \mathcal V l(k)+g_1(k)u_1(k).
\end{equation}
The linear symbol of the commutator is
\begin{equation}
 c_1(k)=
 P^j(\nabla_j P_{\rm s})(k)-P_{\rm s}^j(\nabla_j P)(k)
     +[P(k),B_{\rm s}]+[B,P_{\rm s}(k)] .
\end{equation}
Use the same gauge rows at the first axis to recover $u_0$ and
test all five axial values of
\begin{equation}
 c_1(k)-\mathcal V r(k)-g_0 u_1(k)-\sum_j g_1(e^j)(\nabla_j u_1)(k)
  =g_1(k)u_0 .
\end{equation}
The frame derivatives on the symbols act on the derivative index as
well as the input and output field indices. For example the components
of $\nabla_j u_1$ include $+\Gamma^i{}_{j\ell}u_1^\ell$ when the
derivative index is written upstairs. With the connection
\eqref{eq:canonical-koszul}, the five linear coefficients above agree.
The same transverse inverse formula gives $\mathcal V^\dagger=-\mathcal V$ with the
Maxwell pairing of weight three in the normalised variable.

It remains to check that the algebraic residual
$N=[S_1,S_2]-\mathcal V L-G\mathcal U$ vanishes, with
$\mathcal U=u_1^j\nabla_j+u_0$.
The relations $LS_i=S_i^\dagger L$ and $LG=0$,
together with the skew-adjointness of $\mathcal V$,
imply $LN+N^\dagger L=0$.
Thus $N$ preserves every nonnull principal gauge kernel
$\ker l(k)$. For linearly independent nonnull covectors $k,k'$,
the intersection of the two kernels is the metric line spanned by $k\odot k'$.
These lines force the metric-to-metric block to be a scalar and the
metric-to-vector block to vanish. Indeed the lines $k\odot k'$
with $k'$ varying impose a single scalar on $k\odot T^*$, and
the intersections for distinct $k$ fix that scalar across all
$k$. Preservation of the vector gauge lines similarly forces the
vector-to-vector block to be scalar. The principal identity
$l(k)N+N^\dagger l(k)=0$ annihilates both scalars and puts the
vector-to-metric block in $\ker l_g(k)$ for every nonnull $k$.
These metric kernels have zero common intersection, so $N=0$.

\section{Counting and reconstructing the physical data}
\label{sec:app-cauchy}
\label{sec:sm-cauchy}

The calculation at fixed joint eigenvalues gives the reconstruction
map of section~\ref{sec:four-observations}. To derive the quartic, we
then impose only the first eigenvalue equation and compute the action
of the second symmetry on the remaining data.

\subsection{The magnetic observation before gauge fixing}
We use the gauge and background quantities defined in
section~\ref{sec:four-observations}. Set
$U_z=-\ii k_j\mathsf L_z^j$ and $\kappa=-\ii k_\psi$. Contracting the
background Hodge dual with the two Killing vectors gives
$\bar u=\iota_{K_2}\iota_{K_1}\star f_0=q(U_x\dd y-U_y\dd x)/(\kappa D^2)$.
The Lie derivative of $\bar u$ along the electric displacement $v$
has $\psi$ component $\kappa\bar u(v)$. Subtracting
$D\kappa\bar u(v)$ using Eq.~\eqref{eq:electric-displacement} gives
\begin{equation}
 (U_x-U_y)\mathfrak a_2+(xU_y-yU_x)\mathfrak a_1 .
 \label{eq:magnetic-compensation}
\end{equation}
For the fixed-potential calculation one can also set
$\mathfrak a_x=\mathfrak a_y=0$
by using the remaining orbit change with its induced metric shift.
Equation~\eqref{eq:sm-magnetic} accounts for both changes.

\subsection{The connection and inverse field map}
Write $M$ for the $140\times156$ matrix of pointwise equations in
section~\ref{sec:four-observations}. Its derivative rows use
$\partial_i(c\partial^\alpha f)=
(\partial_i c)\partial^\alpha f+c\partial^{\alpha+e_i}f$.
Append the four observation rows $J_0$, forming
$\mathcal N=(M;J_0)$, and let
$\mathcal E=(0;\id_4)$. For a nonzero $132$-minor
$\mathcal N_{I,J}$, the connection and reconstruction are
\begin{align}
 A_i&=(J_i)_J\mathcal N_{I,J}^{-1}\mathcal E_I,\notag\\
 \mathcal R&=(J_{\rm field})_J\mathcal N_{I,J}^{-1}\mathcal E_I .
 \label{eq:sm-cramer}
\end{align}
Here $J_i$ reads $\partial_i\Obs$, and $J_{\rm field}$
reads the value of the gauge-fixed field, reinstates the six
zero entries, and restores the physical normalization of $\delta A$.

Set the values and derivatives of the gauge parameters $\beta$
through order two to zero at the point. Prescribe the four third
derivatives $\partial_x^3$, $\partial_x^2\partial_y$,
$\partial_x\partial_y^2$ and $\partial_y^3$ of each of the six
parameters. The field change $G\beta$ and the changes
$(R_i-\sigma_i)\beta$ in $\xi_i$ have zero values and first
derivatives there. Their second derivatives satisfy $M$ by
Eq.~\eqref{eq:lifts}, and their contribution to $J_0$ is zero.
To see that the $24$ changes are independent, write the metric
change as $H^\beta_{ab}=2\nabla_{(a}V_{b)}$. At the chosen point,
\[
 2\partial_\ell\partial_i\partial_j V_k
 =\partial_\ell\partial_i H^\beta_{jk}
  +\partial_\ell\partial_j H^\beta_{ik}
  -\partial_\ell\partial_k H^\beta_{ij} .
\]
All connection terms vanish here because the lower derivatives of
$V$ are zero. The second derivatives of the Maxwell change
likewise give the third derivatives of its scalar gauge parameter.
Thus the $24$ changes exhaust the kernel of $\mathcal N$ wherever
the indicated minor is nonzero. Both $J_i$ and $J_{\rm field}$
vanish on this kernel, using the first-order equation for $W$ to
evaluate $J_i$. The result is therefore independent of the choice
of columns.

If derivatives through second order do not give the required minor,
use higher derivatives of the field and eigenvalue equations.
Row-reduce successive derivatives
in increasing order until four independent readouts and their
first derivatives have been identified. Express the field values
and these first derivatives in that basis to obtain $\mathcal R$
and $A_x,A_y$. Finite rank guarantees that a finite set of
derivatives suffices.

\subsection{The first-label rank and the quartic}
\label{sec:app-quartic}
At an ordinary point use all twenty field amplitudes and the six
components of $\xi_1$, with their $x,y$ derivatives through order
three. Evaluate $\mathcal L\Phi=0$ and its $x$ and $y$ derivatives.
Also evaluate $(S_1-\sigma)\Phi=G\xi_1$ and its first and second
derivatives. Use the product rule before evaluating at the point.
Row reduction gives a basis of assignments of values and derivatives
that satisfy these equations.

For each basis column, record the field values and derivatives
through order two, first for $\Phi$ and then for $S_2\Phi$.
For example, the $xy$ derivative of a term $c\partial_j f$ in
$S_2\Phi$ is
\[
 \begin{aligned}
 \partial_x\partial_y(c\partial_j f)
 &=c\partial_x\partial_y\partial_j f
   +(\partial_x c)\partial_y\partial_j f\\
 &\quad+(\partial_y c)\partial_x\partial_j f
   +(\partial_x\partial_y c)\partial_j f .
 \end{aligned}
\]
In both tables use the same linear combinations of rows that
annihilate $G\beta$ and its derivatives through order two for
arbitrary values and derivatives of $\beta$ through order three.
These combinations are obtained by taking the left nullspace of
the matrix of gauge changes. Here the companion changes by
$(R_1-\sigma)\beta$, as follows from $S_1G=GR_1$.
Call the resulting tables $U_*$ and
$V_*$, respectively. Choose an invertible $16$-minor of $U_*$
with rows $I$ and columns $J$. The same columns of $V_*$ give the
images under $S_2$, so $E=V_{*,I,J}U_{*,I,J}^{-1}$.
With $s_j=\tr E^j/4$, the monic quartic is
\begin{equation}
 \mathcal Q_\sigma(w)=\sum_{j=0}^4 c_j w^{4-j},\qquad
 c_0=1,\qquad jc_j=-\sum_{k=1}^j c_{j-k}s_k.
 \label{eq:sm-q}
\end{equation}
The rank and the quartic identity are derived below. The minor
formula gives the coefficients when the data through order two
have rank sixteen. More generally, one can use any basis of
the solutions of the first eigenvalue equation and the field
equations modulo gauge, and take traces of $S_2$ in that basis.

\paragraph{The rank and the four groups of eigenvalues.}
We determine the number of data by scaling the first label. Put
$\varepsilon=\sigma^{-1}$, $P_j=\varepsilon\partial_j$ for $j=x,y$,
and use the operators
\[
 G_\varepsilon=\varepsilon G,\qquad
 L_\varepsilon=\varepsilon^2\mathcal L,\qquad
 S_{i,\varepsilon}=\varepsilon S_i,\qquad
 R_{i,\varepsilon}=\varepsilon R_i .
\]
The Fourier labels are held fixed. In terms of $P_j$ all these
operators are regular at $\varepsilon=0$. At zero, the $P_j$
commute with the coefficients and can be replaced by a spatial
covector $k$. The wave and gauge complex is
\begin{equation}
 \mathcal G_0\xrightarrow{G_\varepsilon}
 \mathcal F_0\xrightarrow{L_\varepsilon}
 \mathcal F_0^*\xrightarrow{G_\varepsilon^\dagger}\mathcal G_0^* ,
 \label{eq:scaled-wave-complex}
\end{equation}
where $\mathcal G_0$ and $\mathcal F_0$ are the gauge and field
bundles, respectively. Write $d$ for the three arrows
in this complex and $f$ for the endomorphism of the complex
with entries $R_{1,\varepsilon}-I$, $S_{1,\varepsilon}-I$,
$S_{1,\varepsilon}^\dagger-I$ and $R_{1,\varepsilon}^\dagger-I$.
These entries commute with the arrows by Eq.~\eqref{eq:lifts}.
The augmented complex has differential
$(a,b)\mapsto(da,fa-db)$, where $b$ lies one degree below $a$.
In its field slot this is precisely the wave equation and the
first eigencondition with its gauge companion.

To count its data, transpose the complex to free modules of
differential operators, so that a row of equations generates
differential consequences by left multiplication. Its cohomology
has characteristic support in the zero section of the spatial
cotangent bundle, as follows from the highest-order calculation
below. At finite $\sigma$ it therefore consists of flat connections
away from the geometric divisors. A flat connection has no higher
local solution cohomology, by the de Rham resolution on a small
simply connected patch. It follows that degree zero recovers
the local field solutions modulo gauge.

We first set $\varepsilon=0$. For $k\ne0$, the gauge
symbol is injective. For nonnull $k$, the wave symbol is
invertible between the field quotient by gauge and the
annihilator of the gauge relations on the equations. Near a
nonzero null covector, choose a null vector $n$ with
$k(n)\ne0$ and impose $H(n,\cdot)=\mathfrak a(n)=0$ by the
principal gauge symbol. The three spatial directions orthogonal
to the plane spanned by $n,k^\sharp$ give five trace-free metric
and three Maxwell components. The wave symbol on these components
is proportional to $k^2$ times the identity, by
Eq.~\eqref{eq:wave-principal-blocks}. On the other six components
the wave symbol has an invertible minor at $k^2=0$, since its
kernel modulo gauge there is exactly the eight screen components.
Thus the transposed wave complex near the null cone reduces to
eight copies of multiplication by $k^2$ between two free modules.
Its cohomology is the rank-eight screen module over the null cone,
in degree zero.

Imposing the first label now means taking the cokernel of
$S_1(k)-I$ on this screen module. At $k=0$ the augmented symbol
complex is exact because $f=-I$ there. On either of the two
spatial null lines, take a nonzero covector $k_*$ and write
$k=\tau k_*$. Put $a_*^2=|\widehat{\iota_{k_*^\sharp}h}|^2/4$ in the
Hermitian symbol convention. The eight joint eigenvalues of
$S_1(k),S_2(k)$ are
\begin{equation}
 \tau a_* (j+s\sqrt\alpha),\qquad \tau a_* s\sqrt\alpha,
 \qquad j\in\{-3,-1,1,3\},\quad s\in\{-1,1\}.
 \label{eq:scaled-spin-eigenvalues}
\end{equation}
Here $\alpha$ is defined in Eq.~\eqref{eq:second-form-square}.
The orbit terms in that identity vanish for a spatial covector.
A common phase in the two symbols can be absorbed into $\tau$.
For generic $\alpha$ the eight first eigenvalues have distinct
nonzero slopes. Each crosses $1$ at one simple point on each
null line, giving sixteen one-dimensional cokernels. The kernel
of $S_1(k)-I$ as a map of modules on the line is zero, since
its determinant only vanishes at isolated points. This is why
the augmented complex at $\varepsilon=0$ has cohomology only
in degree zero.

We explain why this calculation counts the actual data at large
finite $\sigma$. Work over the field of rational functions in
the background parameters and $x,y$, with coefficients rational
in $\varepsilon$ and regular at zero. Filter the rescaled operator
ring by order in $P_x,P_y$. The highest-order complex is the same
symbol calculation with $S_1(k)$ in place of $S_1(k)-I$.
Its symbol is exact for every nonzero spatial $k$, because
$S_1(k)$ is invertible on the null screen. It follows that the
cohomology of the rescaled complex is finite over the coefficient
ring. One way to see this is to take the induced filtrations on
the kernels and images. Their cohomology symbols are subquotients
of the cohomology of the highest-order complex, hence are supported
at $k=0$. They are finitely generated over the polynomial symbol
ring, so a power of $(k_x,k_y)$ annihilates them. Only finitely
many orders in $P_x,P_y$ are then needed as generators of the
cohomology over the coefficient ring.

Multiplication by $\varepsilon$ gives an exact sequence of
complexes with quotient the commuting complex at $\varepsilon=0$.
By its long cohomology sequence and Nakayama's lemma, the groups
in degrees other than zero vanish near $\varepsilon=0$.
The degree-zero group has no $\varepsilon$ torsion, since the
degree $-1$ group of the commuting complex vanishes. Its reduction
is the sixteen-dimensional cokernel just computed. It is therefore
free of rank sixteen over the local coefficient ring. In
particular the large-label limit gives the rank of the differential
system and the limiting action of $\varepsilon S_2$ on the
data, without a rank calculation at a special black hole.

The second lift acts on the augmented field slots by
\[
 (P,v)\ \longmapsto\
 \bigl(S_{2,\varepsilon}P,\ R_{2,\varepsilon}v
                              +\varepsilon\mathcal U P\bigr).
\]
The wave intertwining and the commutator in Eq.~\eqref{eq:lifts}
show that this respects the equations. In the gauge slot one uses
$[R_1,R_2]=\mathcal U G$, obtained by applying the commutator
to $G$ and using injectivity of its leading symbol.
This map is regular in $\varepsilon$. At each of the sixteen
points its eigenvalue is the second symbol in
Eq.~\eqref{eq:scaled-spin-eigenvalues}, evaluated where the first
equals one. The four distinct ratios
$s\sqrt\alpha/(j+s\sqrt\alpha)$ each occur twice on either null
line, from the simultaneous reversal of $j$ and $s$.
Equivalently, the limiting characteristic polynomial is the
fourth power of the monic quartic proportional to
\begin{equation}
 [\alpha(\sigma-\eta)^2-\eta^2]\,
 [\alpha(\sigma-\eta)^2-9\eta^2],\qquad \sigma=1 .
 \label{eq:quartic-leading-product}
\end{equation}
This gives four groups of four eigenvalues for large finite
$\sigma$. To show that the eigenvalues within each group are equal,
we use continuation around the spatial singularities.

\paragraph{Dependence on all the labels.}
The traces in Eq.~\eqref{eq:sm-q} are polynomial in the labels.
To see this, work over the polynomial ring
$R=K[\sigma,k_t,k_\phi,k_\psi]$, with $K$ the field of rational
functions of the background and the ordinary base coordinates.
Transpose the augmented complex as above, keeping the Fourier
labels in $R$. The highest spatial symbols are unchanged, so
the same filtration argument gives cohomology finite over $R$.

The second symmetry acts on the entire complex. Write $A$ and
$B$ for the extensions of $S_1$ and $S_2$ to the four slots of
the wave complex. Their entries are $(R_i,S_i,S_i^\dagger,R_i^\dagger)$.
The commutator is $[A,B]=dH+Hd$, with the three entries of $H$
given by $\mathcal U,\mathcal V,-\mathcal U^\dagger$ in order of
increasing degree. This follows from Eq.~\eqref{eq:lifts},
$[R_1,R_2]=\mathcal U G$, and their adjoints, using
$\mathcal V^\dagger=-\mathcal V$. Thus $(a,b)\mapsto(Ba,Bb+Ha)$
commutes with the augmented differential
$(a,b)\mapsto(da,(A-\sigma)a-db)$.

Since $R$ is a polynomial ring over a field, its finite modules
have finite projective resolutions. Resolving the finitely many
cohomology groups therefore gives a bounded complex of finite
projective $R$-modules representing the transposed complex.
The alternating trace of the endomorphism on this resolution
belongs to $R$. Over the fraction field it equals the alternating
trace on cohomology. There only degree zero survives, so applying
this argument to the $j$-th power gives $\tr E_\sigma^j\in R$.
In particular poles from the choice of a minor cancel from the
coefficients of the quartic.

Now scale $\sigma$ and all three Fourier labels by
$\varepsilon^{-1}$. In the commuting complex at $\varepsilon=0$,
the wave symbol uses the full covector, with its Killing components
fixed by the rescaled Fourier labels. The sixteen simple cokernels
found at zero rescaled Fourier labels persist for small variations
of those labels. No support can enter from infinity in the spatial
momenta, since the highest spatial symbols remain exact at nonzero
covectors. The same finite-module argument therefore gives
a regular action of $\varepsilon S_2$ at $\varepsilon=0$.
The growth of $\tr E_\sigma^j$ on this open set of rays shows that
its polynomial degree is at most $j$.

At each limiting point the two spin eigenvalues obey
$(\sigma-\eta)^2=j^2\mathcal K/4$ for $j^2=1,9$, and
$\eta^2=(\alpha\mathcal K+\mathcal B(k))/4$. Eliminating
$\mathcal K$ gives the two factors in Eq.~\eqref{eq:quartic-full-leading}.
At zero rescaled Fourier labels the four roots are simple and each
accounts for four limiting data. Continuation gives the same
count on the open set of rays. The leading coefficient in $\eta$
fixes the denominator in Eq.~\eqref{eq:quartic-full-leading}.

Finally, reversing all three Killing coordinates and the sign of
the Maxwell potential preserves the background and the linearised
equations. The reversal changes the orientation and the signs of
$h,p,F$ before the Maxwell sign is applied. The Hodge star and the
two-forms in each rotation block both change sign, while the
off-diagonal blocks are restored by the sign of the Maxwell amplitude.
The algebraic terms in Appendix~\ref{sec:hintz-small-theorem}
transform in the same way. The two lifts consequently have the
same eigenvalues at $k$ and $-k$, which makes the quartic even
under this simultaneous reversal.

The calculation at a radial root gives the explicit quartic
\eqref{eq:short-quartic} with the symmetry normalisation of
Eq.~\eqref{eq:coupled-gauge-scalars}. Its right-hand side is
$(\alpha-1)(\alpha-9)\mathcal Q_\sigma(\eta)/\alpha^2$.
The expression for $w$ in Eq.~\eqref{eq:quartic-variables}
follows from $\alpha s_q^4=64\beta$ and
$\alpha w=V^2-\mathcal B(k)/4$.

\paragraph{Calculation at a radial root.}
Choose units in which a simple nonzero root of $Y$ is at $y=1$.
Introduce regular Killing coordinates by replacing the old
differentials by the new ones plus
$\mathsf L_y\dd y/(2\sqrt y\,Y)$, where $\mathsf L_y=(y^2,-y,\mu)$.
At a physical outer horizon this sign gives the retarded chart. Indeed,
the shift of $\dd t_{\rm BL}$ has leading term
$+\dd y/[4\pi T(y-y_+)]$. Either radial exponent class gives
the same joint separation constants. In the coframe
$(\dd x,\dd y,\theta_x,\theta_y,\theta_5)$ the replacement cancels
$g_{22}$ and gives $g_{24}=-1/(2\sqrt y)$. The other entries in
Eq.~\eqref{eq:cclp-canonical} are retained. Both $A$ and $h$ have
their previous coframe expressions. The coframe expression for $p$
gains $2q^2\dd x\wedge\dd y/(\delta^2\sqrt y)$, since
$(\ell_0+y\ell_2)(\mathsf L_y)=8q^2Y$.

At $y=1$ the fourth frame vector is proportional to the null generator
$K=\left.\mathsf L_y\right|_{y=1}$. Set $H(K,\cdot)=\mathfrak a(K)=0$ and write
\[
 u_{\rm H}=(H_{11},H_{13},H_{15},H_{33},H_{35},
          \mathfrak a_1,\mathfrak a_3,\mathfrak a_5)^{\mathsf T}.
\]
The $44$ Einstein equation makes the screen trace vanish.
With $D=x-1$ this gives
$H_{55}=4XH_{11}/(xD)-DH_{33}/X\equiv T u_{\rm H}$.
The three $4i$ Einstein equations for $i=1,3,5$ and the
fourth Maxwell equation take the form
\[
  A u_{\rm H} + a H_{55}+c\partial_x H_{55}+M
      (H_{12},H_{23},H_{25},\mathfrak a_2)^{\mathsf T}=0,
\]
Insert $T u_{\rm H}$ and $\partial_x(T u_{\rm H})$ and solve for
$(H_{12},H_{23},H_{25},\mathfrak a_2)$ by applying
$-M^{-1}(A+aT+cT'+cT\partial_x)$ to $u_{\rm H}$.
Here $A$ can itself contain a first $x$ derivative. Normal
derivatives and $H_{22}$ drop out of the five equations.

Apply the two symmetries to these fields and restore the gauge on the
screen. For an output $(\widehat H,\widehat{\mathfrak a})$ put
$m_i=-\ii k(E_i)$ and let $v_i$ denote the lower components of the
gauge vector. The components used in the projection are
\begin{align*}
 v_4&=\frac{\widehat H_{44}}{2(m_4-\Gamma^4_{44})},&
 v_i&=\frac{\widehat H_{4i}-E_i v_4+
            (\Gamma^4_{4i}+\Gamma^4_{i4})v_4}{m_4}
             \quad(i=1,3,5),\\
 \chi&=\frac{\widehat{\mathfrak a}_4-v^j f_{0,j4}}{m_4}. &&
\end{align*}
One may set $v_2=0$, since it drops out of the screen projection.
Subtract Eq.~\eqref{eq:gauge} with these components. This gives two
operators $D_0+D_1\partial_x$ and $B_0+B_1\partial_x$ on $u_{\rm H}$ for
$S_1-S_2$ and $S_2$, respectively. Both are first order and independent
of the normal derivatives and $H_{22}$. To differentiate the
temporal gauge off the root, one can replace each coframe leg
$e^j$ of the input by $e^j-e^j(K)e^4/e^4(K)$, keeping $K$ fixed as
$y$ varies.

The smooth horizon data account for one of the two radial
exponent classes. Indeed in these regular coordinates the Fourier phase
removes one of the two powers in Eq.~\eqref{eq:indicial}. At its
leading smooth order the radiative data are the trace-free metric
and the Maxwell field on the screen, with the other entries supplied
by the null constraints and gauge. If these data vanish, the first
nonzero radiative coefficient would have to occur at a positive
integer shift of the smooth indicial power. The leading normal
equation in the smooth null frame has no such root at nonresonant
frequency. Thus restriction to $u_{\rm H}$ is injective on the smooth
sector. Each dimension-four joint eigenspace contributes two
smooth data, by the radial multiplicities proved below. Fixing the
first eigenvalue in the restricted operators gives a first-order
equation for $u_{\rm H}$ with eight freely prescribable local values.
The leading matrices obey $[D_1,B_1]=0$, $B_1^2=\alpha X\id$ and
$(D_1^2-X\id)(D_1^2-9X\id)=0$. In particular $D_1+B_1$ is
invertible for generic parameters. Consequently the restricted
operators recover the same joint eigenvalues with half the
multiplicities of the ordinary-point calculation.

Let $v_0=V-\eta$ from Eq.~\eqref{eq:quartic-variables}. Fix $V$ and
eliminate $\partial_x u_{\rm H}$ using the second operator. The matrix whose
eigenvalue is $U$ is
\begin{equation}
 E(V)=D_0+\frac54s_q\id+D_1 B_1^{-1}
                    \big[(V-v_0)\id-B_0\big].
 \label{eq:horizon-quartic-matrix}
\end{equation}
Equivalently one can fix $\sigma$ first, as in Eq.~\eqref{eq:sm-q}.
The two determinant equations differ by the nonzero factor from
exchanging the leading matrices used to eliminate $\partial_x$.

Write the right-hand side of Eq.~\eqref{eq:short-quartic} as
$U^4+P_2U^2+P_1U+P_0$, where
\begin{align*}
 P_2={}&s_q^2/4-3C_2-10w,\\
 P_1={}&8s_q w-3s_q^2 V/2+12 k_tk_\psi,\\
 P_0={}&9 w^2+(9C_2-19s_q^2/4)w
       -\tfrac14s_q^2(s_q^2/2-3C_2)+\tfrac32s_q^3 V
\\
      &\quad+9\lambda M_0/q+9k_tk_\phi-9\lambda k_\psi^2
       -\tfrac{15}2s_q k_tk_\psi .
\end{align*}
The contractions giving the traces can be made at $x=-1$ in these
units, where the coframe is regular for generic parameters. Use
$Y_1=-\mu^2-C_2-\lambda$ in all entries and
$B_1^{-1}=B_1/(\alpha X)$. Substitution in
Eq.~\eqref{eq:horizon-quartic-matrix} gives
\begin{equation}
  \tr E=0,\qquad \tr E^2=-4P_2,\qquad
  \tr E^3=-6P_1,\qquad \tr E^4=4P_2^2-8P_0 .
  \label{eq:horizon-quartic-traces}
\end{equation}
For the last three contractions the sums over matrix entries can
be taken as $\sum E_{ij}E_{ji}$,
$\sum (E^2)_{ij}E_{ji}$ and $\sum (E^2)_{ij}(E^2)_{ji}$,
respectively. In each case the expression is a polynomial in $V$
of degree at most the order of the trace. Its coefficients can also
be compared by substituting $V=0,1,2,3,4$ while leaving the
background and Fourier parameters free. Newton's identities with
multiplicity two now give $U^4+P_2U^2+P_1U+P_0$. Expressing this
polynomial in $\eta$ at fixed $\sigma$ and making it monic gives
Eq.~\eqref{eq:short-quartic}. All comparisons are rational identities.
Adjoining the radial root to the parameter field to choose the units
does not affect equality in the original field. The result extends
to the regular flat chart by taking $\lambda=0$.

\subsection{Derivation of the accessory values}
\label{sec:accessory-derivation}

We derive Eqs.~\eqref{eq:accessory-regular-explicit},
\eqref{eq:accessory-position-explicit} and
\eqref{eq:accessory-derivative-explicit} of
section~\ref{sec:explicit-accessories}. It suffices to work out the
angular equation. The exchange in Eq.~\eqref{eq:accessory-exchange}
leaves $s_q,U,V,w,\beta$ fixed and takes $\gamma_x$ to $\gamma_y$,
giving the radial coefficients.

\paragraph{The apparent singularity.}
The expressions above satisfy $\pi^2=J_x(t)+\mathcal H X(t)$
on the entire quartic. This can be checked without computing any
minors. To see this, set $d=s_q$, $C=C_2$, $g=\lambda(\mu-q)$ and
$\mathcal A=\lambda X_1$, and use
\[
 K=k_t^2/\lambda,\quad j=(dn-2k_tk_\phi)/K,\quad
 c=\mathcal A+dg=\lambda M_0/q,\quad P=\lambda k_\psi^2 .
\]
Eliminate $P$ using Eq.~\eqref{eq:short-quartic} in the form
\[
 \begin{aligned}
 P={}&\frac19\big[9w^2+(-10U^2+8dU+9C-19d^2/4)w\\
    &\qquad +(U^2-d^2/4)(U^2+d^2/2-3C)-\tfrac32 d^2(U-d)V\big]
           +c-\frac{jK}{2}+\frac{4U-d}{3}n .
 \end{aligned}
\]
The remaining squares can be eliminated in the order
\begin{align*}
 n^2&=KP,\\
 V^2&=\alpha(w-K/4)+\frac{4K}{d^4}
             \left(j+\frac{d^2-4C}{4}\right)^2,\\
 c&=\frac{(d^2-4C)^2-\alpha d^4}{64}.
\end{align*}
Write $F_1=(dn-jK)/2$, $F_2=(d^2P-2djn+j^2K)/4$ and
$F_3=(dP-jn)/2$. These are $k_tk_\phi$,
$\lambda k_\phi^2$ and $\lambda k_\phi k_\psi$, respectively.

To eliminate $g$, put $\gamma=g/\lambda$ in
Eqs.~\eqref{eq:accessory-regular-denominator}
and \eqref{eq:accessory-regular-explicit}. Write $D_x=D_\circ-g$
and the right-hand side of Eq.~\eqref{eq:accessory-regular-explicit}
as $R_\circ+g(w-K/4)$, where $D_\circ,R_\circ$ are the values at
$\gamma=0$. The regular coefficient therefore gives
\[
 g=\frac{N_g}{D_t},\qquad D_t=K-4\mathcal H,\qquad
 N_g=4\big[R_\circ-(\mathcal H-w)D_\circ\big].
\]
Denote the right-hand sides of Eqs.~\eqref{eq:accessory-position-explicit}
and \eqref{eq:accessory-derivative-explicit} by $N_t$ and $N_\pi$.
Then $\lambda t=N_t/D_t$ and $\lambda\pi=N_\pi/D_t$. For
$z=\lambda t$ the required polynomial on the right is
\begin{align*}
 \lambda^2[J_x(t)+\mathcal H X(t)]={}&
 -\tfrac14 D_t z^3+\left[\mathcal H C+(2F_1+P)/4\right]z^2\\
 &+\left[\mathcal H c+(CP-F_2)/4-g(d\mathcal H+n/2)\right]z\\
 &\quad +cP/4+g(2F_3-dP)/4+\mathcal H g^2 .
\end{align*}
Substitute $z=N_t/D_t$ and $g=N_g/D_t$ and multiply by $D_t^2$.
The difference from $N_\pi^2$ vanishes by the two square replacements
above. This also explains why the lower entry of
Eq.~\eqref{eq:scalar-compact-matrix} is polynomial for these
expressions, even if they are evaluated without using the Taylor
minors. The calculation extends by rational continuation to the
flat case and to the radial equation by Eq.~\eqref{eq:accessory-exchange}.

\paragraph{Identification with the minor formulas.}
The comparison uses the smooth radial branch of
Eq.~\eqref{eq:horizon-quartic-matrix}. Continue to use $Y(1)=0$,
and put $D=x-1$ on this line. Let $A_V=B_1^{-1}[(V-v_0)\id-B_0]$.
Define
$W=-W^{\mathsf T}$ by the following upper entries, with all others
zero,
\begin{align*}
 W_{13}&=\frac{3Dx(1+x)}{4X^2},&
 W_{15}&=\frac{3x}{X},&
 W_{16}&=\frac{Dx(1+2x)}{2X^2},&
 W_{17}&=\frac{x(5+x)}{2X},\\
 W_{23}&=\frac{3(1+3x)}{4X},&
 W_{25}&=\frac{3(3+x)}{2D},&
 W_{26}&=\frac{3x(3+x)}{4X},&
 W_{27}&=\frac{3(1+3x)}{2D},\\
 W_{34}&=-\frac6D,&
 W_{38}&=-\frac{3D}{2X},&
 W_{45}&=\frac{6(1+x)X}{D^2x},&
 W_{46}&=\frac{1+5x}{D},\\
 W_{47}&=\frac{4(2+x)X}{D^2},&
 W_{58}&=-3,&
 W_{68}&=\frac{Dx}{2X},&
 W_{78}&=1.
\end{align*}
Substitution of the two horizon operators gives
$EW=WE^{\mathsf T}$,
$W'-A_VW-WA_V^{\mathsf T}=(x^{-1}+D^{-1})W$ and
$\det W=81D^8/X^4$. On the sheet $U$, define
\[
 \Omega=\frac{[E^3+UE^2+(U^2+P_2)E+
                     (U^3+P_2U+P_1)\id]W}{xD}.
\]
The polynomial in $E$ is proportional to the projector onto $U$.
Thus $\Omega$ is horizontal, alternating and of rank two.

Use the rescaled Maxwell observation $u=xD\mathfrak a_5$. If $e$
is the eighth coordinate row, put $e_0=xDe$,
$e_1=e_0'+e_0A_V$ and $e_2=e_1'+e_1A_V$. Define
$F=Xe_0\Omega e_1^{\mathsf T}$ and $S=X^3e_2\Omega e_1^{\mathsf T}$.
They have the same constant overall normalisation. The equation
of the observation is
\begin{equation}
 u''=\left(\frac{F'}F-\frac{X'}X\right)u'+\frac{S}{X^2F}u .
 \label{eq:horizon-observation-normal}
\end{equation}
The Wronskian formula follows by differentiating the two rows against
the horizontal alternating form. For the degree of $F$, compute
$E^2We^{\mathsf T}$ and $eA_VE$ before the last contraction.
The four quantities $-xDXeA_VE^jWe^{\mathsf T}$, $0\le j\le3$,
are cubic polynomials in $x$. They give $F$ after multiplying
by $U^3+P_2U+P_1$, $U^2+P_2$, $U$, and $1$ respectively.

Taking the leading smooth radial coefficient in
Eq.~\eqref{eq:frame} gives a rational map in $x$ from the
angular factor to the horizon data. The map preserves the
angular monodromy.
The polynomial $S$ has degree at most six. At a root of $X$, regular
singularity bounds the double pole of the scalar coefficient.
The finite powers are the two Fourier powers with sum zero, since
$F$ is nonzero at the root. The integer shifts of these powers are
locally constant, and the reference calculation below fixes both
shifts to zero. Therefore $S\equiv J_xF\bmod X$. At a simple
ordinary zero of $F$ both solutions are analytic and the Wronskian
has a simple zero. The coefficient of $u$ has at most a simple pole
there. The divisors $x=0$ and $x=1$ have trivial angular monodromy.
For $F X\ne0$ there, the roots are integers with sum one.
At the reference parameters they are $0,1$, and as above they
remain so for the generic observation. A nonzero simple-pole
residue would give a logarithm and is excluded by the monodromy.
For the bound at infinity, set $G=\operatorname{diag}(x^{w_i})$
with $w_i=(-2,-1,-2,1,0,-1,0,-1)$. The matrices in the new frame
are $\widetilde A=G^{-1}A_VG-G^{-1}G'$,
$\widetilde E=G^{-1}EG$ and $\widetilde\Omega=G^{-1}\Omega G^{-\mathsf T}$.
The first is $O(x^{-1})$, the second is $O(1)$ and the third is
$O(x^{-1})$. Write $\widetilde A=A^{[1]}/x+A^{[2]}/x^2+\cdots$.
The observation row is $(x-1)e$. Its first differentiated row begins
with $b_0+b_1/x$, where
\[
 b_0=e(I+A^{[1]}),\qquad b_1=e(A^{[2]}-A^{[1]}).
\]
Substituting the projected horizon matrix $A_V$ gives $b_0 A^{[1]}=0$.
Thus the second differentiated row begins with $b_2/x^2$,
where $b_2=b_0A^{[2]}+b_1(A^{[1]}-I)$. This gives
$S/(X^2F)=O(x^{-3})$ and the asserted degree.

To put Eq.~\eqref{eq:horizon-observation-normal} in the normalisation
of section~\ref{sec:scalar-equations}, let $Q$ be the quadratic determined by
$XF'Q\equiv -S\bmod F$. At a simple ordinary zero of $F$ the
slope condition is $Xu'=Qu$, so $v_1=(Qu-Xu')/F$ is analytic.
The Wronskian shows that $(v_1,u)$ is a nonsingular pair there.
Direct differentiation gives
\begin{equation}
 X\,\partial_x\binom{v_1}{u}
   =\begin{pmatrix}-Q&T\\-F&Q\end{pmatrix}\binom{v_1}{u},
 \qquad T=\frac{XFQ'-XQF'+FQ^2-S}{F^2}.
 \label{eq:horizon-observation-frame}
\end{equation}
The numerator of $T$ vanishes to order two at the zeros of $F$,
and its degree is at most seven, so $T=a(x-t)$. Write
$F_j^{\rm obs}=[x^j]F$, $Q_j=[x^j]Q$ and $S_6=[x^6]S$.
The leading coefficient is $a=Q_2(Q_2-\lambda)/F_3^{\rm obs}$.
Set $u=[(Q_2-\lambda)x+Q_1+(Q_2-\lambda)t]v_1/a+v_2/a$.
This removes the cubic term in the lower off-diagonal and gives
$-\lambda x^2$ as the leading term in the upper diagonal.
The constant term in the shear sets its linear term to zero. This is the shifted
infinity normalisation of Eq.~\eqref{eq:scalar-compact-matrix}.
It gives $\pi=-Q(t)$ and
$\mathcal H=[\pi^2-J_x(t)]/X(t)$.

To identify $Q$ it suffices to compare $F$ and $S_6$ in the two
calculations. In fact $Q$ obeys
\begin{equation}
 Q^2-TF\equiv J_x \pmod X .
 \label{eq:horizon-accessory-congruence}
\end{equation}
For given $F,S_6$, the two leading coefficients of the numerator in
Eq.~\eqref{eq:horizon-observation-frame} express both coefficients of
$T$ in terms of $Q$. In addition to $a$ above one uses
\[
 [x^0]T\, (F_3^{\rm obs})^2
 =2F_3^{\rm obs}(Q_2-\lambda)Q_1-C_2F_3^{\rm obs}Q_2
      +F_2^{\rm obs}Q_2^2-2aF_3^{\rm obs}F_2^{\rm obs}-S_6 .
\]
Equation~\eqref{eq:horizon-accessory-congruence} then gives three
equations for the three coefficients of $Q$. We specify the branch
by a regular comparison at reference parameters below.

For this comparison write the numerator in
Eq.~\eqref{eq:scalar-compact-matrix} as
$\bigl(\begin{smallmatrix}A_x&x-t\\ C_x&-A_x\end{smallmatrix}\bigr)$
and observe $Mv_1+v_2$ with $M=a_1x+a_0$. Taking the determinant
of the observation row and its first differentiated row gives
\[
 F_{\rm tr}=(x-t)M^2-2MA_x-C_x-XM' .
\]
The quadratic in the observation frame is
$Q_{\rm tr}=(x-t)M-A_x$. Use it in
Eq.~\eqref{eq:horizon-observation-frame} with $T=x-t$ to compute
the leading scalar coefficient. In the following two identities use the
dimensionless coordinate $z=\lambda x$ and let
$\widehat f_j=\lambda^{3-j}F_j^{\rm obs}/F_3^{\rm obs}$,
$\widehat t=\lambda t$, $\widehat\pi=\lambda\pi$,
$h=\mathcal H-K/4$, and
$\ell=\lambda(p_{03}+p_{12})$, where
$p_{12}=C_2/\lambda-F_2^{\rm obs}/F_3^{\rm obs}$ and
$p_{03}=S_6/(\lambda^2 F_3^{\rm obs})$.
To obtain $\ell$ directly from the horizon data, expand
$\widetilde\Omega=\Omega^{[1]}/x+\Omega^{[2]}/x^2+\cdots$
using the first two terms of $\widetilde E$ in the projector.
The required contractions are
\[
 r_0=e\Omega^{[1]}b_0^{\mathsf T},\qquad
 r_1=e(\Omega^{[2]}-\Omega^{[1]})b_0^{\mathsf T}
          +e\Omega^{[1]}b_1^{\mathsf T},\qquad
 s_3=b_2\Omega^{[1]}b_0^{\mathsf T}.
\]
They give $F_3^{\rm obs}=\lambda r_0$,
$F_2^{\rm obs}=C_2 r_0+\lambda r_1$ and $S_6=\lambda^3 s_3$,
so $\ell=\lambda(s_3-r_1)/r_0$.
Matching $[x^2]F_{\rm tr}/[x^3]F_{\rm tr}$ and the leading
scalar coefficient to their horizon values fixes
\[
 \frac{a_1}{\lambda}=\frac{\ell}{h-\ell},\qquad
 2a_0=a_1\left(\frac{C_2-h}{\lambda}+p_{03}+t\right)
                                  +C_2+h-\lambda t .
\]
These choices match $S_6/F_3^{\rm obs}$ and the $z^2$ coefficient
of the monic cubic Wronskian. For the other coefficients put
$m_*=\ell/h$ and
$\beta=[C_2+\widehat t+h-2\ell+m_*(\ell-C_2+\widehat f_2)]/2$.
The remaining coefficients satisfy
\begin{align}
 m_*\,\widehat f_1={}&
  \beta^2-2\beta\widehat t-2(1-m_*)\widehat\pi
 -(1-m_*)\mathcal A
 -(1-m_*)^2(j_2+\mathcal H C_2+h\widehat t),\notag\\
 m_*\,\widehat f_0={}&
 -\widehat t\beta^2-2(1-m_*)\beta\widehat\pi-(1-m_*)g^2
 -(1-m_*)^2\big[j_1+\mathcal H\mathcal A
                   +(j_2+\mathcal H C_2)\widehat t+h\widehat t^2\big].
 \label{eq:horizon-wronskian-identity}
\end{align}
Here $j_2=(2F_1+P)/4$ and $j_1=(C_2P-F_2)/4-gn/2$, with
$F_1,F_2$ the Fourier products in the apparent-singularity calculation.
These are exactly the coefficients of the trial Wronskian divided
by $(1+a_1/\lambda)^2$.

Subtract the left-hand sides in
Eq.~\eqref{eq:horizon-wronskian-identity} from the right-hand sides.
In each difference set $\delta=dq$ and $\mathcal A=c-dg$.
Use $\lambda t=N_t/D_t$, $\lambda\pi=N_\pi/D_t$ and $g=N_g/D_t$
from the apparent-singularity calculation, where $D_t=-4h$.
Set $\mathcal H=h+K/4$. After cancelling their common scale, the
four coefficients of $F$ in increasing powers of $x$ have degrees
$2,1,0,0$ in $g$, and $\ell$ is independent of $g$. Substituting
$g=N_g/D_t$, which is affine in $1/h$, leaves only the powers
$h^{-1},h^{-2}$ in the first difference and
$h^{-1},h^{-2},h^{-3}$ in the second.

For these five coefficients keep
$s=\ell(\ell-C_2+\widehat f_2)$ as a single quantity, so
$2\beta=C_2+\widehat t+h-2\ell+s/h$.
The coefficients are then quadratic in $\ell,s$.
In the first two, the pairs of coefficients of $\ell s,s^2$
are $(-1,0)$ and $(0,1/4)$. For each of the last three rows,
add its $\ell s$ coefficient times the first row and subtract
four times its $s^2$ coefficient times the second row.
Now substitute the contractions for $\widehat f_j$ and $\ell$,
clear the denominators and replace $n^2,V^2$ by the expressions
in the apparent-singularity calculation. Replace
$\mu^2$ by $d\mu-C_2-\lambda-c/\lambda$ and
$(-\ii k_t)^2$ by $-\lambda K$. The coefficients of the remaining
monomials vanish in each row. This proves the Wronskian identity
on the spectral curve with the geometry and Fourier covector arbitrary.

In the canonical coframe the coefficients of $X$ can be varied
before selecting the root that lies at $-1/\lambda$ in
Eq.~\eqref{eq:polys}. Indeed, set
$(x,y)=s(\bar x,\bar y)$,
$(\mu,q)=s^{3/2}(\bar\mu,\bar q)$ and
$(\dd t,\dd\phi,\dd\psi)=(s^{-1/2}\dd\bar t,s^{-3/2}\dd\bar\phi,
s^{-1}\dd\bar\psi)$. This preserves the form of
Eq.~\eqref{eq:cclp-canonical} with
$\bar X(\bar x)=X(s\bar x)/s^3$, and likewise for $Y$.
If $r$ is a nonzero root of $X$, taking $s=-\lambda r$ recovers
Eq.~\eqref{eq:polys} with a choice of the two remaining roots.
We use this freedom to do the local comparison in the units $Y(1)=0$.

Take $(\mu,q,X_1,C_2,\lambda)=(1,2/3,-2/3,0,1)$,
$(k_t,k_\phi,k_\psi)=(\ii,0,0)$ and $(U,V)=(1,0)$. The
spectral polynomial at $V=0$ is $(U^2-1)(U^2+2)$, so $U=1$
is a simple root. The contractions defining $F$ and $S$ give
\begin{align*}
 X&=x^3-2x/3+1/9,\qquad
 F=4X-\tfrac49(3x-1)(6x-5),\\
 27S&=-2+9x+38x^2-171x^3+144x^4+126x^5-162x^6 .
\end{align*}
The cubic $F$ has simple roots and is nonzero at $0,1$ and
at the roots of $X$. Dividing $S$ by $X$ gives
$S\equiv x^3F/4\bmod X$, which fixes the finite-root powers
used above. At this point the proposed values are
$(\mathcal H,t,\pi)=(0,1/4,1/16)$ and $(a_1,a_0)=(-2,3/2)$.
Substituting
\[
 Q=(x-t)(a_1x+a_0)-A_x=-x^2+2x-\tfrac12,\qquad
 T=\tfrac12(x-\tfrac14)
\]
into Eq.~\eqref{eq:horizon-observation-frame} gives the displayed
$S$ and identifies the two branches at this point.

To check local uniqueness, differentiate
Eq.~\eqref{eq:horizon-accessory-congruence} at fixed $F,S_6,J_x,X$.
The derivatives of $T$ with respect to $Q_0,Q_1,Q_2$ there are
$0,-1,-1-3x/4$. The three columns of the Jacobian are therefore
the remainders of $2Q$, $2xQ+F$ and $2x^2Q+(1+3x/4)F$
on division by $X$. In the basis $(1,x,x^2)$ this gives
\[
 \begin{pmatrix}
 -1&-2&-2\\
 4&7&59/9\\
 -2&-4&-10/3
 \end{pmatrix}.
\]
Subtracting twice the first row from the last gives determinant $2/3$.

Since the two Wronskians and the leading coefficient at infinity
agree, Eq.~\eqref{eq:horizon-accessory-congruence} has the same input
for both calculations. The invertible Jacobian identifies their
solutions on a neighbourhood of the reference branch.

The quartic is irreducible over the canonical parameter field.
To see this, keep the same geometry and set all three Fourier
labels to zero. The specialised polynomial is
\[
 (U^2-V^2)(U^2-9V^2)
   +U^2+(32V^2-6V)U-19V^2+12V-2 .
\]
At large $V$ write each root as $U=s_1V+s_0+s_{-1}/V+O(V^{-2})$.
The coefficients of $V^3$ and $V^2$ in the quartic give
\[
 \begin{array}{c|rrrr}
 s_1&1&-1&3&-3\\ \hline
 s_0&2&2&-2&-2\\
 s_{-1}&3/2&-9/4&-7/4&5/2
 \end{array}
\]
Any monic factor over $\mathbb C(V)$ has polynomial coefficients
in $V$, so the sum of its roots has no $1/V$ term. No nonempty
proper subset of the four $s_{-1}$ sums to zero. This proves
irreducibility on the specialised curve and hence for the generic
monic quartic, whose coefficients are regular at the specialisation.
Equality on the reference branch therefore extends as a rational
identity. This identifies the accessory values in the shifted
normalisation, which is the one used in Eq.~\eqref{eq:accessory}.
The exchange~\eqref{eq:accessory-exchange} gives the radial result.
The rational identities extend to the regular flat chart at
$\lambda=0$.

\section{Continuation around the physical singularities}
\label{sec:sm-monodromy}

We return to the eigenvalue count in appendix~\ref{sec:app-quartic}.
At large $\sigma$ the eigenvalues of $S_2/\sigma$ fall into four
groups, each of total multiplicity four. We still have to show that
the eigenvalues within each group coincide. Enclosing each group in
a separate contour defines a projector that commutes with analytic
continuation along closed paths in complex $x,y$. We show that the
continuation maps, or monodromies, act irreducibly on its image.
Since $S_2$ commutes with these maps, it acts as a scalar there.

\subsection{The four joint eigenspaces}

Remove the three angular lines, the three radial lines and the
diagonal from the complex canonical plane. The two cubics have
disjoint simple zeros. The product theorem of Oka and Sakamoto
states that if two plane curves of degrees $d_1$ and $d_2$ meet at
$d_1d_2$ distinct points in $\mathbb C^2$, the fundamental group of
the complement of their union is the direct product of the two
complement groups~\cite{okasakamoto}. Apply this first to the angular
and radial unions, which meet at nine points, and then to their union
and the diagonal, which meet at six points. The resulting group is
$F_3^{(x)}\times F_3^{(y)}\times\mathbb Z_D$, where the last
factor is generated by a loop about the diagonal.
The first two factors are generated by the three loops around
roots of their respective cubics. The first-label connection is
regular on this complement by the spatial symbol calculation above.
Thus the group describes continuation of the physical fields,
including at ordinary points where an observation matrix fails.

At a pure root, use the coordinates in
appendix~\ref{sec:pure-root-factors}. The normal wave term is a nonzero
multiple of $\partial_U\partial_V$ in a smooth coframe. The
Fourier phase fixes the difference between the $U$ and $V$
powers, up to the integral boost weight of the component. One
of the two normal powers must vanish at leading order. Returning
to the stationary components gives the two exponent classes of
Eq.~\eqref{eq:indicial}, modulo integers. Neither label is
used in this argument. Similarly the indicial powers at either
conformal infinity are integers in the canonical coordinate
by the radial-gauge expansion in appendix~\ref{sec:electric-chart-infinity}.
Logarithms do not change these monodromy eigenvalues.

To exhibit an open set where the determinant relations constrain the
multiplicities, take $(a,b,m,q,\lambda)=(1/3,1/2,2,1/4,1/5)$
and let $\sigma$ be large. For an invariant subspace, divide
the angular and radial determinant monodromy relations
to cancel the determinant of the diagonal loop. The axis
exponents are $\pm m_\phi/2$ and $\pm m_\psi/2$, with $m_\phi,m_\psi$
held fixed. The third angular exponent is
$\pm\omega/(2\sqrt\lambda)$, by the expression for $\ell_x$
at $x=-1/\lambda$. Each radial exponent is affine in $\omega$
up to a choice of sign, and its slope has magnitude
\[
 \frac{|(r+a^2)(r+b^2)+abq|}{2\sqrt{|r|}\,|Y'(r)|}
\]
at a root $r$ of $Y$. The slopes are real at the negative
root and imaginary at the two positive roots. To bound them,
use $720Y=144y^3+772y^2-2616y+125$. Changes of sign bracket
the roots in $(-7.72679,-7.72677)$, $(0.04848,0.04849)$
and $(2.31718,2.31720)$. The slope magnitudes then lie in
$(0.65,0.66)$, $(0.057,0.058)$ and $(0.45,0.46)$,
respectively. The third angular slope lies in $(1.11,1.12)$.

At each root with frequency-dependent exponents let the signed
multiplicity be the difference of their multiplicities. The determinant
relation requires the angular exponent sum minus the radial one
to be an integer. For fixed multiplicities this reads
$A\omega+B\in\mathbb Z$. If $A\ne0$ it holds only at isolated
complex frequencies. We can therefore set $A=0$ at generic $\omega$
and compare the real and imaginary parts of the slope $A$.

Only the two positive radial roots contribute to $\operatorname{Im}A$.
Their slope magnitudes have ratio greater than seven and each signed
multiplicity has magnitude at most four. Both signed multiplicities
must therefore vanish. This excludes ranks one and three, since in
odd dimension they would be odd. In even dimension the two remaining
frequency-dependent powers have signed multiplicities $0,\pm2$ or
$\pm4$. Their slope magnitudes have ratio strictly between one and two,
so $\operatorname{Re}A=0$ forces these multiplicities to vanish as well.

In dimension two the representation would have
both eigenvalues of a generator from each free group and hence
two nonscalar factors. It would be irreducible, since a line
has already been excluded. An irreducible representation of
a product is a tensor product of representations of its
factors. Two nonscalar factors require dimension at least four.
This excludes the two-plane.

As a result the four spectral groups are irreducible. The
second lift, which commutes with monodromy, acts by four
distinct scalars, each on a space of dimension four. Applying
the same even-dimensional bound to a full group shows that
both free groups act nonscalarly. All the
exclusions above concern a finite list of exponent sums, each
separated from the integers, so they persist on an open set
of black-hole and Fourier parameters. The characteristic and
annihilation identities are rational identities in those
parameters and in $\sigma$, so they hold on the generic chart.
Equation~\eqref{eq:sm-q} recovers the quartic by Newton's
identities. Since the slope bounds are independent of the
azimuthal numbers, the argument also gives a generic open set
on each fixed integer azimuthal slice.

It remains to determine how a solution changes on going around
the diagonal $x=y$. This loop is central and hence acts as a scalar on
each irreducible joint space. To determine the scalar, we first show
that the diagonal is regular singular and then calculate its
allowed powers in a weighted coframe.

\subsection{A direct wave proof of regularity at the mixed divisor}
\label{sec:mixed-wave-regularity}

This proof uses the original wave and gauge equations and only the rank
of the joint sector. Put $D=x-y=s^2$, $u=y$, and use the coframe
\[
 e^1=s\,\mathrm dx,\qquad e^2=s\,\mathrm dy,\qquad
 e^3=\theta_x/s,\qquad e^4=\theta_y/s,\qquad e^5=\theta_5.
\]
Write $X_0=X(u)$, $Y_0=Y(u)$, and assume
$u q X_0Y_0(X_0-Y_0)\ne0$ at the generic point of the mixed divisor.
The metric in this coframe is even in $s$. Its leading diagonal is
\[
 \left(\frac1{4X_0},-\frac1{4Y_0},-\frac{X_0}{u},
       \frac{Y_0}{u},-\frac1{u^2}\right).
\]
The relation $2s\dd s=\dd x-\dd y$ and Eq.~\eqref{eq:canonical-exterior}
give the scaled exterior derivatives. With $e^{ab}=e^a\wedge e^b$,
the entries needed through order $s$ are
\begin{align}
 s^4\dd e^1=s^4\dd e^2&=\tfrac s2 e^{12},\notag\\
 s^4\dd e^3&=s\bigl(e^{24}-\tfrac12e^{13}-\tfrac12e^{23}\bigr),\notag\\
 s^4\dd e^4&=s\bigl(-e^{13}+\tfrac12e^{14}+\tfrac12e^{24}\bigr),\notag\\
 s^4\dd e^5&=uq(e^{24}-e^{13})+O(s^2),
 &s^4 f_0&=q(e^{13}-e^{24}) .
 \label{eq:mixed-scaled-exterior}
\end{align}
For example, the $s^0$ term in the fourth line comes from the
terms proportional to $q/D^2$ in $\dd\theta_5$. Thus curvature and flux couplings
enter at the same order as the normal wave term for a phase of
order $D^{-1/2}$.

In a formal normal exponential part write
$\Phi=c(u)D^{-r}+\cdots$, $r>0$, and put
$\mathcal K=\tfrac12 s^2\partial_s$. This is the normalized first
frame derivative $s^4 e_1$; the second is
$-\mathcal K+s^3\partial_u$. The normalized orbit derivatives act
on the fixed Killing mode at order $s^3$ or higher. On amplitudes after
conjugation by $\exp(\Phi)$, the multiplication part
$k=\mathcal K\Phi$ has valuation $w=1-2r$ in $s$, while the
remaining derivative $\tfrac12 s^2\partial_s$ raises valuation by
at least one. Flatness of the joint connection preserves its formal
exponential factors under tangential differentiation. For $0<r\le1/2$
its normalized tangential derivatives are consequently of order at
least $s^2$.

\paragraph{The weighted normal equations.}
For the minors below we vary the Einstein equation in the Ricci form
of Eq.~\eqref{eq:field} and use the raised Maxwell equation for
$\mathfrak a=\delta A/\sqrt3$. In particular we do not apply the
additional negative trace reversal of appendix~\ref{sec:field-coefficients}.
Multiply these equations by $s^8$ and the diffeomorphism and electromagnetic gauge
parameters by $s^4$ on input to the gauge generator. To order $s$
these operators are $L_0(\mathcal K)+sL_1(\mathcal K)$ and
$G_0(\mathcal K)+sG_1(\mathcal K)$, respectively. Terms where
$\mathcal K$ differentiates a power of $s$ are retained in the
normalization. In particular the $s^4$ on gauge inputs adds
$2s$ to the first normalized frame derivative and $-2s$ to the
second. As $\left[\mathcal K,s\right]=s^2/2$, polynomial operations
in a commuting variable $k$ compute the coefficients through order
$s$ correctly.

The following coefficient rule gives the two normal matrices in this
frame. Write $\widehat E_a=s^4E_a$,
$\widehat C^a{}_{bc}=s^4 C^a{}_{bc}$ and
$\widehat\Gamma^c{}_{ab}=s^4\Gamma^c{}_{ab}$. Varying the Koszul
formula with the frame fixed gives
\begin{align}
 2g_c\delta\widehat\Gamma^c{}_{ab}={}&
 \widehat E_a H_{bc}+\widehat E_b H_{ac}-\widehat E_c H_{ab}\notag\\
 &-H_{ad}\widehat C^d{}_{bc}+H_{bd}\widehat C^d{}_{ca}
   +H_{cd}\widehat C^d{}_{ab}-2H_{cd}\widehat\Gamma^d{}_{ab} .
 \label{eq:mixed-koszul-variation}
\end{align}
There is no sum over $c$ on the left. In the Ricci tensor use the
contraction of Eq.~\eqref{eq:canonical-koszul}, varying one connection
at a time in the quadratic terms. A derivative on a scaled connection
is $\widehat E_a-\widehat E_a(\log s^4)$. In the Maxwell equation the
scaled curl is
$\widehat E_a\mathfrak a_b-\widehat E_b\mathfrak a_a
-\widehat C^c{}_{ab}\mathfrak a_c$. These formulas give $L_0(k)$ and
$L_1(k)$ by retaining orders zero and one. At these orders $u,q,X_0,Y_0$
can be treated as independent constants, since their scaled tangential
derivatives start at order $s^3$. In symmetric metric slots in
lexicographic order followed by the five normalized Maxwell slots,
the $L_0$ principal minor with one-based indices
$(1,2,3,4,5,6,7,10,11,12,13,14,15,20)$ has determinant
\[
 -884736\, q^6 u^5 Y_0^3(X_0-Y_0)^8 k^{22}.
\]
The $G_0$ minor, with gauge inputs $(V^1,\ldots,V^5,\chi)$ and output
indices $(1,2,3,4,5,16)$, is
$-k^6/(8u^4)$. The identity $L_0G_0=0$ then shows that
every normal amplitude at $k\ne0$ is pure gauge. This excludes
$r=1/2$. For $r>1/2$, the normally hyperbolic principal symbol
dominates after formal de Donder and Lorenz gauge fixing, since
$k$ has negative valuation and the normal squared norm has leading
coefficient $4(X_0-Y_0)k^2\ne0$. The same invertible principal term
solves the formal gauge equations within that exponential part.

For $0<r<1/2$, diagonalize $L_0$ over the ring of rational functions
regular at $k=0$ by invertible row and field transformations.
The fourteen nonzero entries have $k$-orders
\[
 d=(0,0,0,0,\underbrace{2,\ldots,2}_{8},3,3).
\]
The transformed $G_0$ takes values in the other six field slots.
Its restriction there has diagonal orders $(0,0,0,0,1,2)$.
The first correction to $L_0$, restricted to the positive-order
physical rows and columns, has $k$-order at least $d_i-1$ in
every entry of row $i$. The analogous statement holds for the
positive-order gauge rows in the six-slot gauge matrix. These are
coefficient identities through order $s$. They follow by inserting
Eq.~\eqref{eq:mixed-scaled-exterior} into
Eq.~\eqref{eq:mixed-koszul-variation} and collecting powers of $k$.
The order-$s$ gauge identity is $L_0 G_1+L_1 G_0=0$ in this
normalization.

For clarity, the unit diagonal blocks can first be inverted on the
formal amplitudes. Eliminating them changes each positive-order
block at order $s^2$, since both off-diagonal blocks start at
order $s$. Dividing positive-order rows by their respective leading
operators leaves perturbations of order bounded below by that of
$s/k$ and $s^2/k^3$ in the wave system and by that of
$s/k$ and $s^2/k^2$ in the gauge system. Here a leading power
of $\mathcal K$ has precisely the valuation of the corresponding
power of $k$ and is formally invertible when $w<1$. Every row
and field transformation used in the diagonalization is analytic
and invertible at $k=0$; commuting it past an order-$s$
coefficient affects only the order-$s^2$ remainder. Derivatives
in $u$ have the same remainder bound. If $r>1/6$, then
$w<2/3$, all the displayed perturbations raise valuation strictly,
and both inversions follow by formal recursion. The gauge inversion
sets the six gauge slots to zero, and the physical wave inversion
forces the remaining amplitudes to vanish. A nonzero physical
formal exponential part must therefore have $r\le1/6$.

Any positive formal slope of an unramified rank-four meromorphic
connection, measured in $D$, is at least $1/4$: in a minimal
ramification the distinct conjugates of its leading polar power
already occur among at most four exponential factors. The wave
bound excludes them all. Hence every rank-four physical joint
sector is regular singular at the generic point of $D=0$.
This argument concerns generic divisorial regularity and uses no
monodromy or Stokes description of the mixed divisor.

\subsection{Radial powers and observations at the mixed diagonal}
\label{sec:electric-chart-diagonal}

With regular singularity established in
section~\ref{sec:mixed-wave-regularity}, keep its scaled coframe
and $s^2=D$ to find the allowed powers. First set the three orbit
components of the potential variation to zero by the usual electric
displacement and Maxwell scalar. An orbit diffeomorphism can then
also set its two base components to zero: its contractions with
$\theta_x,\theta_y$ are fixed by the nonzero Maxwell coefficients.
The remaining orbit component, in the kernel of $F$, can fix
$H_{\psi\psi}=0$ since $k_\psi\ne0$. Thus this gauge has
$\mathfrak a=0$ and $h_{55}=0$, where $h_{ab}$ is the metric
perturbation in the scaled coframe. Both of these further gauge
changes leave the three electric base observations and $W$
unchanged.

The natural regularity test in this gauge is boundedness of
$h_{ab}$ for $1\le a,b\le4$ and of $v_a=s h_{a5}$ for
$a=1,\ldots,4$. This suffices for all four observations to be
regular. For the base rows it follows directly from
$H_{ij}=D h_{ij}$ for $i,j=1,2$. In the magnetic row
\eqref{eq:sm-magnetic} the curl vanishes. In the scaled frame,
$H(\partial_x,\mathsf L_y)=-yD h_{14}$ and
$H(\partial_y,\mathsf L_x)=xD h_{23}$, so
\[
 W=\frac{4q}{D}\bigl(yX h_{14}-xY h_{23}\bigr).
\]
The potentially singular numerator is eliminated by the $(1,4)$
Einstein equation. To compute it, insert Eq.~\eqref{eq:mixed-scaled-exterior}
in Eq.~\eqref{eq:mixed-koszul-variation}, and write $k$ for the first
scaled normal derivative before the $D^r$ substitution. The entries of
$s^8\delta E_{14}$ needed at $k=s=0$ are
\begin{equation}
 \begin{array}{c|rrrr}
     &h_{14}&h_{23}&h_{15}&h_{25}\\ \hline
  1  &-4q^2u&4q^2uY_0/X_0&0&0\\
  k  &0&0&-2q uY_0&-2q uY_0\\
  s  &0&0&-q uY_0&-q uY_0
 \end{array}
 \label{eq:mixed-14-row-table}
\end{equation}
All other entries have zero constant term. The $k$ and $s$ rows in
the table are needed only for the two displayed $s^{-1}$ slots. In
those slots the normal derivative on $s^{-1}D^r$ gives
$k=s(r-\tfrac12)$, and the $\tfrac12$ terms cancel the explicit $s$
row. The coefficient of $D^r$ then gives
\begin{equation}
 X_0 h_{14}-Y_0 h_{23}
       =-\frac{r X_0Y_0}{2q}(v_1+v_2).
 \label{eq:unitary-leading-mixed-row}
\end{equation}
Here the fields denote the leading coefficients and
$X_0=X(y),Y_0=Y(y)$ at $D=0$.
The remaining terms in the physical row have positive order in
$D$. The weights remove the odd powers of the frame change in
these coordinate-based variables. For the bounded branch with $r=0$,
Eq.~\eqref{eq:unitary-leading-mixed-row} sets the constant term of
$Xh_{14}-Yh_{23}$ to zero. Since $x=y$ at $D=0$, the numerator
of $W$ then has a factor of $D$.

\paragraph{The four normal coefficient matrices.}
The reconstruction and the gauge transformations above are meromorphic
in the weighted entries. For example, each product of two scaled
coframe legs and the weight in $v_a=s h_{a5}$ introduce only
integer shifts in the powers of $D$. Hence the fractional part
of a power is the same in these entries and in the physical data.
For a local solution with power $r$ use
$w=D^r(w_0+D w_1+\cdots)$, where $w$ contains the fourteen entries
$h_{ab},v_a$ in symmetric slot order and $w_0$ is nonzero.
If logarithms occur, apply the same calculation to the coefficient
of the highest logarithm in that exponent class.
Use $E_{ab}$ for the trace-reversed Einstein equation and $J^a$
for the raised Maxwell equation written as the divergence of the
varied densitized flux. Here the trace reversal is the one used to
put the background Einstein equation in Ricci form. Normalize both
equations by $s^8$, with an additional $s$ on $E_{a5}$ and
$J^a$ for $a<5$. Let $M_j(r)$ be the matrix of coefficient
operators of $D^j$ after applying the normalized operator to a
single input $D^r w_0(u)$ and factoring out $D^r$, with $u=y$.
Through order three the recurrence is
\[
 \sum_{j=0}^{n} M_j(r+n-j)w_{n-j}=0,
 \qquad n=0,1,2,3.
\]
These are matrices of tangential differential operators. In their
products derivatives act on the coefficients to their right.

Here are the coefficient rules for this calculation. In the scaled
coframe use
\[
 g_{ab}=\operatorname{diag}\!
 \left((4X(x))^{-1},-(4Y(u))^{-1},-X(x)/x,Y(u)/u,-1/(xu)\right).
\]
Compute the scaled brackets as
$s^4 C^a{}_{bc}=-s^4\mathrm d e^a(e_b,e_c)$ and use the Koszul
formula for the connection. The first two scaled derivatives are
$\tfrac12s^2\partial_s$ and
$-\tfrac12s^2\partial_s+s^3\partial_u$. Write $p_j=-\ii k_j$ for
the derivative eigenvalues on the mode of eq.~\eqref{eq:cclp-fourier-labels}.
The other three scaled derivatives act by multiplication by
\[
 s^3\left(x p_t-p_\phi+(\mu-q)p_\psi/x\right),\quad
 -s^3\left(u p_t-p_\phi+\mu p_\psi/u\right),\quad
 s^4 p_\psi/(xu).
\]
Insert the metric variation into the first variation of
Ricci in Section~\ref{sec:field-coefficients}. The two nonzero
scaled flux components are $(s^4 f_0)_{13}=q$ and
$(s^4 f_0)_{24}=-q$, up to antisymmetry. In the Maxwell equation use
$\delta f_0=0$ and
$\dot J_{\rm den}=\operatorname{tr}(g^{-1}h)J/2
                    -g^{-1}h J+(g^{-1}h J)^{\mathsf T}$,
where $J=g^{-1}f_0g^{-1}$. The Chern--Simons density has zero
variation in this gauge. When a scaled derivative acts on a connection
or flux already multiplied by $s^4$, subtract
$s^4 e_i(\log s^4)=(2s,-2s,0,0,0)_i$ times that quantity.
Taylor-expand $X(u+D)$ with $Y$ evaluated at $u$ and use
\[
 X_0-Y_0-u(X_0'-Y_0')=q^2-2q\mu,\qquad X_0''=Y_0''.
\]
All these steps are polynomial coefficient extractions after
expanding inverses with a nonzero constant term.

\paragraph{Eliminating the two candidate leading terms.}
Below write $X_0,Y_0$ as $X,Y$ in the coefficient formulas.
The rank-four multiplication matrix $M_0(r)$ uses the rows
$(E_{11},E_{12},E_{14},E_{55})$ and columns
$(h_{11},h_{12},h_{14},v_3)$ for its first elimination. The resulting
minor is triangular,
\begin{equation}
 \begin{pmatrix}
 -2uq^2&0&0&-u^2q(r-1)/X\\
 0&-4uq^2&0&u^2qr/(2X)\\
 0&0&-4uq^2&0\\
 0&0&0&-4q(r-2)
 \end{pmatrix},
 \label{eq:mixed-first-pivot}
\end{equation}
with determinant $128q^7u^3(r-2)$.
Use its inverse, extended by zero, as $R_0(r)$. Let $P(r)$
be the kernel basis obtained from the remaining ten slots and
$Z(r)=I-M_0(r+1)R_0(r+1)$. Then
$H(r)=Z(r)M_1(r)P(r)$ is of order zero. Its rank-eight
minor uses rows $(E_{13},E_{15},E_{22},E_{23},E_{33},E_{34},E_{35},E_{44})$
and columns $(h_{13},v_1,h_{22},h_{23},h_{33},h_{34},h_{44},v_4)$.
First use $E_{15}$ and $E_{35}$ to eliminate $v_1$ and $v_4$.
Their two pivots are $3Yr(r-2)$ and $3(X-Y)r(r-2)$. The
$(E_{13},E_{23})$ block on $(h_{13},h_{23})$ is
\[
 2r(r-1)\begin{pmatrix}Y&Y\\-X&Y-X\end{pmatrix}.
\]
In the remaining four rows factor out $r(r-1)$ and put $d_0=X-Y$.
The first column is $(-4d_0,8XYd_0/u,0,8Y^2d_0/u)^{\mathsf T}$.
Removing its lower entries gives the three-by-three block
\[
 \begin{pmatrix}
 3Y-X&0&-X(X+Y)/Y\\
 -2Y&-2d_0&2X\\
 Y(X+Y)/X&0&Y-3X
 \end{pmatrix}.
\]
The two-by-two minor in its second column is $4d_0^2$. Including
the row and column ordering of the eight slots gives the determinant
\[
 -1152Y^3 r^8(X-Y)^5(r-2)^2(r-1)^6.
\]
For $r\notin\{0,1,2\}$ these two eliminations reduce the leading coefficient
to $w_0=N(\alpha,\beta)^{\mathsf T}$, with the fixed basis
specified by
\[
 (h_{13},h_{14},h_{23},h_{24},v_1,v_2)
   =\bigl(X\alpha/Y,-\alpha,-X\alpha/Y,\alpha,-\beta,\beta\bigr)
\]
and all other entries zero.

To compute the next compatibility rows, put
\[
 j_1=-R_0(r+1)M_1(r)N,\qquad
 J_2=M_1(r+1)j_1+M_2(r)N .
\]
The $J^5-u^3 E_{55}$ row of the order-two system gives
\begin{equation}
 4p_\psi r u(X-Y)\beta=0.
 \label{eq:diagonal-pole-beta}
\end{equation}
This row annihilates both $M_0$ and the first reduced system;
it is the $J^5$ row of $Z(r+1)J_2$.
Thus $\beta=0$. At $r=-1$ one has $H(r+1)=H(0)=0$.
The $E_{15}$ row of $Z(r+1)J_2$ on the surviving amplitude
is $6q\alpha/u$. This excludes the exponent $-1$.

For $r\notin\{-1,0,1,2\}$, denote the first column of $N$ by
$n_1$ and use the extended inverse $R_1$ of the indicated minor
of $H$. Indeed the steps below require the first pivot at
$r,r+1,r+2$ and the second at $r,r+1$.
Particular operators on $\alpha$ for the next two coefficients are
\begin{align*}
 B_1&=(j_1)_1-P(r+1)R_1(r+1)Z(r+1)(J_2)_1,\\
 B_2&=-R_0(r+2)\bigl(M_1(r+1)B_1+M_2(r)n_1\bigr).
\end{align*}
The sum of the $E_{35}$ and $E_{45}$ rows at order three
annihilates the homogeneous contributions. For the arbitrary
kernel term in $w_2$ this is the same row sum of $H(r+2)$,
which vanishes identically. For the arbitrary two amplitudes
in $w_1$ it is the row sum of $J_2(r+1)$, which also vanishes.
The row sum of $M_0$ itself is zero. Applying this row sum to
$M_1(r+2)B_2+M_2(r+1)B_1+M_3(r)n_1$ gives
\begin{equation}
 \frac{3 p_\psi r(X-Y)^2}{Y u^2}\alpha=0.
 \label{eq:diagonal-pole-alpha}
\end{equation}
The inverse of $H(r+2)$ is unnecessary. Equations
\eqref{eq:diagonal-pole-beta} and~\eqref{eq:diagonal-pole-alpha}
exclude every noninteger power as well as each negative
integer other than $-1$, which was excluded by the separate row above.
The algebra holds over the rational parameter field, including at
$\lambda=0$, on the chart $uqXY(X-Y)k_\psi\ne0$. All diagonal
monodromy eigenvalues are therefore one. Since the monodromy
is scalar on the irreducible joint space, it is the identity.
The weighted fields are thus bounded Laurent series without
logarithms. Using Eq.~\eqref{eq:unitary-leading-mixed-row}
at $r=0$ proves that all four electric observations are
holomorphic at the mixed diagonal.

\section{Meromorphic frames and reconstruction}
\label{sec:sm-lattices}

The monodromies fix the finite-root exponent classes and make the
diagonal an ordinary point for the four observations. We use this
information and the growth at infinity to bound the polynomial
frames of section~\ref{sec:finite-frames}.

\subsection{The one-variable factors}
\label{sec:pure-root-factors}

At a simple root $r$ of $L_z$, use the Killing vector
$K_r=r\partial_t-\partial_\phi+\gamma_z\partial_\psi/r$ and
$\kappa_r^2=L_z'(r)^2/r$. In a coordinate $t_K$ along $K_r$,
the normal metric is smooth in
$U=\sqrt{z-r}\exp(-\kappa_r t_K)$ and
$V=\sqrt{z-r}\exp(\kappa_r t_K)$. In fact its radial pole
and the simple zero of $g(K_r,K_r)$ combine to give a nonzero
$\dd U\,\dd V$ term. Its cross terms with the other Killing
directions vanish at least as $z-r$ in the stationary chart.
The background field strength is also smooth there. For a putative
formal exponential $\exp(c(z-r)^{-p}+\cdots)$, $p>0$, the wave
symbol on the phase has nonzero normal term proportional to
$(z-r)^{-2p-1}$. Its tangential terms are at worst
$O((z-r)^{-2p})$. The same invertible normal symbol solves the
formal de Donder and Lorenz gauge equations within the exponential
part. In those gauges the wave equation then forces its leading
amplitude to vanish. Thus the physical connection is regular
singular at the pure roots. The boost in $(U,V)$ gives the
reciprocal Fourier phases of Eq.~\eqref{eq:indicial}. The analysis
at each conformal infinity is given below.

\subsection{The two conformal infinities}
\label{sec:electric-chart-infinity}

Here $\lambda\ne0$. With the other principal coordinate fixed,
$g_{zz}=1/(4\lambda z^2)+O(z^{-3})$ for $z=x,y$ and the
tangential block is $z$ times a nondegenerate metric to leading
order. The normalized potential is $O(z^{-1})$ in a constant
Killing gauge. Put $\rho=z^{-1/2}$. In the frame
$\rho\partial_\rho,\rho\partial_{\rm tan}$ the background
connection, curvature and flux coefficients are bounded.
For a formal exponential $\exp(c\rho^{-r}+\cdots)$ with $r>0$,
the squared normal wave symbol is of order $\rho^{-2r}$.
Tangential frame derivatives and lower-order terms are of
strictly higher order. The harmonic and Lorenz gauge equations
have the same invertible leading symbol, so a nonzero physical
exponential part is impossible. The physical connections
are consequently regular singular at these infinities.

\paragraph{Source and response.}
In Fefferman--Graham gauge, with a coordinate $\rho\sim x^{-1/2}$,
the tangential perturbations have the expansions
\[
 \rho^2H_{ab}=h_{(0)ab}+\rho^2h_{(2)ab}
       +O(\rho^4\log\rho),\qquad
 \mathfrak a_a=\mathfrak a_{(0)a}+O(\rho^2\log\rho).
\]
In particular $h_{(2)}$ is fixed by the source metric variation,
and the first possible metric and Maxwell logs are of orders four
and two in the rescaled tangential amplitudes. These facts follow
from the radial Einstein and Maxwell indicial operators
$\mathcal E(\mathcal E-4)$ on the trace-free rescaled metric and
$\mathcal E(\mathcal E-2)$ on the tangential potential, where
$\mathcal E=\rho\partial_\rho$; the Einstein normal constraints
fix the trace. The tangential derivative terms start at order
$\rho^2$. The background potential is $O(\rho^2)$, and the
linearized flux stress cannot contribute to the rescaled metric
equation at order $\rho^2$. Thus the order-two metric coefficient
has no independent Maxwell or metric response. For the corresponding
AdS expansions, see Refs.~\cite{deharoholographic,benettigenoliniholographic}.
Residual radial-gauge transformations act on the sources by
boundary diffeomorphisms, Weyl transformations and Maxwell gauge.
Their formal extensions can be taken log-free.

The two metric orders are even in $\rho$, as are the two
potential orders, so the monodromy eigenvalues are one in the
canonical coordinate $z$. Logarithms arise only at a larger
power with the same monodromy eigenvalue. This permits the
integer shifts in the logarithmic frames used in
appendix~\ref{sec:app-scalar}.

\paragraph{Electric gauge and row weights.}
Use the displacement $v$ of Eq.~\eqref{eq:electric-displacement},
with $\mathfrak a_A=\mathfrak a(K_A)$.
The metric base components in that gauge are
$H_{ij}-(\mathcal L_vg)_{ij}$ for $i,j=x,y$, since an orbit
displacement contributes nothing to these components. The relevant
background orders are $g_{xx}=1/(4\lambda x^2)+O(x^{-3})$,
$\partial_y g_{xx}=O(x^{-3})$, and
$g_{yy}=-x/(4Y)+O(1)$. The Frobenius coordinate change between
radial gauge and the canonical coordinates is even in $\rho$,
is tangent to the identity on the boundary $y$-line, and has
$\partial_x y_{\rm FG}=O(x^{-2})$. Thus canonical fields
obtained from a tangential amplitude of order $x^j$ have
$H_{xx}=O(x^{j-4})$, $H_{x a}=O(x^{j-2})$ before the
electric gauge change. Also $\mathfrak a_x=O(x^{-2})$ for a source and
$O(x^{-3})$ for a response, before this change.

For a source column $v^x=O(x^2)$, $v^y=O(x)$, with
only lower-order logarithms. The first three electric rows then
have power bounds $4,3,1$. For a response column write
$v^x=x c(y)+O(1)$, $v^y=e(y)+O(x^{-1})$. In the
$xx$ component there is a necessary cancellation:
\[
 xc\,\partial_x\frac1{4\lambda x^2}
       +2\frac1{4\lambda x^2}\partial_x(xc)=0 .
\]
Thus $(\mathcal L_vg)_{xx}=O(x^{-3})$. In the $xy$
component the two terms $g_{xx}\partial_y v^x$ and
$g_{yy}\partial_x v^y$ are $O(x^{-1})$; in the $yy$
component the displacement costs at most $O(x)$. Multiplying by
$X^2/D,XY/D,Y^2/D$, respectively, gives response powers $2,1,0$.

For $W$, use Eqs.~\eqref{eq:sm-magnetic} and
\eqref{eq:magnetic-compensation} before changing to
electric gauge. The displacement terms can be grouped as
$U_x(\mathfrak a_2-y\mathfrak a_1)-U_y(\mathfrak a_2-x\mathfrak a_1)$.
They cost at most $x^2$ for
a source and $x$ for a response. The term $XY f_{xy}$ is
$O(x\log x)$ for a source and $O(x)$ for a response. The
weighted metric terms are lower order or $O(x)$: use
$H(\partial_x,\mathsf L_y)=O(x^{-1})$ and
$H(\partial_y,\mathsf L_x)=O(x^3)$ for source columns, and replace these bounds
by $O(x^{-3})$, $O(x)$ for response columns. Consequently all
source entries have power at most $d_i+1$, while both response
columns have power at most $d_i-1$.

These bounds hold for the angular line. The Carter exchange
interchanges the first and third row weights on the radial
line. In the extension with both powers zero, removal of
the nilpotent logarithm leaves row growth at most $z^{d_i^z+1}$.
When the monodromy is nontrivial, its image after subtracting
the identity has dimension two. This image is source-free
because the source coefficients are single-valued. Thus it
has the improved row growth $z^{d_i^z-1}$. In the
$+1,-1$ extension, the high-power columns in that image
are multiplied by $z$ and the other columns by $z^{-1}$,
starting in the analytic frame with constant nilpotent
residue. Both sets then have growth at most $z^{d_i^z}$.

\subsection{Bounded frames in the electric observations}
\label{sec:app-scalar}

The four-dimensional bundle on a coordinate line is two
copies of the active rank-two bundle. This follows from the
monodromies in appendix~\ref{sec:sm-monodromy}. A local
logarithmic frame specifies which powers are removed from the
physical solutions before taking their values at a puncture.
For the active factor, use the two Fourier powers at each
finite geometric root, and choose both powers zero at infinity.
The residues have vanishing trace, so the bundle has degree zero.
Grothendieck's splitting theorem says that every holomorphic vector
bundle on $\mathbb P^1$ splits into line bundles~\cite{grothendiecksplit}.
The rank-two bundle is therefore $\mathcal O(k)\oplus\mathcal O(-k)$
with $k\ge0$. The second fundamental form of $\mathcal O(k)$
is a section of $\mathcal O(2-2k)$ because there are four
logarithmic punctures. It is nonzero by irreducibility, hence
$k=0$ or $1$.

If $k=0$, this extension supplies a global frame. If $k=1$,
its second fundamental form is a nonzero section of $\mathcal O$.
In particular, the positive-degree line at infinity is
transverse to the eigenline $K$ of the residue. The residue there
is nilpotent, so transversality also shows it is nonzero.
To shift the two powers to $+1,-1$, first require the value
of a local section at infinity to lie in $K$. This lowers
the degree of the positive-degree line to zero and leaves
the quotient $\mathcal O(-1)$. Then allow a simple pole
along $K$, following the holomorphic nilpotent normal form.
In the intermediate bundle the fibre of the degree-zero
line is generated by $s$ times the original positive-degree
line, in a basis with one slot already divisible by $s$.
It is therefore distinct from the direction $K$ in which
the pole is inserted. The degree-zero line remains a
subbundle, and the quotient becomes $\mathcal O$. The
resulting extension splits as $\mathcal O^2$ because
$H^1(\mathcal O)=0$. This proves that at least one of the
two proposed infinity normalizations admits a global frame.
For scalar monodromy the zero-power extension is already
trivial, since otherwise the second fundamental form would
vanish at infinity.

A holomorphic section of either extension is regular in the
electric observations at every finite point. At a pure root the
observations compensate the loss of one power per normal
covariant slot in the stationary coordinates. For instance,
$H_{zz}$ loses two powers and is multiplied by $L_z^2$, while
the curl in $W$ loses one and is multiplied by $L_z$.
The algebraic gauge displacement in Eq.~\eqref{eq:electric-displacement}
is bounded after taking out the Fourier phase and its first
normal derivative costs one power. This gives the same
bounds after fixing the gauge. The four observations are
holomorphic at the mixed diagonal by
appendix~\ref{sec:electric-chart-diagonal}, and are holomorphic
at the other ordinary points. At infinity the estimates of
appendix~\ref{sec:electric-chart-infinity} show that the row
degree caps for the two frames are $d_i^z+1$ and $d_i^z$,
respectively. Meromorphic comparison therefore makes the
entries of a global frame polynomial with the indicated caps.

\paragraph{The determinant and the finite conditions.}
The determinant extensions coincide for the two choices at
infinity and have zero degree. Their connection has zero
residue everywhere, so a global determinant frame is
horizontal. In the electric coordinates it is represented
by the monic polynomial $C_z$ from Eq.~\eqref{eq:trace-polynomial}.
The degree bound follows by summing the row bounds. The
same conclusion holds if a rank-two extension is nontrivial,
since the statement about the determinant only uses its
degree and its trace residues. To obtain $C_z$ from the trace,
take $n=\deg C_z$ from Eq.~\eqref{eq:trace-polynomial}. Impose
$C_z'=(\tr A_z) C_z$ at $n$ ordinary points with a
nonzero minor. Alternatively any $2n-1$ distinct ordinary
points suffice for $n>0$, because $C_z'\widetilde C_z
-C_z\widetilde C_z'$ for two monic candidates has degree at
most $2n-2$. The case $n=0$ gives $C_z=1$.
For use with these evaluations, $(C_z L_z A_z)_{ij}$ has
degree at most $n_{\rm cap}+2+d_i^z-d_j^z$, where
$n_{\rm cap}=\sum_i d_i^z=8$ or $\sum_i(d_i^z+1)=12$.
This follows by writing
$L_z A_z\det V_z=(L_z V_z'+\lambda V_zN_z)\operatorname{adj}V_z$
when the corresponding extension is trivial. The largest
degree is thus twelve or sixteen in the two cases, since
$\det V_z$ differs from the monic $C_z$ by a nonzero constant.

At a finite point put $s=z-r$. Write $\mathcal W$ for
the free electric column lattice and $\mathcal E$ for the
chosen local extension, meaning the module of its holomorphic
columns. If $n_r=\operatorname{ord}_r C_z$, the elementary
divisors give
\begin{equation}
 s^{n_r}\mathcal W\subseteq\mathcal E\subseteq\mathcal W .
 \label{eq:lattice-inclusions}
\end{equation}
In particular a point with $n_r=0$ requires no constraint.
At an ordinary point, express $v$ in a frame of
$\mathcal E$. If $v$ has a pole of order $p>0$ in that
frame, the highest Laurent term in its $n_r$-th covariant
derivative has order $-p-n_r$ and nonzero coefficient.
Changing back to electric rows can absorb at most $n_r$
powers by Eq.~\eqref{eq:lattice-inclusions}. This proves
the test \eqref{eq:ordinary-column-test}, including
multiple zeros of the determinant.

At a pure root with nonresonant powers $\rho_\pm$ write
$\Theta_r=s(\partial_z-A_z)$. It preserves $\mathcal E$
and has eigenvalues $j-\rho_\pm$ on
$s^j\mathcal E/s^{j+1}\mathcal E$. Since opposite powers
differ by a noninteger and each residue eigenspace is
semisimple, the following polynomial annihilates
$\mathcal E/s^{n_r}\mathcal E$ and is invertible on
$s^{-n_r}\mathcal E/\mathcal E$:
\[
 \mathcal P_r(\Theta_r)
   =\prod_{j=0}^{n_r-1}
        \left[(\Theta_r-j)^2-\frac{J_z(r)}{L_z'(r)^2}\right].
\]
Hence the local equation on $v\in\mathcal W$ is exactly
$\mathcal P_r(\Theta_r)v\in s^{n_r}\mathcal W$.
Both implications follow from Eq.~\eqref{eq:lattice-inclusions}.
This is a finite Laurent coefficient condition. At resonance
one can instead impose $\operatorname{pp}_r(G_r^{-1}v)=0$
for the chosen logarithmic frame $G_r$. To obtain that frame
start with a logarithm with equal exponents and shift the
two powers by integers, assigning the larger power to the
monodromy eigenline in the Jordan case. In the scalar case
the flag may be chosen in the active rank-two factor on the
reference line and used in both copies. These local conditions
can also be imposed after taking a regular limit of the
nonresonant normalization. The general coefficient formula
below avoids choosing any resonant flag.

\paragraph{The conditions at infinity.}
Use the coordinate $s=1/z$, write $A_s=-z^2 A_z$, and
let $\Theta=s(\partial_s-A_s)$. Put
$D_0=\operatorname{diag}(z^{d_i^z+1})$ and
$\mathcal W_m=s^{-m}D_0\mathcal O_\infty^4$. Here
$\mathcal W_0$ contains the extension $\mathcal E_0$
with both powers zero, and its local index is
$n_0=12-\deg C_z$. For $w\in\mathcal W_m$, define the
linear test
\begin{equation}
 \mathfrak C_m(w):\qquad
 \prod_{j=0}^{n_0+4m-1}(\Theta-j)^2 w
             \ \in\ s^{n_0+4m}\mathcal W_m .
 \label{eq:zero-infinity-test}
\end{equation}
At every order the nilpotent part of the residue squares
to zero, because the rank-two monodromy does. The factors
in this polynomial annihilate the successive nonnegative
grades of the quotient of $\mathcal E_0$ through order
$n_0+4m-1$. On the negative grades they are invertible.
By the same inclusion argument as at a finite root,
$\mathfrak C_m(w)$ is equivalent to $w\in\mathcal E_0$.
Thus $\mathfrak C_0(v)$ is the condition for the degree
caps $d_i^z+1$.

For the shifted choice, write the zero-power model in an
analytic frame with residue $N$ nilpotent and let
$K=\ker N=\operatorname{im}N$. In these coordinates
$\Theta=s\partial_s-N$. The shifted extension consists
of columns with a pole of order at most one, whose
coefficients at orders $-1$ and $0$ lie in $K$.
In these two grades $\Theta(\Theta+1)$ acts as $N$ and
$-N$, respectively. Thus, for a trial polynomial with row
caps $d_i^z$, the two conditions are
\begin{equation}
 \mathfrak C_0(sv),\qquad
 \mathfrak C_{2n_0}\bigl(s^{-1}\Theta(\Theta+1)v\bigr).
 \label{eq:shifted-infinity-test}
\end{equation}
The arguments are in the indicated upper lattices:
$v\in s\mathcal W_0$, and $\Theta$ can lower the order
relative to $\mathcal W_0$ by at most $n_0$, since
$\mathcal E_0\subseteq\mathcal W_0\subseteq
s^{-n_0}\mathcal E_0$. Both tests require finite
coefficient extraction from the rational input $A_z$.

The Laurent conditions supply the rows of $\mathsf K_z$ in
Eq.~\eqref{eq:frame-minor-direct}. If all eight zeros of $C_z$
are simple and ordinary, the sum of the shifted infinity
row caps is eight, so there are no further constraints at
infinity. Normalize the leading rows of $V_z$ to be $e_i^{\mathsf T}$.
Writing $M_z=C_z (L_z/\lambda) A_z$, the finite conditions
reduce to
\[
 (V_z)_{ij}=\delta_{ij} z^{d_i^z}+\sum_{\ell<d_i^z} v_{ij\ell}z^\ell,
 \qquad M_z V_z=0\pmod {C_z}.
\]
For example, a row $m$ of $M_z$ probing all eight kernels
gives the square coefficient matrix with columns
$[m_i z^\ell\bmod C_z]_{0:7}$ and right-hand sides
$-[m_j z^{d_j^z}\bmod C_z]_{0:7}$. If a single row is
insufficient, take a full minor using all four rows.
This is an eight-column solve. It gives the same accessories
as normalization at $z_*$, which only multiplies the frame
by a constant matrix. For Eq.~\eqref{eq:frame} one can return
to unit value at $z_*$ by right multiplication by the inverse
of that value.

\paragraph{The constant reconstruction and infinity convention.}
After transforming by Eq.~\eqref{eq:frame}, choose matrix
units in each of the two commuting coefficient algebras.
The product of a primitive idempotent from each algebra
has rank one. Apply the two off-diagonal matrix units to
a vector in its image, separately and together, to obtain
the columns of $J$. The preceding infinity analysis also
explains the two normal forms of the scalar equation:
when the cyclic numerator is affine the potential decays
as $O(z^{-3})$ for both choices, since the chosen
infinity eigenvalue is either $-1$ or $0$. When that
numerator is constant, Eq.~\eqref{eq:scalar-tracefree}
instead has leading potential $-1/z^2$ or $0/z^2$,
respectively. Subtracting the physical double poles
then gives Eq.~\eqref{eq:scalar-constant-cyclic}.

\subsection{A finite coefficient formula in other charts}
\label{sec:bounded-hom}

For other charts, including at flat infinity or at resonances,
bound the factors and the reconstruction directly as rational
solutions of their differential equations. Fix the other
coordinate on each reference line and solve
\begin{equation}
 \frac{\dd J_z}{\dd z}=[A_z,J_z].
 \label{eq:horizontal-endomorphism}
\end{equation}
At generic parameters the space of rational solutions has dimension
four. These solutions act on the two copies of the active factor.
To see rationality for $\lambda\ne0$, transport an
endomorphism commuting with the monodromy. The resulting map is
single-valued. A local fundamental matrix and its inverse in a
regular singular system grow at most as powers on a slit disc,
so the map can only have a finite pole at each puncture.
The same comparison applies to the tensor-product
intertwiner. Its meromorphic extension across the generic
points of divisors of the compact product of spheres is enough,
since after clearing divisor poles the isolated intersections
are removable by Hartogs' theorem. The flat specialization
below carries these rational maps through the limit.

For either Eq.~\eqref{eq:horizontal-endomorphism} or the
intertwiner equation for a known scalar companion matrix,
write the unknown matrix as a column, with equations
$\partial_i w=F_iw$.
For component $j$ form the rows
$r_0=e_j$, $r_{k+1}=\partial_z r_k+r_k F_z$.
The first dependence gives a scalar operator
$\sum_k l_k\partial_z^k$ of order at most the number of
components. At a finite irreducible divisor $f$ in a
coefficient denominator, take $z$ transverse to it.
Put $v_k=\operatorname{ord}_f l_k$ for the nonzero coefficients,
and $h=\min_k(v_k-k)$. Inserting a component beginning
with $f^s$ gives the indicial polynomial
\[
 \sum_{v_k-k=h}
 \left[\frac{l_k}{f^{v_k}}(\partial_z f)^k\right]_{\bmod f}
             s(s-1)\cdots(s-k+1).
\]
It is nonzero because the falling factorial degrees are
distinct. The possible pole orders are the negatives of
its negative integer roots. At infinity, for growth
$z^s$, use the terms of maximal $\deg_z l_k-k$ and
replace the factors in brackets by $\operatorname{lc}_z l_k$.
The nonnegative integer roots bound the degree at infinity.
Taking the maximum over components bounds all rational columns.
A rational horizontal solution has no poles away from these
divisors, since its leading normal derivative there would
have a higher pole than the right-hand side. Thus there
is one finite rectangular coefficient matrix: take the
product of the denominator factors to their bounded
powers, take polynomial numerators with each degree
bounded by that denominator degree plus the infinity
bound, substitute into the equations and equate coefficients.
Its maximal minors give a basis of the horizontal solutions.
In Eq.~\eqref{eq:horizontal-endomorphism} this basis has
four elements. Choose a linear combination $J_0$ of them
with nonzero discriminant
$\operatorname{tr}(J_0^2)-(\operatorname{tr}J_0)^2/4$.
This quadratic does not vanish on the entire grid obtained
by taking each coefficient in $\{0,1,2\}$. The two roots
$\rho_1,\rho_2$ of the minimal polynomial of $J_0$ then give
the projector $(J_0-\rho_2 I_4)/(\rho_1-\rho_2)$ onto a
rank-two copy. Equation~\eqref{eq:scalar-general} on this
copy gives the scalar equation. For the intertwiner between the separated and
physical equations the kernel has dimension one by
irreducibility, and a nonzero column reconstructs the
fields. All degree bounds in this construction are obtained
from the input rational coefficients.

\section{The asymptotically flat limit}

To justify taking $\lambda=0$ in the separated system, we need
the physical data and the factor maps to be regular in that limit.
The large-label argument in appendix~\ref{sec:app-cauchy}
first controls the data. At $\lambda=0$,
$\alpha=(1-q^2/m^2)^2$ there, for which the four limiting
eigenvalues of $S_2/\sigma$ are distinct at generic charge.
The argument also gives a regular ordinary Cauchy frame
through the flat slice. To see this, use the local parameter
ring at $(\varepsilon,\lambda)=(0,0)$ in the rescaled complex.
The highest spatial symbol is exact off the zero covector, so
the cohomology is finite over this ring. The complex is flat
over the parameter ring. Its reduction at $(0,0)$ has
cohomology only in degree zero, of dimension sixteen.
A bounded flat complex with finite cohomology over a regular
local ring has a finite free model. In a minimal such model
the differentials vanish on reduction to the residue field.
Here the reduction therefore leaves only a free module in
degree zero, of rank sixteen. For large finite $\sigma$ this
gives regular first-label data through $\lambda=0$, and the
rational quartic identity extends in this frame. The four
distinct roots near the large-label limit give regular joint
projectors. These statements imply the corresponding generic
results on the flat parameter slice.

We next need the two factor identifications to be regular in
$\lambda$ at the base point. For this use duality of the first-label
complex. Reverse all three Killing coordinates and change the sign
of the Maxwell perturbation relative to the metric. This identifies
the opposite Fourier triple with the same-mode formal transpose,
which we denote by $\dagger$ here. In the algebraic gauge slice
write $L_0$ for the induced self-adjoint wave operator, $A=S_{1,0}-\sigma$
and $B=S_{2,0}$. The reduced identities read
$L_0 A=A^\dagger L_0$, $L_0 B=B^\dagger L_0$ and
$[A,B]=V_0 L_0$ with $V_0^\dagger=-V_0$. The last identity
follows by projecting the commutator of Eq.~\eqref{eq:lifts}
away from the gauge image, and using the dual projection on
the wave output. The first-label complex is then the three-term
complex with arrows
\[
 P_0=(L_0,A)^{\mathsf T},\qquad Q_0=(A^\dagger,-L_0),
 \qquad Q_0P_0=0 .
\]
It is self-dual under reversal and formal adjunction since
$Q_0=P_0^\dagger \mathbb J$, where
$\mathbb J=\bigl(\begin{smallmatrix}0&-I\\I&0\end{smallmatrix}\bigr)$.
In degree zero the transposed complex represents the flat
connection on first-label data. Reversing and taking the
formal adjoint of a de Rham resolution in two variables
represents its dual connection. Thus the complex isomorphism
gives a nondegenerate horizontal pairing at each regular point.
The second lift is self-adjoint for this pairing: its middle
map is
$\bigl(\begin{smallmatrix}B^\dagger&0\\V_0&B\end{smallmatrix}\bigr)$,
which is adjoint to itself with respect to $\mathbb J$.
Consequently distinct joint eigenspaces are orthogonal and the
pairing on each is nondegenerate. For generic nonzero $\lambda$,
each monodromy factor has determinant one by its exponent
pairs. The product of their two alternating forms is symmetric
and invariant, and by irreducibility is unique up to scale.
Hence the pairing on each quartet is symmetric, including
at its regular specialization to $\lambda=0$.

A nondegenerate symmetric form on four data gives two commuting
matrix algebras from the two summands of its skew endomorphisms,
$\mathfrak{so}(4)\simeq\mathfrak{sl}(2)\oplus\mathfrak{sl}(2)$.
At the ordinary point their matrix units can be chosen regular
as $\lambda$ tends to zero by choosing a regular orthogonal
frame. For nonzero $\lambda$ these are precisely the two factor
algebras, as is seen using the tensor product of the alternating
forms. Extend the inactive matrix units along each reference
line by Eq.~\eqref{eq:horizontal-endomorphism}. Their initial
values and the physical connection are regular at $\lambda=0$,
so local transport is regular there. The transported units
are rational for nonzero $\lambda$. A negative Laurent
coefficient in $\lambda$ would give a pole on an open set of
ordinary spatial points, contradicting regular transport.
Their limits are therefore rational and satisfy the matrix unit
relations. Taking the images of the two limiting idempotents
gives the flat factors.

One can also check that the explicit scalar normalisation in
Eq.~\eqref{eq:scalar} still gives the full reconstruction on the
generic flat chart. For $k_t\ne0$ and finite $t_z$, the coefficients
of $v_z'$ and $v_z$ on the right are $-1/z+O(z^{-2})$ and
$-k_t^2/(4z)+O(z^{-2})$. A rational invariant line would give a
rational logarithmic derivative $v_z'/v_z$. Its Riccati equation
would require a leading power $z^{-1/2}$ at infinity, which is
impossible for a rational function. Each flat rank-two equation is
therefore irreducible even after extending the field of constants.
For the $x$ equation the product consists of two copies of the same
irreducible factor. By Schur's lemma any subspace preserved by the
$x$ equation is the angular factor tensored with a subspace of the
radial multiplicity space. If the $y$ equation also preserves it,
radial irreducibility forces that subspace to be zero or the whole
space. At an ordinary point choose the regular basis of the
physical quartet constructed above. Multiply the rational map from the
scalar product to the quartet by a scalar power of $\lambda$ so
that its limiting matrix is finite and nonzero at generic $x,y$.
The limiting map still intertwines both derivatives. Its kernel is
therefore invariant, so irreducibility and equality of ranks make it
invertible. This argument is local in the exterior. The outgoing
asymptotic condition at flat infinity is given in
section~\ref{sec:separated-boundaries}.

\bibliographystyle{JHEP}
\bibliography{references}
\end{document}